\documentclass{article}

\usepackage{graphicx} 

\usepackage[utf8]{inputenc}
\usepackage[T1]{fontenc}
\usepackage{graphicx}
\usepackage{geometry}
\usepackage{xcolor}
\usepackage{amsthm} 
\usepackage{amsmath,amssymb}   
\usepackage{bm}                
\usepackage[hidelinks]{hyperref}          
\usepackage{booktabs}          
\usepackage[normalem]{ulem}    
\usepackage{xcolor}            
\usepackage{float}             
\usepackage{subcaption}        
\usepackage{ulem}
\usepackage{dsfont}

\usepackage[utf8]{inputenc}
\usepackage[T1]{fontenc}
\usepackage{lmodern}

\usepackage{amsmath,amssymb,amsthm}
\usepackage{mathtools}          
\usepackage{bm}                 

\usepackage{graphicx}
\usepackage{booktabs}
\usepackage{caption}

\usepackage[numbers,sort&compress]{natbib}

\newcommand{\Xa}{X_{\!a}}
\newcommand{\Xq}{X_{\!q}}
\newcommand{\Ya}{Y_{\!a}}
\newcommand{\Yq}{Y_{\!q}}
\newcommand{\fE}{f_{\!E}}
\newcommand{\fI}{f_{\!I}}
\newcommand{\sE}{s_E}
\newcommand{\sI}{s_I}
\newcommand{\alpE}{\alpha_E}
\newcommand{\alpI}{\alpha_I}

\newcommand{\pd}{\partial}

\usepackage{authblk} 

\title{Complex systems approaches to brain dynamics: from synchronisation to population models}

\author[1]{Raffaella Burioni}
\author[2]{Lucilla de Arcangelis}
\author[3]{Duccio Fanelli}

\affil[1]{Dipartimento di Scienze Matematiche, Fisiche e Informatiche, Università degli Studi di Parma, Parco Area delle Scienze, 7/A, Parma, 43124, Italy}
\affil[2]{Department of Mathematics and Physics, University of Campania “Luigi Vanvitelli”, Viale Lincoln 5, Caserta, 81100, Italy}
\affil[3]{Department of Physics and Astronomy, University of Florence, Sesto Fiorentino, Italy}

\begin{document}
\maketitle

 \begin{abstract}
The brain is a paradigmatic example of a complex system: cognitive functions emerge from the collective activity of billions of interacting neurons, organised over a wide range
of spatial and temporal scales. Understanding how macroscopic dynamical patterns arise from simple microscopic rules is a central challenge, to which the concepts and methods
of statistical physics and of complex systems theory can contribute in an essential way. In this review we illustrate this perspective by discussing different approaches to describe the collective dynamics of neural systems at different levels of abstraction and coarse graining. We first consider the Kuramoto model of coupled phase oscillators, the simplest setting in which the spontaneous emergence of synchronisation can be characterised analytically, and discuss its extensions to complex networks, to excitable units and to interacting excitatory and inhibitory populations, as well as the relation
between synchronisation transitions and neuronal avalanches. We then turn to networks of spiking neurons of the leaky integrate-and-fire type with dynamical synapses, and
examine how the interplay between excitation and inhibition, synaptic plasticity and network structure shapes their collective dynamical regimes. Finally, we adopt a
coarse-grained description in terms of populations of excitatory and inhibitory neurons of the Wilson--Cowan type. Starting from a microscopic stochastic formulation, we derive
the deterministic mean-field equations together with a systematic theory of finite-size fluctuations, and show that endogenous noise plays a constructive role, inducing
transitions between coexisting states, sustained oscillations and spatial patterns that have no counterpart in the deterministic limit. Throughout, we emphasise the common
themes that connect these approaches: collective order, excitation--inhibition balance, the role of network structure, and the role of noise.
\end{abstract}

\maketitle

\section{Introduction}
\label{sec:intro}

The term \emph{complex system} refers to a collection of many interacting units whose collective behaviour cannot be trivially inferred from the properties of the individual
constituents. Flocks of birds and schools of fish moving coherently in the absence of a leader, fireflies flashing in unison, the spreading of epidemics, the self-organisation of
ecosystems and the formation of spatial patterns in chemical and biological media are paradigmatic examples of this phenomenology. In all these cases, simple rules governing
the interactions at the microscopic level give rise, spontaneously, to non-trivial macroscopic dynamics, characterised by the emergence of order, coherence and structure on scales much larger than those of the individual units. As famously summarised by Anderson, ``more is different''~\cite{Anderson1972}: at each level of organisation new properties emerge, which require new concepts to be understood and which are, to a large extent,
independent of the microscopic details. This insensitivity to details, rooted in the statistical mechanics of phase transitions and in the notion of universality, is what
makes complex systems amenable to a quantitative description: the collective behaviour of a large class of systems may be captured by minimal models, which retain only the
essential ingredients of the interactions and discard everything else. The relevance of this perspective was recognised by the 2021 Nobel Prize in Physics, awarded in part for the discovery of the interplay of disorder and fluctuations in physical systems from the atomic to the planetary scale~\cite{Parisi2023}.

A few ingredients recur in the theory of complex systems. First, interactions are generically \emph{non-linear}, a necessary condition for the onset of qualitatively new
dynamical regimes, such as multistability, oscillations and pattern formation, via bifurcations of the underlying dynamics. Second, the units are often embedded in a
\emph{network} of interactions, whose topology shapes the collective dynamics and may favour or hinder the emergence of global order. Third, complex systems are typically
\emph{out of equilibrium}, being driven by external inputs and dissipating energy. 

Finally, they are intrinsically \emph{noisy}: fluctuations, either imposed by the environment or stemming from the discreteness of the constituents, are not a mere
nuisance but can play a constructive role, triggering transitions between attractors, sustaining oscillations and patterns, or enabling the system to operate close to a
critical point. The interplay between these ingredients, and the hierarchy of descriptions that connects the microscopic rules to the emergent macroscopic laws, are central themes of modern statistical physics.

The brain is perhaps the most striking example of a complex system, and its study represents a natural and challenging arena for the application of these ideas. The human
brain contains about $8.6\times10^{10}$ neurons~\cite{Azevedo2009}, each receiving
thousands of synaptic inputs from other neurons, for a total of the order of $10^{14}$ connections~\cite{Kandel2000}. Its organisation spans a remarkable range of spatial and
temporal scales: from the stochastic opening and closing of ion channels, to the generation of action potentials in single neurons, to the activity of local microcircuits, up to the coordinated dynamics of distant cortical areas linked by the
large-scale network of anatomical connections, the
connectome~\cite{Bullmore2009}. Cognitive functions are not localised in individual cells, but emerge from the collective activity of large populations of interacting neurons. Accordingly, many of the most prominent features of brain dynamics are genuinely collective phenomena: the synchronisation of neural populations and the ensuing brain
rhythms, observed in electro- and magnetoencephalographic
recordings~\cite{Buzsaki2006}; travelling waves and spatial patterns of activity; the balance between excitation and inhibition; the irregular, scale-free bursts of
spontaneous activity known as neuronal avalanches, which have been interpreted as a signature of criticality~\cite{Beggs2003}; and the coexistence of multiple dynamical states, with transitions between them. Alterations of this collective organisation are, in turn, associated with pathological conditions, as in the case of the excessive
synchronisation that characterises epileptic seizures.

Theoretical and computational models are indispensable to make sense of this phenomenology and of the wealth of experimental data provided by modern recording and imaging techniques~\cite{Deco2011,Breakspear2017}. The very complexity of the brain, however, makes it impossible to devise a single model encompassing all the relevant scales. Each model rests on a choice of the level of description, which reflects the
question being addressed: biophysically detailed models of single neurons, such as the Hodgkin--Huxley equations~\cite{Hodgkin1952}, capture the mechanisms underlying the generation of action potentials, but quickly become intractable when large networks are
considered; at the opposite end, minimal models disregard most physiological details, and precisely for this reason can reveal the general mechanisms through which collective
behaviour emerges, often allowing for an analytical treatment. The philosophy of complex systems, with its emphasis on minimal models, universality and coarse-graining, provides
a powerful framework to navigate this hierarchy and to identify which microscopic ingredients are relevant for the emergent macroscopic dynamics. The deep connection
between the physics of interacting systems and the functioning of neural networks is also witnessed by the influence that statistical-mechanics models of neural
networks~\cite{Hopfield1982} have exerted on the development of artificial intelligence. In this review we illustrate these ideas by discussing three classes of models, which address the collective dynamics of neural systems at different levels of description.

In Section~\ref{sec:kuramoto} we consider the Kuramoto model of coupled phase oscillators~\cite{Kuramoto1984,Strogatz2000,Acebron2005}. In this highly simplified framework, each unit is represented solely by the phase of its oscillation, and most of
the features of real neurons, starting from the dynamics of the single cell, are neglected. The model nevertheless provides the simplest setting in which the
spontaneous emergence of global order from local interactions can be appreciated: above a critical coupling, a macroscopic fraction of oscillators synchronises, a transition
that can be characterised analytically. We discuss the role of the topology of the interactions, the extension to excitable units and to interacting excitatory and inhibitory populations, and the relation between synchronisation transitions and neuronal avalanches~\cite{Breakspear2010}.

In Section~\ref{sec:lif} we move to a more detailed description, in which neurons are modelled as spiking units. We introduce leaky integrate-and-fire models~\cite{Burkitt2006,
Gerstner2014}, which capture the essential features of the generation of action potentials, and networks of excitatory and inhibitory neurons with dynamical synapses,
as in the formulation of Tsodyks, Uziel and Markram~\cite{Tsodyks1997,Tsodyks2000}. We
discuss how the interplay between excitation and inhibition, synaptic plasticity and network structure gives rise to a rich repertoire of collective dynamical regimes, including population bursts and irregular, avalanche-like regimes, and show how mean-field approaches can be used to infer network properties from experimental recordings

Finally, in Section~\ref{sec:wc} we adopt a coarse-grained perspective and consider population models of the Wilson--Cowan type~\cite{Wilson1972,Wilson1973}, which describe
the dynamics of the fraction of active neurons in interacting excitatory and inhibitory populations. Starting from a microscopic stochastic formulation, we derive the
deterministic mean-field equations together with a systematic description of finite-size fluctuations, and discuss the constructive role of endogenous noise, from noise-induced
transitions between coexisting states, to sustained oscillations and spatial patterns that have no counterpart in the deterministic limit.

Although they rest on different levels of abstraction, the three classes of models share common themes, which constitute the backbone of this review: the emergence of
synchronisation and collective order, the balance between excitation and inhibition, the role of the network of interactions, and the role of noise. Taken together, they provide a coherent picture of how the paradigm of complex systems can contribute to our understanding of brain dynamics.

\section{Synchronisation as a paradigm of collective behaviour: the Kuramoto model}
\label{sec:kuramoto}

Synchronisation, the adjustment of the rhythms of oscillating objects due to their mutual interaction, is one of the most pervasive forms of collective behaviour in nature~\cite{Pikovsky2001,Strogatz2003}. Since Huygens' observation that two pendulum clocks hanging from the same beam end up swinging in unison, synchronisation phenomena
have been identified in an impressive variety of systems: thousands of fireflies flashing in unison, the pacemaker cells of the heart and the neurons of the suprachiasmatic nucleus that control the circadian rhythm, arrays of
Josephson junctions, power grids, and even audiences clapping in unison~\cite{Pikovsky2001,Strogatz2003,Neda2000}. In all these examples, a large population of units, each characterised by its own natural frequency, spontaneously
organises into a coherent collective rhythm, in the absence of any external pacemaker. Synchronisation is therefore a prototypical example of the emergence of macroscopic order
from microscopic interactions, which lies at the heart of the theory of complex systems.

The modern theory of collective synchronisation was initiated by Winfree~\cite{Winfree1967}, who realised that, when the coupling between limit-cycle oscillators is weak, each oscillator can be described by its phase only, and that a
population of oscillators with heterogeneous frequencies may undergo a transition to a synchronised state, analogous to a phase transition in statistical mechanics. Building
on this insight, Kuramoto proposed in 1975 a model that, while retaining the essential features of the phenomenon, could be solved exactly~\cite{Kuramoto1975,Kuramoto1984}.
In its simplest formulation, the Kuramoto model describes $N$ phase oscillators with phases $\theta_i$, $i=1,\dots,N$, which interact all-to-all through a sinusoidal coupling:
\begin{equation}
  \dot{\theta}_i = \omega_i + \frac{K}{N}\sum_{j=1}^{N}\sin(\theta_j-\theta_i),
  \label{eq:kuramoto}
\end{equation}
where the natural frequencies $\omega_i$ are drawn from a distribution $g(\omega)$, and $K\ge0$ is the coupling strength. The degree of synchronisation is measured by the
complex order parameter
\begin{equation}
  r\,e^{i\psi} = \frac{1}{N}\sum_{j=1}^{N} e^{i\theta_j},
  \label{eq:order_parameter}
\end{equation}
whose modulus $r\in[0,1]$ vanishes when the phases are uniformly spread on the unit circle and equals one when all oscillators share the same phase. The competition
between the disorder induced by the spread of natural frequencies and the ordering effect of the coupling results in a transition: below a critical coupling $K_c$ the
oscillators rotate incoherently, while above $K_c$ a macroscopic fraction of them locks to a common frequency, and $r$ grows continuously from zero. Its exact solvability, the
transparent analogy with phase transitions, and the possibility of extending it in many directions (as we shall discuss below) have made the Kuramoto model the paradigmatic framework for the study of synchronisation~\cite{Strogatz2000,Acebron2005,Rodrigues2016}.

The generality of the model rests on the fact that Eq.~\eqref{eq:kuramoto} is not tied to any specific physical system. Any population of weakly coupled limit-cycle
oscillators, irrespectively of its microscopic nature, can be reduced to a system of interacting phases by means of the phase-reduction technique~\cite{Kuramoto1984,Nakao2016}; the sinusoidal coupling of Eq.~\eqref{eq:kuramoto} corresponds to the first harmonic of the resulting interaction function. This makes the Kuramoto model a natural starting point for describing systems composed of oscillating units, such as periodically firing neurons or neural populations
engaged in rhythmic activity.

Synchronisation plays indeed a prominent role in neuroscience. The electrical activity of the brain, as recorded by electroencephalography, magnetoencephalography and local field
potentials, is dominated by oscillations in distinct frequency bands, which reflect the synchronised activity of large neural populations~\cite{Buzsaki2006}. Synchronisation
among neurons and brain areas has been proposed as a key mechanism for the integration of information distributed across the cortex~\cite{Gray1989,Singer1999,Varela2001}, and
for the selective routing of information between brain regions, according to the hypothesis of communication through coherence~\cite{Fries2005,Fries2015}. Phase
synchronisation measures are routinely employed to quantify functional interactions from neural recordings~\cite{Lachaux1999}. At the same time, an excess of
synchronisation is associated with pathological conditions: epileptic seizures are characterised by abnormally synchronised neural activity~\cite{Jiruska2013}, and
exaggerated oscillatory synchronisation in the basal ganglia is a hallmark of Parkinson's disease~\cite{Hammond2007}; desynchronising stimulation protocols have accordingly been
proposed for therapeutic purposes~\cite{Tass1999}. In this context, phase oscillator models of the Kuramoto type have been widely used to interpret neural data and to explore
the mechanisms underlying the emergence of brain
rhythms~\cite{Breakspear2010,Cabral2011}. When placed on the network of anatomical connections between brain regions, Kuramoto oscillators reproduce salient features of the
large-scale functional connectivity observed at rest~\cite{Cabral2011}, highlighting the
interplay between network structure and collective dynamics.

Clearly, the Kuramoto model provides a highly idealised description of neural systems. Most of the features of real neurons are neglected: the units are represented solely by
their phase, the generation of action potentials and the distinction between excitatory and inhibitory neurons are not accounted for, and the coupling does not reflect the
actual synaptic interactions. Precisely because of its simplicity, however, the model allows one to appreciate, in the most transparent setting, how global order emerges from
the interaction among many heterogeneous units, and to characterise analytically the corresponding transition. Moreover, it can be extended to incorporate some of the
missing ingredients, while retaining a large degree of analytical tractability.

This part of the review is organised as follows. In Section~\ref{sec:kur_classic} we review the classical results on the Kuramoto model: the self-consistent theory of the
synchronisation transition, the stability of the incoherent state, the exact low-dimensional reduction of the dynamics introduced by Ott and Antonsen~\cite{OttAntonsen2008}, and the extension of the model to complex networks. In Then we turn to discuss generalisations that bring the model closer to neural dynamics: active rotators, which account for the excitable nature of
neurons~\cite{Kuramoto1991}, and models with interacting excitatory and inhibitory populations. Finally, in Section~\ref{sec:kur_avalanches} we discuss the relation between synchronisation transitions and the scale-free bursts of activity known as neuronal avalanches.

\section{Classical results: Kuramoto's self-consistent theory}
\label{sec:kur_classic}

The all-to-all character of the coupling in Eq.~\eqref{eq:kuramoto} allows one to
rewrite the model in a particularly transparent form. Multiplying the definition of the order parameter, Eq.~\eqref{eq:order_parameter}, by $e^{-i\theta_i}$ and taking the imaginary part, one obtains
\begin{equation}
  \dot{\theta}_i = \omega_i + K\,r\,\sin(\psi-\theta_i).
  \label{eq:kuramoto_mf}
\end{equation}
Each oscillator thus interacts with the others only through the mean field $r e^{i\psi}$: it is pulled towards the mean phase $\psi$ with an effective strength $Kr$, which is
proportional to the degree of coherence of the whole population. This form makes the feedback mechanism at the origin of the synchronisation transition apparent: a growth of
coherence strengthens the effective coupling, which in turn recruits more oscillators into the synchronised group, further increasing $r$. Whether this positive feedback can
overcome the dephasing effect of the frequency spread depends on the coupling strength.

\begin{figure}[htbp]
  \centering
  \includegraphics[width=\linewidth]{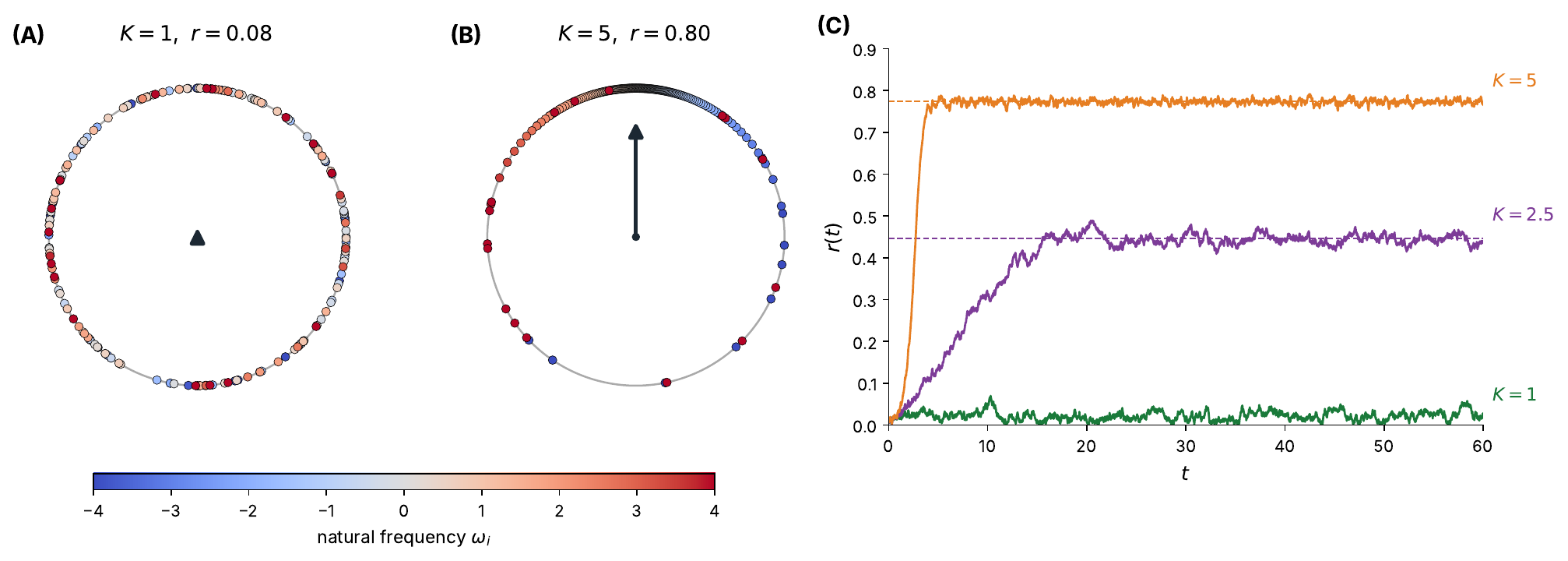}
  \caption{Phenomenology of the Kuramoto model, Eq.~\eqref{eq:kuramoto}, with a Lorentzian distribution of natural frequencies of width $\Delta=1$, for which $K_c=2$.
    \textbf{(A)} Snapshot of the phases of $N=200$ oscillators on the unit circle for $K=1<K_c$: the phases are spread over the circle and the order parameter is small.
    \textbf{(B)} The same for $K=5>K_c$: most oscillators gather into a compact cluster, ordered according to their natural frequency, while a few oscillators with large
    $|\omega_i|$ keep drifting. In both panels the colour codes the natural frequency, the arrow represents the order parameter $re^{i\psi}$, and the phases are rotated so that $\psi$ points upwards.
    \textbf{(C)} Time evolution of the modulus of the order parameter for $N=2000$, starting from random phases, for $K=1$, $2.5$ and $5$; dashed lines mark the stationary values predicted by Eq.~\eqref{eq:r_lorentz}. Natural frequencies are assigned deterministically, as the quantiles of the Lorentzian distribution.}
  \label{fig:kur_phenomenology}
\end{figure}

Throughout this section we assume that $g(\omega)$ is unimodal and symmetric about its mean, which can be set to zero by moving to a rotating frame; unless otherwise stated,
numerical examples refer to the Lorentzian distribution
$g(\omega) = \Delta/[\pi(\omega^2+\Delta^2)]$, for which the theory can be worked out in closed form. The typical phenomenology is illustrated in Fig.~\ref{fig:kur_phenomenology}. For weak coupling, the oscillators rotate at their own natural frequencies, the phases are spread over the unit circle, and the order parameter fluctuates around a small value, of
order $N^{-1/2}$, as expected for $N$ independent phases [panel (A)]. For strong coupling, a large fraction of the oscillators gathers into a compact cluster rotating at a common
frequency, while the oscillators with the largest natural frequencies keep drifting around the circle [panel (B)]. Starting from random initial phases, the order parameter
grows and saturates to a stationary value $r_\infty(K)$, independent of the initial condition [panel (C)].

\begin{figure}[htbp]
  \centering
  \includegraphics[width=\linewidth]{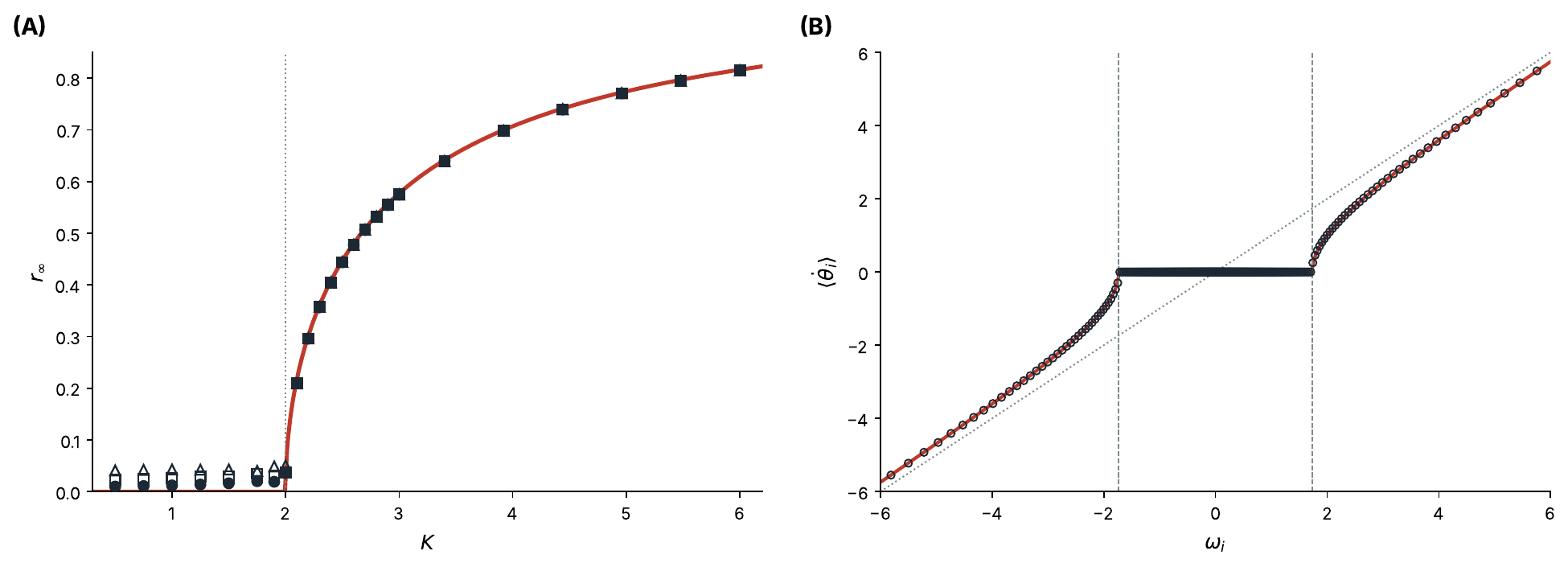}
  \caption{The synchronisation transition in the Kuramoto model with a Lorentzian
    distribution of natural frequencies ($\Delta=1$, $K_c=2$).
    \textbf{(A)} Stationary value of the order parameter as a function of the coupling
    strength, for $N=500$ (triangles), $N=2000$ (squares) and $N=10^4$ (filled circles);
    the solid line is the exact result, Eq.~\eqref{eq:r_lorentz}, and the dotted line
    marks $K_c$. Values are averaged over a time window of length $150$ after a
    transient.
    \textbf{(B)} Average frequency of the oscillators as a function of their natural
    frequency, for $K=3$ and $N=2000$ (one oscillator out of six is shown). Oscillators
    with $|\omega_i|<Kr$ (dashed lines) are locked to the mean field, while the others
    drift with the average frequency given by Eq.~\eqref{eq:drift_frequency} (solid line);
    the dotted line is the bisector $\langle\dot\theta_i\rangle=\omega_i$.}
  \label{fig:kur_transition}
\end{figure}

Starting from these premises, Kuramoto's analysis~\cite{Kuramoto1975,Kuramoto1984} rests on the search for stationary states, in which $r$ is constant and $\psi$ rotates uniformly; in the rotating frame we
can set $\psi=0$. Equation~\eqref{eq:kuramoto_mf} then reads
$\dot{\theta}_i = \omega_i - Kr\sin\theta_i$, and the population splits into two groups. Oscillators with $|\omega_i|\le Kr$ approach a stable fixed point, defined by
$\sin\theta_i = \omega_i/(Kr)$: they are \emph{locked} to the mean field and rotate at the same frequency in the original frame. Oscillators with $|\omega_i|>Kr$ cannot be
entrained, and \emph{drift} non-uniformly around the circle. Their phases are distributed according to a stationary density inversely proportional to their speed, $\rho(\theta|\omega) \propto |\omega - Kr\sin\theta|^{-1}$, and their average frequency is
\begin{equation}
  \langle\dot{\theta}_i\rangle = \mathrm{sgn}(\omega_i)\sqrt{\omega_i^2 - (Kr)^2},
  \qquad |\omega_i|>Kr,
  \label{eq:drift_frequency}
\end{equation}
as shown in Fig.~\ref{fig:kur_transition}(B). Because of the symmetry of $g(\omega)$, the drifting oscillators give no net contribution to the order parameter, which is determined
by the locked ones only. Imposing self-consistency, i.e.\ that the order parameter computed from the stationary distribution of the phases coincides with $r$, one obtains
\begin{equation}
  r = K r \int_{-\pi/2}^{\pi/2} \cos^2\theta\; g(Kr\sin\theta)\, d\theta.
  \label{eq:selfconsistency}
\end{equation}
Equation~\eqref{eq:selfconsistency} always admits the incoherent solution $r=0$. A partially synchronised solution with $r>0$ satisfies
$1 = K\int_{-\pi/2}^{\pi/2}\cos^2\theta\,g(Kr\sin\theta)\,d\theta$, and bifurcates from
the incoherent one when $r\to0^+$, at the critical coupling
\begin{equation}
  K_c = \frac{2}{\pi g(0)}.
  \label{eq:Kc}
\end{equation}
The threshold is set by the density of oscillators at the centre of the distribution: the more heterogeneous the population, the stronger the coupling needed to synchronise it.
Expanding Eq.~\eqref{eq:selfconsistency} close to the threshold, one finds that, if $g''(0)<0$, the bifurcation is supercritical and
\begin{equation}
  r \simeq \sqrt{\frac{16\,(K-K_c)}{\pi K_c^4\,|g''(0)|}},
  \label{eq:r_scaling}
\end{equation}
i.e.\ the order parameter grows continuously as $(K-K_c)^{1/2}$, as in the mean-field theory of second-order phase transitions. For the Lorentzian distribution the integral
in Eq.~\eqref{eq:selfconsistency} can be computed exactly, yielding
\begin{equation}
  K_c = 2\Delta, \qquad r_\infty = \sqrt{1-\frac{K_c}{K}}, \quad K\ge K_c,
  \label{eq:r_lorentz}
\end{equation}
a result already contained in Kuramoto's original work~\cite{Kuramoto1975}. The prediction is compared with numerical simulations in Fig.~\ref{fig:kur_transition}(A):
above threshold, the agreement is excellent already for moderate population sizes, while below threshold the order parameter vanishes as $N^{-1/2}$, its residual value being a
finite-size effect. The nature of the transition depends on the shape of the frequency distribution: for distributions which are flat or bimodal around their centre, the
transition can become discontinuous, with hysteresis between the incoherent and the synchronised branches~\cite{Acebron2005,Pazo2005}.

Kuramoto's self-consistent argument identifies the stationary states, but does not address their stability. This problem, which remained open for a long time, was tackled
by considering the continuum limit $N\to\infty$, in which the population is described by
a density $\rho(\theta,\omega,t)$ obeying a continuity equation~\cite{StrogatzMirollo1991,
Strogatz2000}. The linearisation around the incoherent state $\rho=1/(2\pi)$ reveals a
subtle structure. Below threshold, the linearised operator has a purely continuous
spectrum on the imaginary axis, so that the incoherent state is neutrally stable; yet,
the order parameter decays, as a result of the dephasing of the oscillators, by a
mechanism analogous to the Landau damping of plasma
physics~\cite{Strogatz1992}. At $K=K_c$ a discrete eigenvalue emerges from the continuous
spectrum, and for $K>K_c$ it becomes positive, rendering incoherence
unstable~\cite{StrogatzMirollo1991,Strogatz2000}.

A major advance was achieved by Ott and Antonsen, who showed that, in the limit $N\to\infty$, the dynamics of the Kuramoto model and of several of its extensions admits an invariant manifold on which the macroscopic evolution is governed by a small number of ordinary differential equations~\cite{OttAntonsen2008}. For the Lorentzian distribution, the order parameter obeys
\begin{equation}
  \dot{r} = -\Delta\, r + \frac{K}{2}\, r\,(1-r^2),
  \label{eq:OA}
\end{equation}
which describes not only the stationary states of Eq.~\eqref{eq:r_lorentz}, but also the full time evolution of $r$ towards them, as in Fig.~\ref{fig:kur_phenomenology}(C).
Equation~\eqref{eq:OA} has the form of the normal form of a supercritical pitchfork bifurcation, which makes the analogy with a second-order phase transition explicit. The
reduction of Ott and Antonsen has become a standard tool to obtain exact mean-field
descriptions of populations of oscillators, including the case of several interacting populations, which will be relevant for the forthcoming discussion.

\section{The Kuramoto model on complex networks}

\begin{figure}[htbp]
  \centering
  \includegraphics[width=0.7\linewidth]{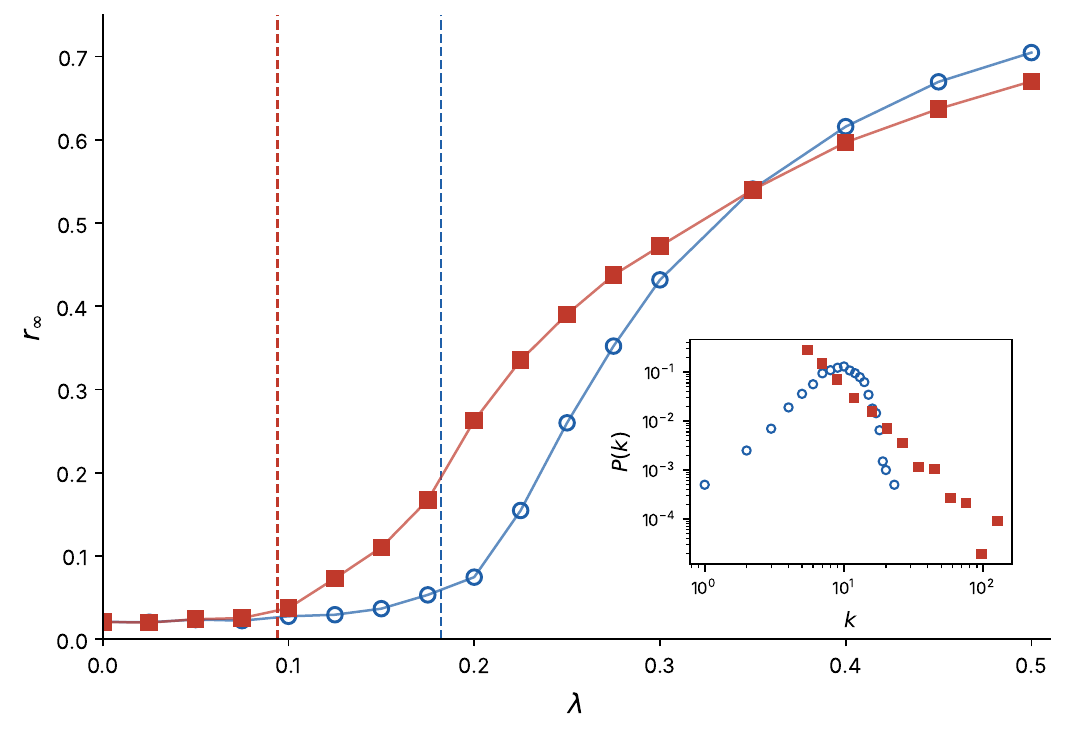}
  \caption{Synchronisation transition of the Kuramoto model on complex networks,
    Eq.~\eqref{eq:kuramoto_network}. Stationary order parameter as a function of the
    coupling strength for an Erd\H{o}s--R\'enyi random network (open circles) and a
    scale-free network generated with the Barab\'asi--Albert algorithm (filled squares),
    both with $N=2000$ nodes and average degree $\langle k\rangle\simeq10$. Natural
    frequencies follow a Lorentzian distribution with $\Delta=1$, and are randomly
    assigned to the nodes. Dashed lines mark the critical couplings predicted by the
    heterogeneous mean-field theory, Eq.~\eqref{eq:lambdac_network}: $\lambda_c\simeq0.18$
    (Erd\H{o}s--R\'enyi) and $\lambda_c\simeq0.094$ (scale-free). Inset: degree
    distributions of the two networks.}
  \label{fig:kur_networks}
\end{figure}

In real systems, and in the brain in particular, units are not coupled all-to-all, but interact through a network of connections with a non-trivial structure~\cite{Arenas2008,Rodrigues2016}. The Kuramoto model is naturally generalised to a network with adjacency matrix $A_{ij}$ as
\begin{equation}
  \dot{\theta}_i = \omega_i + \lambda \sum_{j=1}^{N} A_{ij}\,\sin(\theta_j-\theta_i),
  \label{eq:kuramoto_network}
\end{equation}
where $\lambda$ is the coupling strength. The topology of the network strongly affects the onset of synchronisation. Within a heterogeneous mean-field approximation, in which nodes
with the same degree $k$ are assumed to behave statistically in the same way, the critical coupling for uncorrelated networks reads~\cite{Ichinomiya2004}
\begin{equation}
  \lambda_c = \frac{2}{\pi g(0)}\,\frac{\langle k\rangle}{\langle k^2\rangle},
  \label{eq:lambdac_network}
\end{equation}
which generalises Eq.~\eqref{eq:Kc}. A refined estimate, which also accounts for degree correlations, relates the threshold to the largest eigenvalue of the adjacency
matrix~\cite{Restrepo2005}. According to Eq.~\eqref{eq:lambdac_network}, synchronisation
is favoured by degree heterogeneity: in scale-free networks with degree distribution $P(k)\sim k^{-\mu}$ and $2<\mu\le3$, the second moment $\langle k^2\rangle$ diverges
with the network size, and the threshold vanishes in the thermodynamic limit, the highly connected nodes, or hubs, acting as seeds of synchronisation. The accuracy of the
mean-field prediction, however, depends on the details of the network, and deviations are observed for strongly heterogeneous topologies~\cite{Rodrigues2016}. This effect is illustrated in Fig.~\ref{fig:kur_networks}, where a scale-free network starts to synchronise at a coupling sensibly lower than a random network with the same average degree, in fair agreement with Eq.~\eqref{eq:lambdac_network}. Notice, however, that at larger couplings the homogeneous network attains a higher degree of coherence: in the scale-free network the many poorly connected nodes are only weakly coupled to the synchronised core, so that hubs favour the onset of synchronisation but not its completion.

Other structural features, such as the presence of shortcuts in small-world networks~\cite{Hong2002}, the level of clustering, and the organisation in communities, also shape the transition. In modular networks, in particular, synchronisation proceeds hierarchically, first within densely connected communities and then across them, so that the synchronisation dynamics
reveals the different topological scales of the network~\cite{Arenas2006}.

A remarkable effect of the interplay between dynamics and topology is \emph{explosive synchronisation}~\cite{GomezGardenes2011}. When the natural frequency of each oscillator is positively correlated with its degree, as for $\omega_i\propto k_i$ in a scale-free
network, the transition becomes discontinuous: the order parameter jumps abruptly at a critical coupling, and the forward and backward transitions occur at different values of
$\lambda$, delimiting a region of hysteresis where the incoherent and the synchronised states coexist. This behaviour is in sharp contrast with the continuous transition of the original model.

These results are particularly relevant for neuroscience, where Kuramoto oscillators are often placed on the network of anatomical connections among brain regions. The modular
and hierarchical organisation of the connectome has been shown to give rise to a rich synchronisation dynamics, in which partially synchronised states persist over extended
ranges of the coupling, a feature which has been associated with the complexity of brain activity~\cite{Villegas2014}, and Kuramoto models on empirical connectomes reproduce
salient features of the functional connectivity observed at rest~\cite{Cabral2011}.

\section{Active rotators and excitatory--inhibitory populations}
\label{sec:kur_active}

In the Kuramoto model each unit rotates uniformly at its natural frequency, and the response to the coupling does not depend on the phase. Neurons behave differently. A
neuron at rest does not oscillate, but responds to a sufficiently strong stimulus by emitting an action potential, after which it returns to rest: it is an \emph{excitable}
unit. When driven by a constant input, the same neuron can fire periodically, and its response to incoming stimuli depends strongly on the phase of its firing cycle. A
minimal phase model accounting for both features is the \emph{active rotator}, introduced
by Shinomoto and Kuramoto~\cite{ShinomotoKuramoto1986a,ShinomotoKuramoto1986b}:
\begin{equation}
  \dot{\phi} = \omega - b\,\sin\phi .
  \label{eq:active_rotator}
\end{equation}
For $|\omega|>b$ the phase rotates non-uniformly, slowing down near $\phi=\pi/2$, and the unit behaves as an oscillator. For $|\omega|<b$ two fixed points appear, a stable one, representing the resting state, and an unstable one, which acts as a threshold: a perturbation pushing the phase beyond the threshold produces a full rotation before the unit relaxes back to rest, i.e.\ a pulse. The transition between the
two regimes occurs through a saddle-node bifurcation on the invariant circle, the same mechanism that characterises the onset of repetitive firing in the so-called class~1
neurons. Accordingly, Eq.~\eqref{eq:active_rotator} is equivalent, up to a change of variables, to the theta-neuron model of Ermentrout and Kopell~\cite{ErmentroutKopell1986},
the canonical model for class~1 excitability.

Populations of globally coupled active rotators display a rich collective behaviour~\cite{ShinomotoKuramoto1986a,SakaguchiKuramoto1986}. Depending on the parameters, the population can settle into a stationary state, in which the units are pinned close to their resting phases, or into a state of collective oscillations, in
which a macroscopic fraction of units fires synchronously and periodically; transitions between these regimes may occur even when the individual units are excitable, as a result of the cooperative effect of the coupling. In the original analysis, disorder was introduced through random forces acting on the units; in spatially extended systems with short-range coupling, macroscopic in-phase oscillations turn out to be impossible in one and two dimensions~\cite{ShinomotoKuramoto1986b}. Models of pulse-coupled oscillators and excitable units, in which each unit affects the others only when it fires, were analysed along similar lines in Ref.~\cite{Kuramoto1991}. Taken together,
these works show that a faithful phase description of neurons requires two ingredients absent in the Kuramoto model: a non-uniform phase dynamics, and an interaction that
depends on the phase of the receiving unit, as quantified by its phase response curve.

The neocortex is however composed of excitatory and inhibitory neurons, and a natural step towards neural applications is to consider two interacting populations of oscillators.
The problem was first addressed by Okuda and Kuramoto for two symmetrically coupled populations of identical oscillators~\cite{OkudaKuramoto1991}. When the two populations
have different mean frequencies, and the coupling functions include a phase shift $\alpha$, which accounts, e.g., for transmission delays, the dynamics turns out to be
much richer than that of a single population~\cite{MontbrioKurthsBlasius2004}. Several
types of bistability, higher-order entrainment between the two populations, and different routes to their mutual synchronisation are found, as the coupling strengths and the phase shift are varied.

The specific role of inhibition was investigated by Shimokawa and Shinomoto~\cite{ShimokawaShinomoto2006}, who asked whether inhibitory neurons hinder the emergence of synchrony among excitatory neurons or rather facilitate it. In a two-population
phase model with sinusoidal interactions, both scenarios are possible: in the absence of phase shift, inhibitory neurons simply depress the collective synchronisation of the
excitatory population, while with a finite phase shift they can enhance it. Simulations with interaction functions derived from the phase response curves of more realistic
neuron models indicate that the facilitating effect prevails~\cite{ShimokawaShinomoto2006}.

These studies leave open a fundamental question. In large neuronal networks, one of the best established mechanisms for the generation of rhythms is the feedback loop between
fast excitation and slower inhibition: excitatory neurons recruit inhibitory neurons, which in turn transiently silence the excitatory population, until the inhibition wears
off and a new cycle begins~\cite{Borgers2003,BrunelWang2003,BuzsakiWang2012}. Whether a model of the Kuramoto type can account for this mechanism, while retaining its analytical tractability, was addressed by Montbri\'o and Paz\'o~\cite{MontbrioPazo2018}.

\begin{figure}[htbp]
  \centering
  \includegraphics[width=0.8 \linewidth]{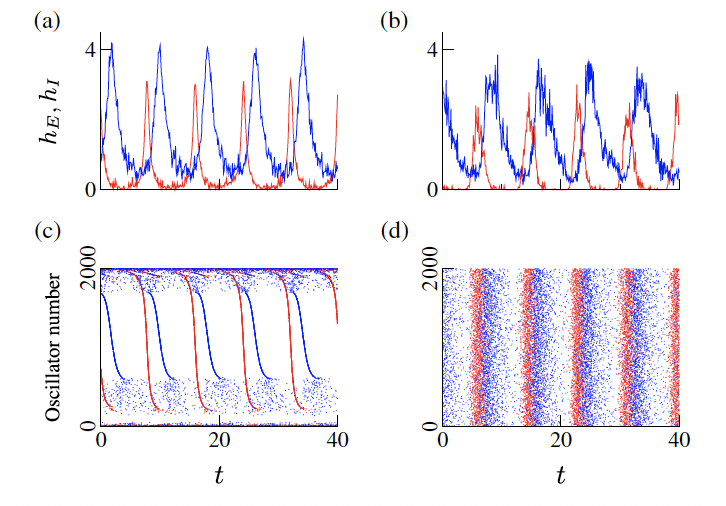}
  \caption{Excitation--inhibition-based oscillations in a network of $N=2000$ excitatory
    and $N=2000$ inhibitory pulse-coupled Winfree oscillators, Eq.~\eqref{eq:EI_Winfree},
    with $\bar{\omega}_E=1.5$, $\bar{\omega}_I=0.5$, $K_{EI}=K_{IE}=0.5$ and
    $K_{EE}=K_{II}=0$. \textbf{(a), (b)} Time series of the mean fields $h_E$ (red) and
    $h_I$ (blue). \textbf{(c), (d)} Raster plots, where a point is drawn whenever the phase
    of an oscillator crosses a multiple of $2\pi$. In (a) and (c) the natural frequencies
    are Lorentzian distributed with half-width $\gamma=0.1$; in (b) and (d) the
    oscillators are identical and subject to independent noise, showing that heterogeneity
    and noise lead to the same collective rhythm. Reproduced from
    Ref.~\cite{MontbrioPazo2018} with permission.}
  \label{fig:MP_rhythms}
\end{figure}

The starting point of Ref.~\cite{MontbrioPazo2018} is a network of two populations, $\sigma\in\{E,I\}$, of $N$ pulse-coupled phase oscillators of the Winfree
type~\cite{Winfree1967,Ariaratnam2001}:
\begin{equation}
  \dot{\theta}^{\sigma}_i = \omega^{\sigma}_i
  + Q(\theta^{\sigma}_i)\,\left(K_{\sigma E}\,h_E - K_{\sigma I}\,h_I\right),
  \label{eq:EI_Winfree}
\end{equation}
where the natural frequencies $\omega^{\sigma}_i$ follow Lorentzian distributions of half-width $\gamma$ centred at $\bar{\omega}_\sigma$, and $K_{\sigma\sigma'}\ge0$ are the
coupling strengths. Each oscillator emits a pulse when its phase crosses a multiple of $2\pi$, and the mean fields $h_\sigma = N^{-1}\sum_j P(\theta^{\sigma}_j)$ are the
population-averaged pulse activities, $P(\theta)$ being a narrow, pulse-like function. Excitatory pulses advance the phases of the receiving oscillators and inhibitory pulses
delay them, according to the phase response curve $Q(\theta)=1-\cos\theta$, which is that of the theta neuron and is characteristic of class~1 neurons. As shown in
Fig.~\ref{fig:MP_rhythms}, this network displays oscillations which are entirely due to the interplay between excitation and inhibition, even in the absence of self-coupling within
each population: each cycle starts with the synchronous firing of a cluster of excitatory oscillators, which is followed by the synchronous firing of the inhibitory ones.

For weak coupling and nearly identical oscillators, the fast phase dependence of the interaction can be averaged out, and Eq.~\eqref{eq:EI_Winfree} reduces to a two-population
Kuramoto model, the EI-KM~\cite{MontbrioPazo2018}:
\begin{equation}
  \dot{\theta}^{\sigma}_i = \tilde{\omega}^{\sigma}_i
  - \frac{1}{N}\sum_{j=1}^{N}\left[K_{\sigma E}\cos(\theta^{\sigma}_i-\theta^{E}_j)
  - K_{\sigma I}\cos(\theta^{\sigma}_i-\theta^{I}_j)\right],
  \qquad
  \tilde{\omega}^{\sigma}_i = \omega^{\sigma}_i + K_{\sigma E} - K_{\sigma I},
  \label{eq:EI_KM}
\end{equation}
written here for infinitely narrow pulses. Two features distinguish the EI-KM from the two-population Kuramoto models previously studied. First, the couplings shift the natural
frequencies of the two populations in opposite directions: excitation speeds oscillators up, inhibition slows them down. Second, the interaction is a cosine rather than a sine
function. A cosine coupling alone does not promote synchronisation; it is only the combined action of the positive (excitatory) and negative (inhibitory) cross-couplings that synchronises the oscillators. In the EI-KM, synchrony is therefore a genuinely cooperative
effect of the two populations, in agreement with the excitation--inhibition feedback mechanism.

\begin{figure}[htbp]
  \centering
  \includegraphics[width=0.8\linewidth]{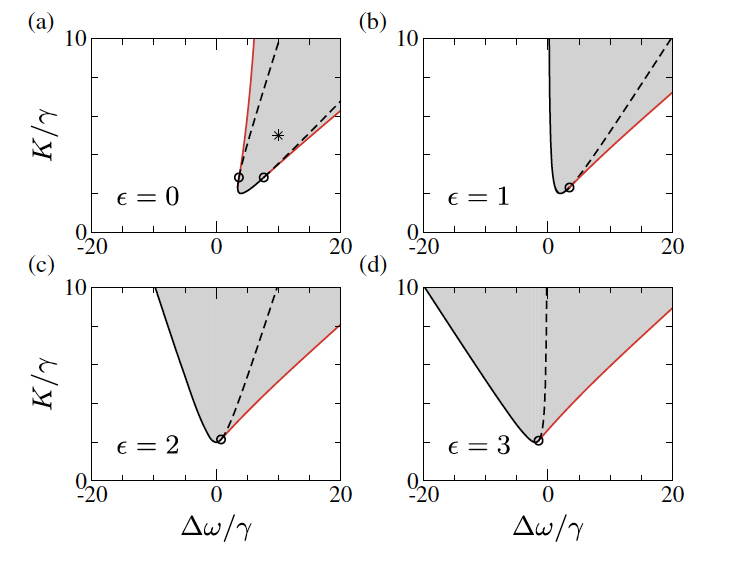}
  \caption{Phase diagrams of the EI-KM, Eq.~\eqref{eq:EI_KM}, in the plane of the frequency mismatch $\Delta\omega$ and of the cross-coupling strength $K$, both rescaled by the width $\gamma$ of the frequency distributions, for self-coupling
    ratios \textbf{(a)} $\epsilon=0$, \textbf{(b)} $\epsilon=1$, \textbf{(c)} $\epsilon=2$ and \textbf{(d)} $\epsilon=3$. Grey regions correspond to stable synchronisation; in the regions bounded by black dashed and red lines, synchronisation and incoherence are
    both stable. Black lines represent the boundary of Eq.~\eqref{eq:EIKM_boundary}, solid and dashed portions indicating super- and subcritical bifurcations, respectively; red lines are saddle-node bifurcations. Reproduced from Ref.~\cite{MontbrioPazo2018} with
    permission.}
  \label{fig:MP_phase_diagrams}
\end{figure}

The model can be analysed in the thermodynamic limit along the lines of Section~\ref{sec:kur_classic}. Considering symmetric cross-couplings, $K_{EI}=K_{IE}\equiv K$, and self-couplings $K_{EE}=K_{II}\equiv\epsilon K$, the incoherent
state becomes unstable on a family of hyperbolas in the plane of the frequency mismatch $\Delta\omega=\bar{\omega}_E-\bar{\omega}_I$ and of the coupling strength,
\begin{equation}
  \frac{\Delta\omega}{\gamma} = (2-\epsilon)\,\frac{K}{\gamma}
  \pm\sqrt{\left(\frac{K}{\gamma}\right)^2-4}\, ,
  \label{eq:EIKM_boundary}
\end{equation}
which requires $K\ge2\gamma$~\cite{MontbrioPazo2018}. This condition is reminiscent of the
synchronisation threshold of the Kuramoto model, Eq.~\eqref{eq:r_lorentz}, but here $K$
measures the strength of the cross-coupling between excitation and inhibition rather than
that of the coupling within a population. Moreover, the threshold condition is not
sufficient: synchronisation is only achieved within a finite range of frequency mismatches. The self-coupling ratio $\epsilon$ controls this range. For $\epsilon\le1$,
incoherence is always stable when inhibitory oscillators are intrinsically faster than excitatory ones ($\Delta\omega<0$). Increasing $\epsilon$ extends the synchronisation
region towards negative values of $\Delta\omega$, since inhibitory self-coupling slows down the inhibitory oscillators while excitatory self-coupling speeds up the excitatory
ones. The resulting phase diagrams are shown in Fig.~\ref{fig:MP_phase_diagrams}. The transition to synchronisation is often subcritical, so that the synchronised state also exists, together with the incoherent one, in regions beyond the boundary of Eq.~\eqref{eq:EIKM_boundary}.

In the absence of noise, the dynamics of the EI-KM can be reduced exactly, by means of the Ott--Antonsen ansatz~\cite{OttAntonsen2008}, to two complex equations for the Kuramoto order parameters of the two populations, $Z_\sigma = R_\sigma e^{i\Psi_\sigma}$. This reduction
provides the full bifurcation diagram of the model, including the saddle-node bifurcations that delimit the regions of bistability, and yields two further results of physiological
relevance~\cite{MontbrioPazo2018}. First, the uniformly rotating solutions of the order parameters correspond to pulsatile oscillations of the population activities $h_\sigma$,
which can be expressed in closed form in terms of $Z_\sigma$. Second, the phase difference between the order parameters of the excitatory and inhibitory populations always lies in
the interval $(0,\pi)$: the excitatory population systematically leads the inhibitory one, as in the raster plots of Fig.~\ref{fig:MP_rhythms}. The EI-KM thus captures the
essential features of excitation--inhibition-based rhythms while preserving the analytical tractability of the original Kuramoto model, and provides a useful theoretical tool for the
analysis of large-scale neuronal oscillations~\cite{MontbrioPazo2018}. Related exact
low-dimensional descriptions of populations of pulse-coupled oscillators were obtained in Ref.~\cite{PazoMontbrio2014}.

\section{Avalanches and synchronisation transitions}
\label{sec:kur_avalanches}

Since their discovery in cortical slices~\cite{Beggs2003}, neuronal avalanches, i.e. cascades of activity whose sizes and durations are distributed as power laws, have been
regarded as a hallmark of criticality in brain dynamics. They have been mostly interpreted as the signature of a transition between a quiescent and an active phase, of the type
described by a critical branching process. A different perspective has emerged in recent years, according to which the critical point relevant for cortical dynamics is rather a
synchronisation transition, at whose edge scale-free avalanches coexist with incipient collective oscillations. Models of the Kuramoto type provide a natural framework to
explore this possibility.

A first indication comes from the Kuramoto model itself. Below the synchronisation threshold, the order parameter of a finite population does not vanish, but displays intermittent excursions due to ephemeral episodes of partial synchronisation among the oscillators, a manifestation of the finite-size fluctuations visible in Fig.~\ref{fig:kur_transition}(A). Defining avalanches as such excursions, Coleman et al.~\cite{Coleman2018} showed that the distributions of their sizes, durations and
heights, as well as their average temporal profiles, collapse onto universal scaling functions as the coupling approaches its critical value, with exponents consistent with the
scaling of the power spectrum of the order parameter. The Kuramoto model, although fully deterministic, thus belongs to the broad class of systems displaying avalanche dynamics
near a critical point, the fluctuations being solely due to the finiteness of the population.

\begin{figure}[htbp]
  \centering
  \includegraphics[width=\linewidth]{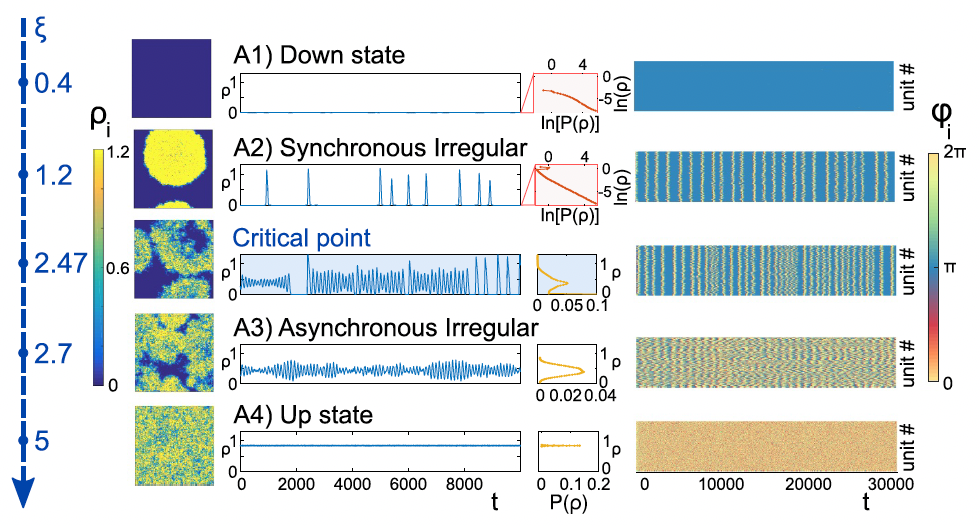}
  \caption{Phases of the mesoscopic Landau--Ginzburg model of cortical dynamics of Ref.~\cite{diSanto2018}, on a two-dimensional lattice of $N=128^2$ units. The baseline level of synaptic resources $\xi$ increases from top to bottom: $\xi=0.4$ (down state), $\xi=1.2$ (synchronous phase), $\xi=2.47$ (critical point for the considered size), $\xi=2.7$ (asynchronous phase) and $\xi=5$ (up state). First column: snapshots of the activity of the units. Second column: time series of the activity averaged over the whole network. Third column: stationary probability distribution of the global activity. Fourth column: activity of a sample of randomly chosen units, illustrating the different levels of synchronisation across the phases. Reproduced from Ref.~\cite{diSanto2018} with permission.}
  \label{fig:diSanto}
\end{figure}

The connection between avalanches and synchronisation in cortical dynamics was made explicit by di Santo et al.~\cite{diSanto2018}, by means of a mesoscopic model built
following the parsimony principle of Landau--Ginzburg theory. The basic units are local neural populations, whose activity obeys a Wilson--Cowan-like equation (see Section ~\ref{sec:wc}) coupled to the dynamics of the available synaptic resources, and which are arranged on a two-dimensional
lattice mimicking the cortical sheet. A key ingredient of the model is stochasticity. Each unit represents a small section of tissue containing a few thousand neurons, far from
the limit of infinitely large populations, and its activity is accordingly subject to fluctuations whose amplitude depends on the activity itself, i.e.\ to a multiplicative
noise. As the baseline level of synaptic resources is increased, the model displays a sequence of phases, illustrated in Fig.~\ref{fig:diSanto}: a down state with vanishing activity, a synchronous phase in which waves of activity transiently invade the whole system, an asynchronous phase with coexisting interfering waves, and an up state of
homogeneous self-sustained activity. Strikingly, avalanches with the size and duration exponents observed experimentally are not found at the transition between the quiescent
and the active phase, but at the edge of synchronisation, where network bursts start to superimpose and give rise to complex, nested oscillatory patterns~\cite{diSanto2018}. Scale-free avalanches thus emerge as episodes of marginal and
transient synchronisation against a background of irregular activity, reconciling the oscillatory nature of cortical dynamics with the presence of scale-free bursts.

The nature of the synchronisation transition turns out to be crucial. Buend\'ia et al.~\cite{Buendia2021} investigated populations of noisy active rotators of the type discussed in Section~\ref{sec:kur_active}, in which the onset of collective oscillations can occur through different bifurcations, corresponding to the two classical types of neuronal excitability: a Hopf bifurcation, as in class~2 excitability, or a saddle-node bifurcation on the invariant circle, as in class~1. Neither of these scenarios accounts for all the
empirical observations. Only at an unconventional transition of hybrid type, with mixed features of the two, do scale-free avalanches, incipient oscillations and bistability coexist~\cite{Buendia2021}. The structure of the network adds a further layer of richness. 

On synthetic networks capturing the hierarchical, modular and core--periphery organisation of the connectome, the synchronisation transition broadens into an extended Griffiths-like phase, in which intermediate and flexible levels of synchronisation persist over a wide range of parameters~\cite{Villegas2014,Buendia2022}. On empirical connectomes, and in the presence of an external drive, the scaling exponents of the avalanches become non-universal, and the temporal correlations of the activity can be directly compared with those measured in functional magnetic resonance imaging~\cite{Odor2023}.

This approach can be generalized to the case of two-population oscillators to verify the coexistence of synchronization and a scaling regime also in the presence of the inhibitory population, as observed in experimental cultures. This is obtained for an external drive whose amplitude depends on the activity of the inhibitory population \cite{Lucente26}. Also in this case, systems operate in a regime of self-organized bistability, at the boundary of synchronization where power-law avalanche regimes and oscillatory events naturally emerge. In fully excitatory networks
synchronization occurs with a higher frequency with respect to physiological systems, leading, as a consequence. to larger scaling erxponents for tha avalanche distributions.

In all these models, fluctuations play an essential role. In the Kuramoto model they stem from the finite number of oscillators; in the mesoscopic models of Refs.~\cite{diSanto2018,Buendia2021} they are introduced as stochastic terms, which trigger the avalanches and sustain the irregular background activity. In particular, the multiplicative noise adopted in Ref.~\cite{diSanto2018}, whose amplitude grows with the local activity, represents the intrinsic fluctuations of finite populations of neurons. When modelling experimental cultures, the presence of a random external noise, due for instance to spontaneous neurotransmitter release, is confirmed by different values of the Fano factor in experimetal samples. The implementation of a Poisson noise in the model is able to finely tune the value of the avalanche scaling exponents \cite{Lucente26}. The origin of endogenous noise, its derivation from a microscopic description of the neuronal dynamics, and its consequences on the collective behaviour of excitatory and inhibitory populations will be systematically addressed in Section~\ref{sec:wc}, within the framework of the stochastic Wilson--Cowan model.

\section{From single neurons to networks: integrate-and-fire models with dynamical synapses}
\label{sec:lif}

Neurons communicate by means of action potentials, or spikes: brief and stereotyped excursions of the membrane potential, of about $100$~mV and lasting about $1$~ms, which
propagate along the axon and trigger the release of neurotransmitters at the synapses with other neurons~\cite{Kandel2000}. At rest, the membrane potential is about $-70$~mV, maintained by the different concentrations of ions across the membrane and by the selective permeability of the membrane itself. Incoming synaptic inputs depolarise or
hyperpolarise the membrane, depending on whether they are excitatory or inhibitory. When the depolarisation exceeds a threshold, voltage-gated sodium channels open, the resulting inward current further depolarises the membrane in a positive feedback loop, and a spike is generated; the slower opening of potassium channels and the inactivation of sodium channels then bring the potential back to rest, after a short refractory period during which a new spike cannot be emitted.

The quantitative description of this mechanism was provided by Hodgkin and Huxley, on the basis of their experiments on the squid giant axon~\cite{Hodgkin1952}. The membrane
is modelled as a capacitor in parallel with ionic 
conductances,
\begin{equation}
  C\,\frac{dV}{dt} = -g_{\rm Na}\,m^3h\,(V-E_{\rm Na}) - g_{\rm K}\,n^4\,(V-E_{\rm K})
  - g_L\,(V-E_L) + I,
  \label{eq:HH}
\end{equation}
where $E_{\rm Na}$, $E_{\rm K}$ and $E_L$ are reversal potentials, $I$ is an external current, and the gating variables $m$, $h$ and $n$ obey first-order kinetics with
voltage-dependent rates. The four-dimensional Hodgkin--Huxley model reproduces the shape of the action potential and its main properties with remarkable accuracy, and remains the
reference for biophysically detailed descriptions of neurons. Its complexity, however, makes it hard to analyse and computationally demanding in large networks, which has
motivated the search for reduced models.

\begin{figure}[htbp]
  \centering
  \includegraphics[width=\linewidth]{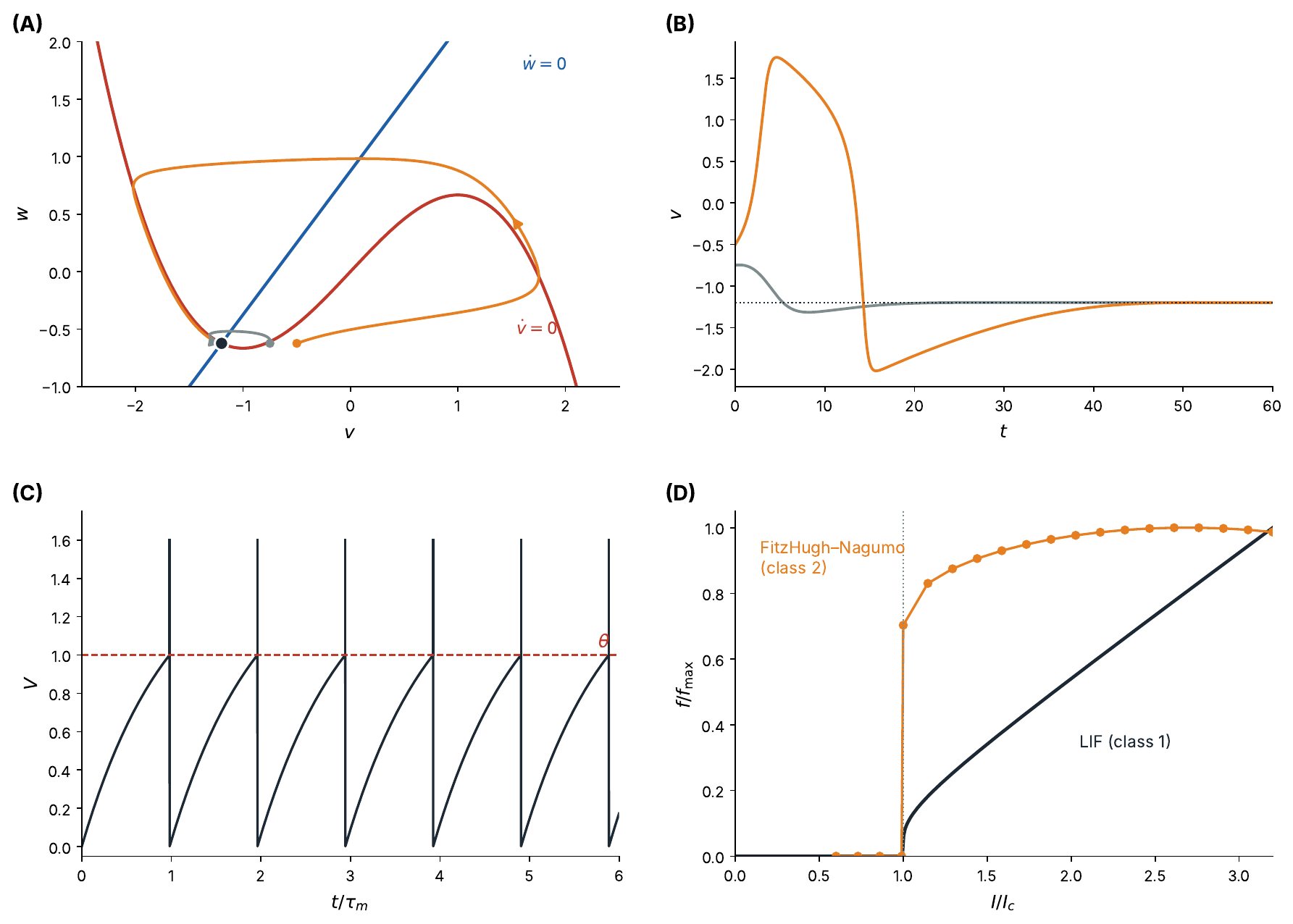}
  \caption{Single-neuron models.
    \textbf{(A)} Phase plane of the FitzHugh--Nagumo model, Eq.~\eqref{eq:FN}, in the
    excitable regime ($I=0$, $a=0.7$, $b=0.8$, $\varepsilon=0.08$). The red and blue lines
    are the nullclines of $v$ and $w$, respectively, and the black dot is the stable
    resting state. A perturbation of the resting state below threshold (grey,
    $\Delta v=0.45$) decays back to rest, while a perturbation above threshold (orange,
    $\Delta v=0.7$) produces a large excursion, i.e.\ a spike.
    \textbf{(B)} The corresponding time evolution of $v$; the dotted line marks the resting
    potential.
    \textbf{(C)} Membrane potential of a leaky integrate-and-fire neuron driven by a constant
    suprathreshold current ($RI/\theta=1.6$, no refractory period). Each time the potential
    reaches the threshold $\theta$ (dashed line) a spike is emitted, represented by a
    vertical bar, and the potential is reset.
    \textbf{(D)} Normalised frequency--current curves of the leaky integrate-and-fire model
    (black line) and of the FitzHugh--Nagumo model (orange symbols), as a function of the
    input current rescaled by its value $I_c$ at the onset of repetitive firing. The firing
    frequency of the leaky integrate-and-fire neuron vanishes continuously at the
    threshold, as for class~1 neurons, while the FitzHugh--Nagumo model starts firing at a
    finite frequency, as for class~2 neurons.}
  \label{fig:single_neuron}
\end{figure}

A key step was taken by FitzHugh~\cite{FitzHugh1961} and Nagumo et al.~\cite{Nagumo1962}, who observed that the essential features of excitability can be captured by a
two-dimensional system. In the FitzHugh--Nagumo model,
\begin{equation}
  \dot{v} = v - \frac{v^3}{3} - w + I, \qquad
  \dot{w} = \varepsilon\,(v + a - b\,w),
  \label{eq:FN}
\end{equation}
the fast variable $v$ plays the role of the membrane potential, while the slow recovery variable $w$ lumps together the effects of sodium inactivation and potassium activation;
the small parameter $\varepsilon$ sets the separation between their timescales. The model is best understood in the phase plane, Fig.~\ref{fig:single_neuron}(A). The nullcline of
$v$ is a cubic, while that of $w$ is a straight line. For $I=0$ they intersect at a single stable fixed point on the left branch of the cubic, the resting state. A small
perturbation of $v$ decays back to rest. A perturbation exceeding a threshold, determined by the middle branch of the cubic, drives instead the system along a large excursion: $v$
jumps to the right branch of the cubic, slowly descends along it as $w$ grows, jumps back to the left branch, and finally returns to rest. This excursion is the spike: its amplitude
is essentially independent of the size of the perturbation, which reflects the all-or-none character of the action potential [Fig.~\ref{fig:single_neuron}(B)]. When the external
current $I$ is increased, the fixed point moves onto the middle branch, where it becomes unstable, and the neuron fires periodically.

The way in which the resting state loses stability as the input current is increased shapes the response properties of the neuron. Already Hodgkin had classified neurons according to their frequency--current relation~\cite{Hodgkin1948}, and this classification was later rooted in bifurcation theory~\cite{Rinzel1998,Izhikevich2000,
Izhikevich2007}. In \emph{class~1} neurons, the onset of repetitive firing occurs through a saddle-node bifurcation on an invariant circle: the neuron can fire at arbitrarily low
frequencies, has a well-defined threshold, and acts as an \emph{integrator}, firing sooner when receiving inputs at higher rates. The theta neuron of Ermentrout and
Kopell~\cite{ErmentroutKopell1986}, equivalent to the active rotator of Section~\ref{sec:kur_active}, is the canonical model of this class. In \emph{class~2} neurons, the onset occurs through an Andronov--Hopf bifurcation: firing starts at a finite frequency, the threshold is not sharply defined, and the neuron acts as a \emph{resonator}, responding preferentially to inputs at a specific frequency. The
FitzHugh--Nagumo model, in its usual parametrisation, belongs to this class~\cite{Izhikevich2000}, as illustrated by its frequency--current curve in Fig.~\ref{fig:single_neuron}(D).

When the focus is on the collective dynamics of large networks, a further simplification is often adopted. Since the shape of the action potential is highly stereotyped, the
information conveyed by a neuron is encoded in the timing of its spikes rather than in their form. The spike can therefore be replaced by an instantaneous event, and only the
subthreshold dynamics of the membrane potential needs to be modelled explicitly. This is the idea behind the integrate-and-fire models, which date back to the work of Lapicque~\cite{Lapicque1907,Brunel2007} and are discussed in the next section. In the leaky integrate-and-fire (LIF) model the membrane potential integrates the input current
until it reaches a threshold, at which a spike is emitted and the potential is reset [Fig.~\ref{fig:single_neuron}(C)]. The firing frequency vanishes continuously at the
threshold current [Fig.~\ref{fig:single_neuron}(D)], so that the LIF neuron displays the integrator behaviour of class~1 neurons, although, strictly speaking, its onset of firing
is not described by a smooth bifurcation~\cite{Izhikevich2007}.

\section{The leaky integrate-and-fire model and the balance of excitation and inhibition}
\label{sec:lif_balance}

In the leaky integrate-and-fire (LIF) model~\cite{Lapicque1907,Burkitt2006,Gerstner2014},
the neuron is described by its membrane potential $V$ only, which obeys the equation of a leaky capacitor,
\begin{equation}
  \tau_m\,\frac{dV}{dt} = -(V - V_{\rm rest}) + R\,I(t),
  \label{eq:LIF}
\end{equation}
where $\tau_m=RC$ is the membrane time constant, typically of the order of $10$--$20$~ms, $V_{\rm rest}$ is the resting potential, $R$ the membrane resistance, and $I(t)$ the input
current. The nonlinear mechanism of spike generation is replaced by a threshold rule: when $V$ reaches the threshold $\theta$, a spike is emitted and the potential is reset to a value $V_r$, where it is held for a refractory period $\tau_{\rm ref}$. Under a constant input current, the time needed to charge the membrane from $V_r$ to $\theta$ can be computed explicitly, and the firing frequency reads
\begin{equation}
  f(I) = \left[\tau_{\rm ref} + \tau_m \ln\frac{R I + V_{\rm rest} - V_r}
  {R I + V_{\rm rest} - \theta}\right]^{-1}
  \quad \text{for } R I > \theta - V_{\rm rest},
  \label{eq:LIF_rate}
\end{equation}
and vanishes otherwise. As shown in Fig.~\ref{fig:single_neuron}(D), the frequency
vanishes continuously at the threshold current, while at large currents it saturates at
$1/\tau_{\rm ref}$. Despite its simplicity, the LIF model, possibly supplemented by adaptation currents or by a more realistic description of spike initiation, predicts the
spike times of cortical neurons driven by fluctuating currents with good accuracy~\cite{Gerstner2014}. Its main advantage is that it allows large networks to be simulated efficiently and, in many cases, to be treated analytically.

In a network, the input current of neuron $i$ is the sum of the contributions of all its presynaptic neurons. In the simplest description, each spike emitted by neuron $j$ at time
$t_j^k$ produces an instantaneous jump $J_{ij}$ in the membrane potential of the postsynaptic neuron, after a transmission delay $D$:
\begin{equation}
  R\,I_i(t) = \tau_m \sum_j J_{ij}\sum_k \delta\!\left(t-t_j^k-D\right) + R\,I_{\rm ext},
  \label{eq:LIF_input}
\end{equation}
with $J_{ij}>0$ for excitatory and $J_{ij}<0$ for inhibitory presynaptic neurons, in agreement with Dale's principle, according to which each neuron is either excitatory or
inhibitory towards all its targets. In the cortex, about $80\%$ of the neurons are excitatory and $20\%$ inhibitory. More realistic descriptions replace the instantaneous
jumps by synaptic currents or conductances with finite rise and decay times~\cite{Gerstner2014}.

Cortical neurons in vivo fire irregularly, at low rates, with interspike interval distributions close to those of a Poisson process~\cite{Softky1993}. This observation is puzzling at first sight. Each neuron receives inputs from thousands of other neurons, and if these inputs were independent and predominantly excitatory, their sum would be a large current with small relative fluctuations: the neuron would be driven far above threshold and would fire at a high, regular rate, as in Fig.~\ref{fig:single_neuron}(C). The solution of the puzzle lies in the balance between excitation and inhibition~\cite{Shadlen1998,vanVreeswijk1996,vanVreeswijk1998}.

In the theory of van Vreeswijk and Sompolinsky~\cite{vanVreeswijk1996,vanVreeswijk1998},
each neuron receives $K\gg1$ connections, and the synaptic strengths scale as $J\sim1/\sqrt{K}$. Excitatory and inhibitory inputs are then separately of order
$\sqrt{K}$, i.e.\ much larger than the distance between rest and threshold, but they cancel each other dynamically, leaving a net mean input of order one. Since the fluctuations of
the input are also of order one, the membrane potential hovers below threshold and spikes are triggered by fluctuations, which yields irregular and asynchronous firing at low
rates. The cancellation does not require any fine tuning of the parameters: it emerges self-consistently from the network dynamics, inhibitory activity adjusting to track the
excitatory one. In the limit of large $K$, the population rates are determined by linear equations, independently of the details of the single neuron, and respond rapidly and
linearly to changes in the external input. The chaotic, asynchronous state reached by the network in these conditions is called the \emph{balanced state}.

Brunel~\cite{Brunel2000} characterised the collective dynamics of sparse random networks of excitatory and inhibitory LIF neurons, of the type described by Eqs.~\eqref{eq:LIF}--\eqref{eq:LIF_input}. Each neuron receives $C_E$ excitatory and
$C_I=C_E/4$ inhibitory connections, as well as excitatory inputs from outside the network, modelled as independent Poisson spike trains. In the regime of many weak inputs, the
membrane potential of each neuron performs a diffusion process, whose drift and variance are determined self-consistently by the population rates~\cite{AmitBrunel1997}. The
analysis of this mean-field theory reveals a rich phase diagram as a function of the relative strength $g=|J_I|/J_E$ of inhibitory synapses and of the external drive:
\begin{itemize}
  \item when excitation dominates ($g<4$), the network enters a synchronous regular
    state, in which neurons fire at high rates, almost periodically and in synchrony;
  \item when inhibition dominates ($g>4$), the network settles into an asynchronous
    irregular state, which closely resembles the spontaneous activity of the cortex;
  \item for strong inhibition, the asynchronous state can be destabilised by a Hopf
    bifurcation, giving rise to synchronous irregular states, in which the population
    activity oscillates while individual neurons fire irregularly, at rates much lower than
    the frequency of the population rhythm; the oscillations are fast for strong external
    drive and slow for weak drive~\cite{BrunelHakim1999,Brunel2000}.
\end{itemize}
The emergence of fast collective oscillations from the interplay between excitation and
inhibition parallels the excitation--inhibition-based rhythms discussed in Section~\ref{sec:kur_active}.

The notion of balance has been extensively investigated, both theoretically and experimentally, and has acquired different meanings. It is useful to distinguish between a
\emph{global} balance, in which excitation and inhibition compensate each other on average across the network, and a \emph{detailed} balance, in which each neuron, or even each input pathway, receives matched excitation and inhibition~\cite{Hennequin2017}. Moreover, the
balance is said to be \emph{loose} when the net input remains comparable with the excitatory and inhibitory inputs, and \emph{tight} when the cancellation leaves a much
smaller residual, as in the large-$K$ limit of the balanced state~\cite{Deneve2016}.
Intracellular recordings show that cortical neurons indeed receive excitatory and inhibitory inputs that are strong, comparable in magnitude and tightly correlated in
time~\cite{Shu2003,Haider2006,Okun2008}. A related concept is that of inhibition-stabilised networks, in which recurrent excitation would be unstable on its own and the network is stabilised by feedback inhibition~\cite{Tsodyks1997ISN,Ozeki2009}.
In such networks, inhibition does not merely suppress activity, but shapes the response of the network to external inputs; for instance, through the non-normal structure of the
interactions, small differences between excitatory and inhibitory activities can be transiently amplified into large changes of the overall activity, a mechanism known as
balanced amplification~\cite{MurphyMiller2009}, which also appears in the stochastic population models discussed in Section~\ref{sec:linear}. How such a balance is established
and maintained in the presence of changing inputs, in particular through the plasticity of inhibitory synapses, is an active field of research~\cite{Hennequin2017}.

In the models considered so far, synaptic efficacies are fixed. Real synapses, however, change their efficacy dynamically, depending on the recent history of presynaptic
activity. As we shall see in the next sections, this property profoundly affects the collective dynamics of neural networks.

\section{Short-term synaptic plasticity}
\label{sec:lif_stp}

\begin{figure}[htbp]
  \centering
  \includegraphics[width=0.8\linewidth]{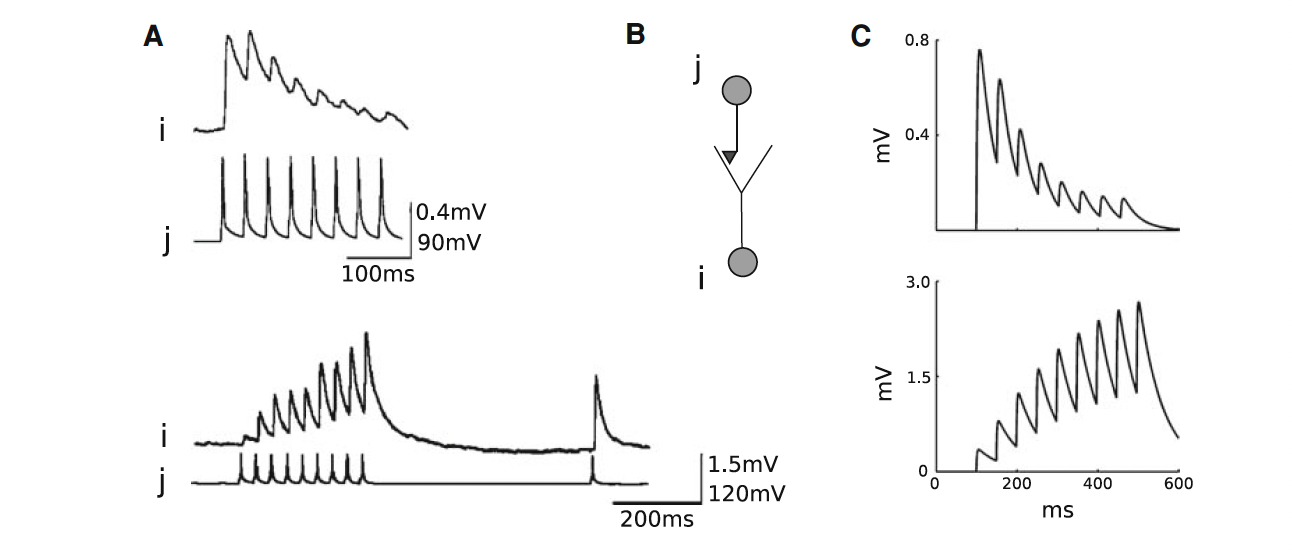}
  \caption{Short-term synaptic plasticity in experiments and in the Tsodyks--Markram model.
    \textbf{(a)} Experimental recordings from rat cortical slices: the amplitude of the
    postsynaptic potential evoked in neuron $i$ by successive spikes of the presynaptic
    neuron $j$ decreases for a depressing synapse (top) and increases for a facilitating
    one (bottom). \textbf{(b)} Schematic representation of the configuration.
    \textbf{(c)} Membrane potential of the postsynaptic neuron for repeated stimulations,
    obtained by simulating synapses obeying the Tsodyks--Markram model. Experimental
    results adapted from Ref.~\cite{Markram1998}. Reproduced from Ref.~\cite{Morrison2008}
    under the terms of the Creative Commons Attribution License.}
  \label{fig:stp}
\end{figure}

The efficacy of a synapse is not constant, but depends on the recent history of presynaptic activity. When a presynaptic neuron fires a train of spikes, the amplitude of
the postsynaptic response can decrease from one spike to the next, a phenomenon called short-term \emph{depression}, or increase, a phenomenon called short-term
\emph{facilitation}~\cite{ZuckerRegehr2002}. These changes build up within a few spikes and recover over timescales ranging from tens of milliseconds to seconds, hence the name of
short-term plasticity, to distinguish them from the long-lasting modifications of synaptic strength discussed below. Depression is dominant in synapses between cortical pyramidal
neurons, while facilitation is prominent, e.g., in synapses from pyramidal neurons onto some classes of inhibitory interneurons~\cite{Markram1998}, as illustrated in Fig.~\ref{fig:stp}(a).

The main mechanism underlying depression is the depletion of the pool of neurotransmitter vesicles available for release, while facilitation is mostly due to the accumulation of calcium in the presynaptic terminal, which increases the probability of release. Tsodyks and Markram proposed a phenomenological model that captures both effects
with a small number of variables~\cite{Tsodyks1997,Markram1998,Tsodyks1998}. The synaptic resources are distributed among three states: a fraction $x$ is available for release, a fraction $y$ is active, i.e.\ released in the synaptic cleft, and a fraction $z$ is inactive, i.e.\ being recovered, with $x+y+z=1$. Their dynamics reads
\begin{equation}
  \frac{dx}{dt} = \frac{z}{\tau_{\rm rec}} - u\,x\,\delta(t-t_{\rm sp}), \qquad
  \frac{dy}{dt} = -\frac{y}{\tau_{\rm in}} + u\,x\,\delta(t-t_{\rm sp}), \qquad
  \frac{dz}{dt} = \frac{y}{\tau_{\rm in}} - \frac{z}{\tau_{\rm rec}},
  \label{eq:TM}
\end{equation}
where $t_{\rm sp}$ are the times of the presynaptic spikes. At each spike, a fraction $u$ of the available resources is released; the active resources are inactivated with a fast
time constant $\tau_{\rm in}$, of a few milliseconds, and recover with a slow time constant $\tau_{\rm rec}$, of the order of hundreds of milliseconds. The postsynaptic
current is proportional to the active resources, $I_{\rm syn}(t) = A\,y(t)$, $A$ being the maximal synaptic efficacy. Since released resources need a time $\tau_{\rm rec}$ to be
recovered, a rapid succession of spikes progressively depletes the available pool and the response decreases, i.e.\ the synapse is depressing. Facilitation is accounted for by
letting the release fraction $u$ itself become dynamical: $u$ is increased by each spike, $u \to u + U(1-u)$, and relaxes towards its baseline value $U$ with a time constant
$\tau_{\rm facil}$~\cite{Markram1998,Tsodyks1998}. The interplay between facilitation and depression is controlled by the parameters $U$, $\tau_{\rm rec}$ and $\tau_{\rm facil}$:
small values of $U$ and large values of $\tau_{\rm facil}$ yield facilitating synapses, while large $U$ and $\tau_{\rm rec}\gg\tau_{\rm facil}$ yield depressing ones. Fitted to
experimental data, the model reproduces the postsynaptic responses to arbitrary presynaptic spike trains with remarkable accuracy~\cite{Tsodyks1997,Markram1998}, as shown
in Fig.~\ref{fig:stp}(c). The model is readily embedded in networks of integrate-and-fire neurons~\cite{Tsodyks2000,Morrison2008}, and the resulting networks are usually referred to as Tsodyks--Uziel--Markram (TUM) networks. A rate formulation, in which the presynaptic
spike train is replaced by the firing rate $r(t)$, as in
$\dot{x} = (1-x)/\tau_{\rm rec} - u\,x\,r(t)$ in the limit of fast inactivation, allows short-term plasticity to be included in population models~\cite{Tsodyks1998}; it is the
form adopted in the mesoscopic model of Ref.~\cite{diSanto2018} and in the generalised
Wilson--Cowan model mentioned in Section~\ref{sec:mf}.

Short-term plasticity endows synapses with a temporal filtering capability. For a
depressing synapse driven by a regular spike train at rate $r$, the stationary response per
spike decreases as $1/r$ for rates larger than a limiting frequency of the order of
$1/(U\tau_{\rm rec})$, so that the average postsynaptic current saturates: the synapse no
longer transmits information about the absolute presynaptic rate, but responds to its
changes, effectively acting as a detector of transient variations of
activity~\cite{Tsodyks1997,Abbott1997}. Depressing synapses therefore implement a form of
gain control, whereby the response to a presynaptic neuron is normalised by its own
recent activity~\cite{Abbott1997}. Facilitating synapses, conversely, favour the
transmission of high-frequency bursts, so that the same presynaptic neuron can convey
different signals to different targets, depending on the properties of the
synapses~\cite{Markram1998}.

At the network level, the effects of short-term plasticity are even more dramatic. In
attractor neural networks, synaptic depression destabilises the stored memories and gives
rise to a new class of dynamical memories, in which the network switches between
different patterns of activity; facilitation, in turn, helps restoring the storage
capacity and enhances memory retrieval~\cite{TorresKappen2013}. The interplay between
depression and the recovery of synaptic resources may also generate spontaneous
transitions between up and down states, with broadly distributed residence
times~\cite{TorresKappen2013}, while facilitation has been proposed as a mechanism for
working memory based on synaptic, rather than spiking, activity~\cite{Mongillo2008}. Most
importantly for the present review, short-term depression can induce the spontaneous
emergence of population bursts in recurrent networks~\cite{Tsodyks2000}, and shapes the
rich repertoire of collective regimes discussed in the next section.

Besides these transient changes, synaptic efficacies undergo long-lasting modifications,
which are believed to be the substrate of learning and memory. In spike-timing-dependent
plasticity (STDP), the change of a synaptic weight depends on the relative timing of pre-
and postsynaptic spikes: a synapse is typically potentiated when the presynaptic spike
precedes the postsynaptic one by a few tens of milliseconds, and depressed when the
order is reversed~\cite{Markram1997,BiPoo1998}. A variety of phenomenological models of
STDP, compatible with integrate-and-fire neurons, have been
developed~\cite{Morrison2008}. The plasticity of inhibitory synapses has also been shown to
play a central role in establishing and maintaining the balance between excitation and
inhibition~\cite{Vogels2011,Hennequin2017}. Long-term plasticity operates on much slower
timescales than the collective dynamics considered here, and will not be further
discussed.

\section{Emergent collective regimes in networks of LIF neurons with dynamical synapses}
\label{sec:lif_regimes}

\subsection{Population bursts}

\begin{figure}[htbp]
  \centering
  \includegraphics[width=0.8\linewidth]{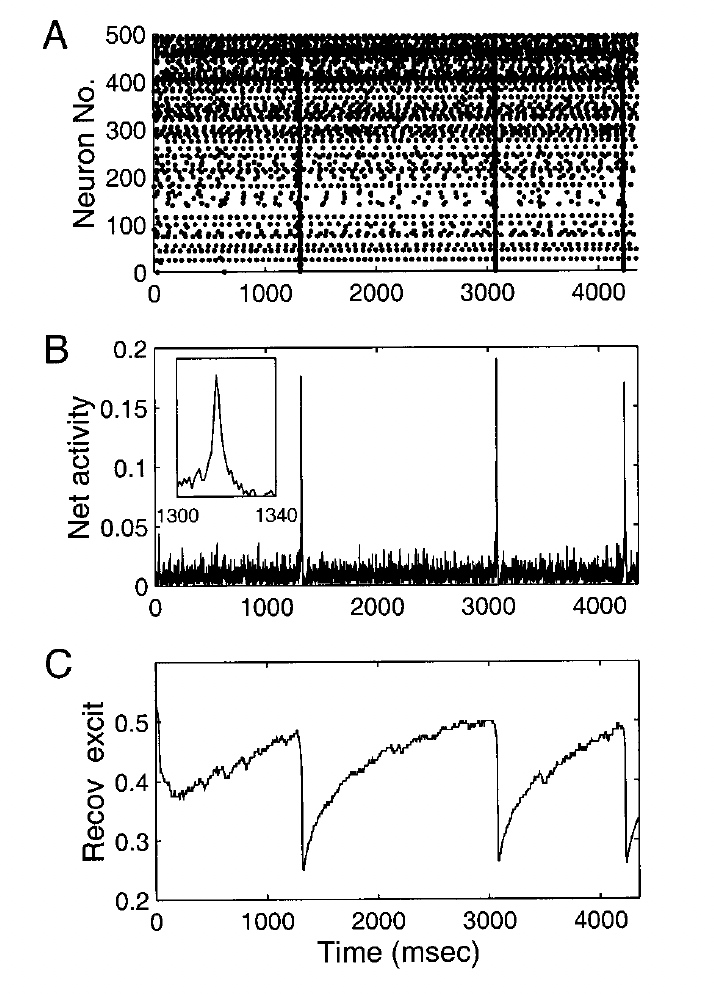}
  \caption{Population bursts in a network of $400$ excitatory and $100$ inhibitory LIF neurons with dynamical synapses. \textbf{(A)} Spike trains of every fifth neuron
    over a time window of $4.3$~s; a dot marks each spike. \textbf{(B)} Network activity, i.e.\ the fraction of neurons firing in consecutive bins of $1$~ms; the inset shows the activity in a window of $40$~ms around a population burst. \textbf{(C)} Average fraction of synaptic resources in the recovered state, which is rapidly depleted during each burst and slowly recovers in between. Reproduced from Ref.~\cite{Tsodyks2000} with
    permission.}
  \label{fig:TUM_bursts}
\end{figure}

The interplay between spiking dynamics and short-term synaptic plasticity was first investigated by Tsodyks, Uziel and Markram~\cite{Tsodyks2000}, who simulated a network of
$400$ excitatory and $100$ inhibitory LIF neurons, randomly connected with probability $0.1$, through synapses obeying Eqs.~\eqref{eq:TM}. Each neuron received a constant
background current, different from neuron to neuron, so that in the absence of interactions some neurons would fire spontaneously at low rates, while others would
remain silent. In the presence of depressing excitatory synapses, the network displays a striking behaviour, illustrated in Fig.~\ref{fig:TUM_bursts}: periods of asynchronous activity at low rates are interrupted, about once per second, by brief \emph{population bursts}, during which almost all neurons fire within a few milliseconds.

The mechanism is a direct consequence of synaptic dynamics. During the asynchronous phase, synaptic resources slowly recover, the effective strength of excitatory connections
increases, and the network approaches a state in which the firing of a few excitatory neurons can recruit the others, triggering an explosive, synchronous event. During the
burst, synaptic resources are rapidly depleted, the effective coupling drops, and activity terminates; a new cycle then begins~\cite{Tsodyks2000}. Synaptic depression thus acts as
an activity-dependent negative feedback, which allows synchronous events to emerge and terminate spontaneously. Inhibition is not necessary for this mechanism, but enlarges the range of parameters where population bursts occur. Bursts can also be triggered by external stimuli, in an all-or-none fashion, the response depending on which neurons are
stimulated, according to their spontaneous firing rates~\cite{Tsodyks2000}. Similar synchronous events, often referred to as network spikes or network bursts, are routinely
observed in cultures of cortical neurons.

\subsection{The repertoire of collective regimes}

A systematic analysis of the collective dynamics of TUM networks was carried out in a series of works, which considered random networks of excitatory LIF neurons, in the
dimensionless form~\cite{diVolo2013,Burioni2014}
\begin{equation}
  \dot{v}_i = a - v_i + \frac{g}{N}\sum_{j} \epsilon_{ji}\, y_j(t),
  \label{eq:LIF_TUM}
\end{equation}
where $v_i$ is the membrane potential of neuron $i$, rescaled so that the threshold is $v_{\rm th}=1$ and the reset value is $v_r=0$; $a>1$ is a constant external current, which
makes each isolated neuron fire periodically with period $T=\ln[a/(a-1)]$; $g$ is the coupling strength; $\epsilon_{ji}=1$ if neuron $j$ is connected to neuron $i$ and zero otherwise; and $y_j$ is the fraction of active resources of the synapses of neuron $j$, obeying Eqs.~\eqref{eq:TM}. In a dense random network each neuron receives a macroscopic
number of inputs, and the relevant topological feature is the normalised in-degree $\tilde{k}_i = k_i/N$, distributed according to $P(\tilde{k})$. The dynamics is controlled by
the coupling $g$, by the width of the in-degree distribution, and by the three timescales of the model: the period $T$ of the isolated neurons, the inactivation time $\tau_{\rm in}$
and the recovery time $\tau_{\rm rec}$ of the synaptic resources.

For $\tau_{\rm in}\lesssim T$, the network displays a \emph{quasi-synchronous} regime, characterised by recurrent synchronous events in which a large fraction of neurons fire
within a short time window, separated by uncorrelated firing
activity~\cite{diVolo2013,Burioni2014}. Neurons spontaneously split into two families, depending on their in-degree: \emph{locked} neurons, which fire periodically and take part
in the quasi-synchronous events, and \emph{unlocked} neurons, which fire irregularly in between them. The quasi-synchronous regime survives only if the in-degree distribution is
sufficiently narrow: for broader distributions the fraction of locked neurons vanishes, and the dynamics becomes asynchronous~\cite{Burioni2014}. The role of topology in shaping this behaviour is discussed in Section~\ref{sec:lif_inverse}.

\begin{figure}[htbp]
  \centering
  \includegraphics[width=0.7\linewidth]{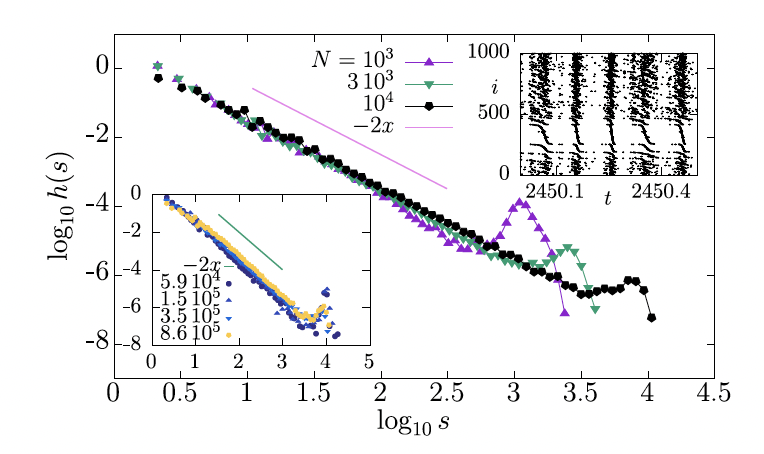}
  \caption{Avalanches in the bursty phase of a network of excitatory LIF neurons with
    short-term synaptic plasticity, Eq.~\eqref{eq:LIF_TUM}, with $\tau_{\rm in}=10^{-3}$
    and $g=3.5\times10^{5}$. Main panel: histogram of avalanche sizes $h(s)$ for several
    system sizes $N$, displaying a power-law decay followed by a peak associated with
    system-wide synchronous events. Upper inset: fragment of the raster plot. Lower inset:
    $\log_{10} h(s)$ for $N=10^4$ and different values of $g$ across the bursty phase.
    Reproduced from Ref.~\cite{Pittorino2017} with permission.}
  \label{fig:Pittorino}
\end{figure}

A further regime emerges when the synaptic timescales are well separated, $\tau_{\rm in}\ll T\ll\tau_{\rm rec}$, as appropriate for cortical synapses~\cite{Pittorino2017}. In a homogeneous network, in which all neurons have the same
in-degree, the neurons synchronise completely, and the dynamics reduces to that of a single neuron driven by its own synaptic activity. Sampling the dynamics at the firing times, one obtains a two-dimensional map for the interspike interval and the synaptic resources. As the coupling $g$ is increased, the periodic firing of the network undergoes a cascade of
period-doubling bifurcations, leading to a region of synchronous chaos, before a periodic regime with faster firing is recovered at strong coupling~\cite{Pittorino2017}. In the
presence of disorder in the in-degrees, the chaotic region of the homogeneous model turns into a genuinely new collective phase, intermediate between the quasi-synchronous and the
asynchronous ones. In this \emph{bursty} phase, the network activity is organised in avalanches of synchronous firing of variable size, whose distribution follows a power law,
$h(s)\sim s^{-\tau}$ with $\tau\simeq2$, approximately independent of the system size and of the coupling, followed by a peak corresponding to system-wide synchronous
events~\cite{Pittorino2017}. The bursty phase is chaotic, as revealed by a positive maximal Lyapunov exponent, and displays persistent temporal correlations and an enhanced
algorithmic complexity of the sequence of firing times, as shown in Fig.~\ref{fig:Pittorino}. The irregular, avalanche-like activity thus results from the combination of deterministic chaos, already present in the homogeneous model, and of the structural disorder of the network.

The presence of inhibitory neurons enriches this picture. In networks of excitatory and inhibitory LIF neurons with depressing and facilitating synapses, the fraction $f_I$ of
inhibitory neurons acts as a control parameter, and excitatory and inhibitory neurons display different dynamics, depending on their in-degree~\cite{diVolo2016}. When the synapses of the two populations have the same dynamics, a fraction of inhibitory neurons is equivalent to a dilution of the excitatory network, described by the effective in-degree
distribution $|f_E P_E(\tilde{k})-f_I P_I(\tilde{k})|$; when inhibitory synapses are facilitating, more complex phase diagrams arise~\cite{diVolo2016}.

It is instructive to compare this scenario with the other routes to scale-free avalanches
discussed in this review. Neuronal avalanches were first reproduced in network models of
spiking neurons by invoking self-organised criticality, the system being driven towards a
critical point by activity-dependent mechanisms such as synaptic plasticity or
depression~\cite{deArcangelis2006,Levina2007}. In the stochastic Wilson--Cowan model,
avalanches with the exponents of a critical branching process arise close to a critical
point, triggered by the intrinsic noise of finite populations
(Section~\ref{sec:multiplicative}), while in the mesoscopic models of
Section~\ref{sec:kur_avalanches} they emerge at the edge of a synchronisation transition. In
the TUM networks discussed here, scale-free avalanches are instead generated by a
deterministic, chaotic dynamics in the presence of quenched structural disorder, without
the need of noise, and are observed over an extended range of parameters rather than at an
isolated critical point; the different value of the avalanche exponent further suggests a
different mechanism. These distinct scenarios are not mutually exclusive, and assessing
which ingredients are actually at play in cortical dynamics remains an open question.

\subsection{Heterogeneous mean field and the inverse problem}
\label{sec:lif_inverse}

\begin{figure}[htbp]
  \centering
  \includegraphics[width=0.7\linewidth]{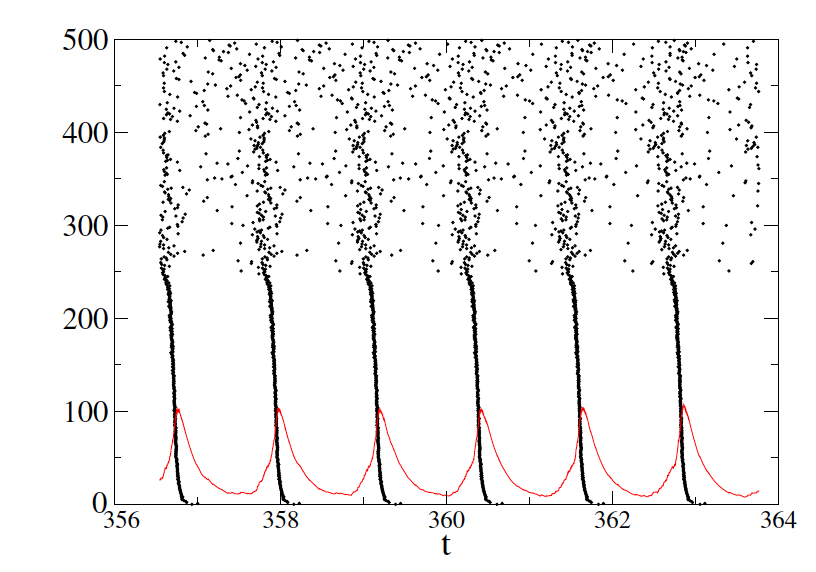}
  \caption{Raster plot of a network of $N=500$ excitatory LIF neurons with short-term
    synaptic plasticity, with a Gaussian in-degree distribution of mean
    $\langle\tilde{k}\rangle=0.7$ and standard deviation $0.077$. Neurons are ordered along the
    vertical axis according to their in-degree, and a dot marks each spike. The global field
    $Y(t)$, Eq.~\eqref{eq:global_field}, is superposed (red line, multiplied by $10^3$).
    Neurons with intermediate in-degree are locked and fire in the quasi-synchronous
    events, while those with large in-degree fire irregularly in between. Reproduced from
    Ref.~\cite{Burioni2014} under the terms of the Creative Commons License.}
  \label{fig:HMF_raster}
\end{figure}

The dependence of the collective dynamics on the in-degree distribution can be captured by
a heterogeneous mean-field (HMF) description~\cite{Burioni2014,diVolo2014}, similar in
spirit to the one used for epidemic spreading on networks. In dense random networks, the
synaptic input received by neuron $i$, $(g/N)\sum_j\epsilon_{ji}y_j$, can be approximated by
$g\tilde{k}_i\,Y(t)$, where
\begin{equation}
  Y(t) = \frac{1}{N}\sum_{j=1}^{N} y_j(t)
  \label{eq:global_field}
\end{equation}
is the global synaptic activity field. Neurons with the same in-degree then obey the same
equations, and the network is described by a continuum of classes labelled by $\tilde{k}$,
each driven by the same global field:
\begin{equation}
  \dot{v}_{\tilde{k}} = a - v_{\tilde{k}} + g\,\tilde{k}\,Y(t),
  \qquad
  Y(t) = \int P(\tilde{k})\,y_{\tilde{k}}(t)\,d\tilde{k},
  \label{eq:HMF}
\end{equation}
where the synaptic variables $y_{\tilde{k}}$ follow Eqs.~\eqref{eq:TM} with the spikes of the
class $\tilde{k}$. The HMF equations reproduce the dynamics of finite networks, and make the
origin of the quasi-synchronous regime transparent~\cite{Burioni2014,diVolo2014}: classes
with in-degree within a finite interval, $\tilde{k}_{c1}<\tilde{k}<\tilde{k}_{c2}$, lock to the
periodic component of the global field and fire in the quasi-synchronous events, while the
others are unlocked, as illustrated in Fig.~\ref{fig:HMF_raster}. The fraction of locked
neurons, i.e.\ the weight of $P(\tilde{k})$ in the locking interval, determines the amplitude
of the synchronous events, and decreases as the distribution broadens, until the
quasi-synchronous regime disappears.

The HMF equations also suggest a way to address a problem of great practical relevance.
Experimental techniques often give access to global signals, which reflect the average
activity of large populations of neurons, rather than to the activity of single neurons
and to the structure of their connections. The second of Eqs.~\eqref{eq:HMF} shows that the
global field is determined by the in-degree distribution. Conversely, if $Y(t)$ is known,
the first equation can be integrated for each class $\tilde{k}$, driven by the measured field,
yielding the synaptic activities $y_{\tilde{k}}(t)$; the second equation then becomes a linear
integral equation, a Fredholm equation of the first kind, for the unknown distribution
$P(\tilde{k})$. Its solution, obtained with suitable regularisation techniques, reconstructs the
in-degree distribution of the network from the knowledge of the global field
only~\cite{Burioni2014}. This \emph{global inverse problem} was successfully solved for
different classes of networks, with Gaussian, multimodal or power-law in-degree
distributions, and shown to be robust against noise in the global signal and disorder in
the external currents~\cite{diVolo2014}; it was then extended to networks of excitatory and
inhibitory neurons, recovering the in-degree distributions of both populations and the
fraction of inhibitory neurons~\cite{diVolo2016}.

\begin{figure}[htbp]
  \centering
  \includegraphics[width=\linewidth]{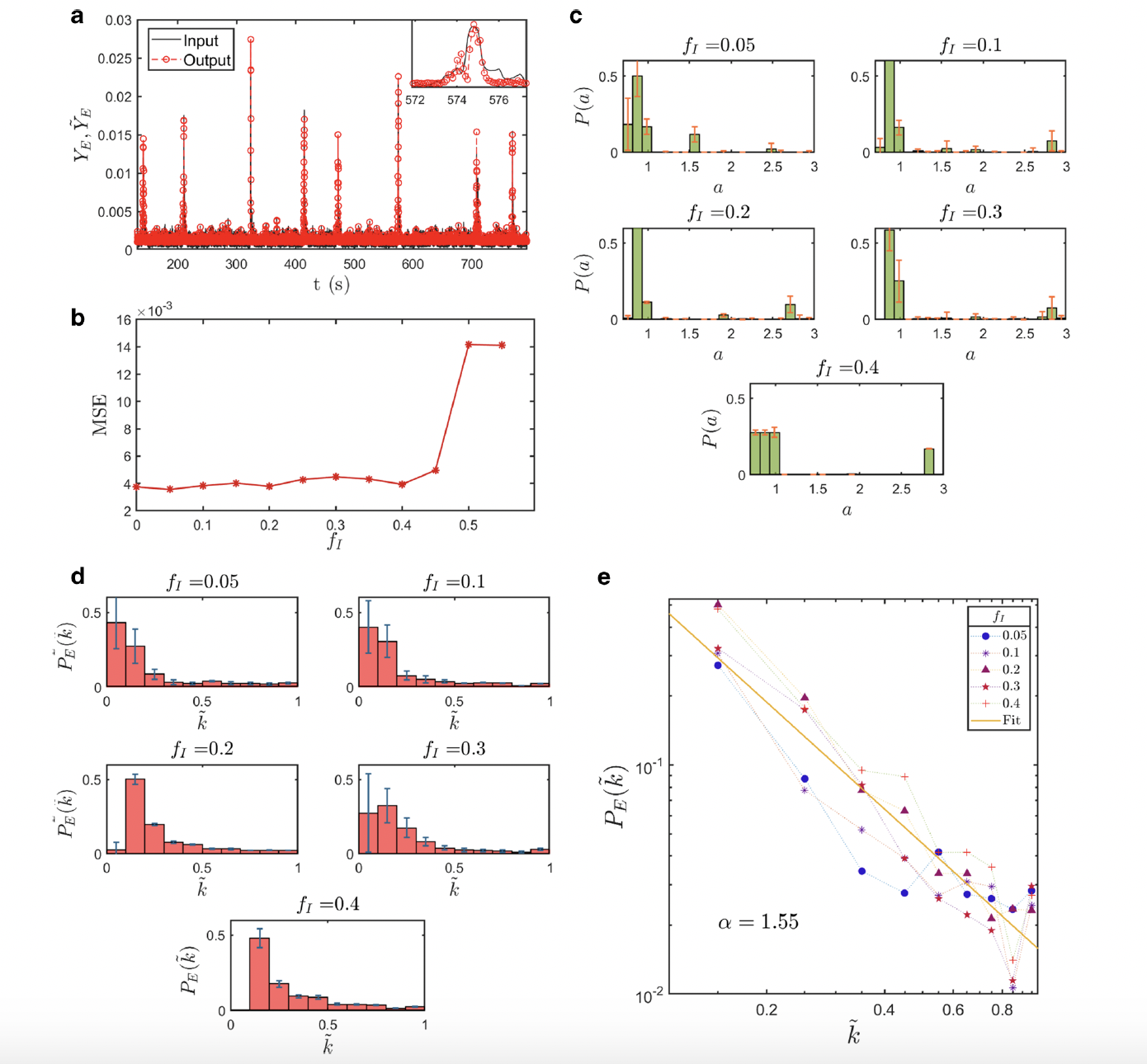}
  \caption{Reconstruction of structural and functional information from whole-brain
    calcium imaging of a zebrafish larva. \textbf{(a)} Global field obtained from the
    experimental raster plot, compared with the field generated by the reconstructed
    distributions, for a fraction $f_I=0.05$ of inhibitory neurons. \textbf{(b)} Mean square
    error of the reconstruction as a function of $f_I$. Further panels: reconstructed
    distributions of the external currents $P(a)$ and of the in-degrees of excitatory neurons
    $P_E(\tilde{k})$, the latter displaying a power-law decay for different values of $f_I$.
    Reproduced from Ref.~\cite{Chicchi2021} under the terms of the Creative Commons
    Attribution License.}
  \label{fig:zebrafish}
\end{figure}

To deal with experimental data, the procedure was further generalised by assigning each
neuron a different external current $a$, which sets its intrinsic excitability, and
organising neurons in classes labelled by both $\tilde{k}$ and $a$~\cite{Adam2020}. This
additional source of quenched disorder produces aperiodic global patterns resembling those
recorded in vivo, and the inversion returns both the in-degree distribution and the
distribution $P(a)$ of excitabilities. The method was applied to wide-field fluorescence
microscopy recordings of cortical activity in awake mice expressing a calcium
indicator, before and after a photothrombotic stroke induced in the primary motor
cortex~\cite{Adam2020}. Before the stroke, the reconstructed distribution of
excitabilities is narrow and peaked close to the firing threshold; immediately after the
stroke it broadens towards higher excitabilities, consistently with the hyperexcitability
reported in the region surrounding the lesion; and it progressively recovers its original
shape in the following weeks. In a subsequent work, the scheme was extended to networks of
excitatory and inhibitory neurons with heterogeneous currents, and applied to whole-brain
recordings of a zebrafish larva, obtained with a two-photon light-sheet
microscope~\cite{Chicchi2021}. The reconstructed in-degree distribution of excitatory neurons
displays a power-law decay, robust with respect to the assumed fraction of inhibitory
neurons, and region-specific distributions were obtained by partitioning the brain
according to an anatomical atlas, as shown in Fig.~\ref{fig:zebrafish}.

These applications illustrate how minimal models of spiking networks, combined with
mean-field techniques, can be used not only to rationalise the collective dynamics of
neural systems, but also as interpretative tools for experimental data. The reconstruction
relies, of course, on the assumptions of the underlying model, such as the dense and
uncorrelated character of the network, and on the identification of the measured signal
with the global synaptic field; within these limits, it provides structural and functional
information which would be hardly accessible to direct measurements.

\section{Deterministic and Stochastic populations dynamics: the Wilson-Cowan model}
\label{sec:wc}

The models discussed in the previous sections describe neural systems at the level of
individual units, either phase oscillators or spiking neurons. Already in networks of
spiking neurons, however, the collective dynamics could be understood in terms of a few
macroscopic quantities, such as the population activity or the global synaptic field of
Section~\ref{sec:lif_regimes}. Population models push this perspective further: rather than
following each neuron, they track the fraction of active neurons in each population,
discarding the identity of individual cells and retaining the distinction between
excitatory and inhibitory neurons. The prototype of this class is the Wilson--Cowan (WC)
model~\cite{Wilson1972,Wilson1973}, which describes the self-consistent dynamics of
interacting excitatory and inhibitory populations through a pair of ordinary differential
equations driven by sigmoidal response functions. Despite its simplicity, the WC model
displays a rich phenomenology, including multistability and limit-cycle oscillations, and
has become a cornerstone of the modelling of neural activity at the mesoscopic and
macroscopic scales~\cite{Destexhe2009}.

In its original formulation, the WC model is deterministic, and implicitly assumes
infinitely large populations. Real neural populations are finite, and the discreteness of
their constituents generates \emph{endogenous} fluctuations, which vanish only in the
continuum limit. This finite-size, or demographic, noise is not an external perturbation
superimposed on the deterministic dynamics, but an unavoidable consequence of the fact
that each neuron is an individual switching unit. As anticipated in
Section~\ref{sec:kur_avalanches}, intrinsic fluctuations play a central role in several
models of cortical dynamics. In population models they can drive transitions between
coexisting attractors, sustain collective oscillations that the deterministic dynamics
would damp out, and seed spatial patterns that have no counterpart in the deterministic
limit.

A systematic way to account for these effects is to formulate the WC model as a genuine
stochastic process, from which both the deterministic mean-field equations and a theory of
finite-size fluctuations emerge in a controlled way. Such a formulation, based on a
microscopic description of the transitions of individual neurons between an active and a
quiescent state, was developed in
Refs.~\cite{Benayoun2010,Zankoc2017,deCandia2021,Nandi2023} and defines the framework of
this part of the review. In Section~\ref{sec:chem} we introduce the microscopic model in
the language of chemical reactions, and derive the exact master equation in
Section~\ref{sec:master}. A Kramers--Moyal expansion yields a Fokker--Planck equation and
the associated non-linear Langevin equations with multiplicative noise
(Section~\ref{sec:KM}), whose deterministic limit recovers the WC equations
(Section~\ref{sec:mf}). We then illustrate the constructive role of endogenous noise,
first beyond the linear regime, with the example of noise-induced switching in a bistable
network (Section~\ref{sec:multiplicative}), and then within the linear noise approximation,
which accounts for noise-sustained oscillations (Section~\ref{sec:linear}). Finally, we
discuss spatially extended networks and the emergence of deterministic and stochastic
patterns (Section~\ref{sec:spatial}).

\section{Microscopic formulation: chemical-reaction scheme}
\label{sec:chem}

The fundamental entities of the model are individual neurons belonging to one of two families: \emph{excitatory} neurons, labelled $X$, and \emph{inhibitory} neurons,
identified by $Y$. Each neuron can be in one of two functional states: (i) \textbf{active} (firing, denoted by the subscript $a$): the neuron is currently generating action potentials and is in its refractory period; (ii) \textbf{quiescent} (at rest, denoted by the subscript $q$): the neuron is below threshold and not firing.

The four intertangled species are therefore $\Xa$ (active excitatory), $\Xq$ (quiescent excitatory),
$\Ya$ (active inhibitory), and $\Yq$ (quiescent inhibitory). In the following, we shall denote by $n_{\Xa}$,
$n_{\Xq}$, $n_{\Ya}$, $n_{\Yq}$ the respective occupation numbers at any given time.

A key structural assumption is that the \emph{total} size of each population is conserved, namely:
\begin{equation}
  n_{\Xa} + n_{\Xq} = N, \qquad
  n_{\Ya} + n_{\Yq} = M,
  \label{eq:conservation}
\end{equation}
where $N$ and $M$ are fixed positive integers. This \emph{finite carrying capacity} reflects a physiological constraint: the census of neurons in a cortical patch
does not change on the timescale of the dynamics. It is because of Eq.~\eqref{eq:conservation} that the state of the system is fully characterised by just two independent variables, which we choose as the \emph{number densities}
\begin{equation}
  x \equiv \frac{n_{\Xa}}{N}, \qquad y \equiv \frac{n_{\Ya}}{M}.
  \label{eq:densities}
\end{equation}
The transition rate of a quiescent neuron to the active state depends on the total synaptic drive it receives from the adjacent network units. For the excitatory population the effective input current is
\begin{equation}
  \sE = \omega_{EE}\,\frac{n_{\Xa}}{N}
        - \omega_{EI}\,\frac{n_{\Ya}}{M}
        + h_E
      = \omega_{EE}\,x - \omega_{EI}\,y + h_E,
  \label{eq:sE}
\end{equation}
while for the inhibitory population
\begin{equation}
  \sI = \omega_{IE}\,\frac{n_{\Xa}}{N}
        - \omega_{II}\,\frac{n_{\Ya}}{M}
        + h_I
      = \omega_{IE}\,x - \omega_{II}\,y + h_I.
  \label{eq:sI}
\end{equation}
Here the coupling constants $\omega_{EE},\omega_{IE}>0$ measure the excitatory-to-excitatory and the excitatory-to-inhibitory synaptic strengths, $\omega_{EI},\omega_{II}>0$ are the corresponding inhibitory weights (the net inhibitory sign is already encoded in the minus signs in Eqs.~\eqref{eq:sE} -\eqref{eq:sI}), and $h_{E,I}$ stands for the external inputs or biases.

\begin{figure}[htbp]
  \centering
  \includegraphics[width=0.38\linewidth]{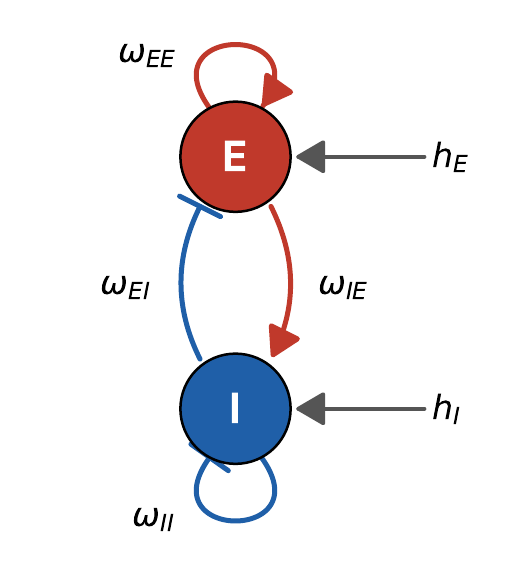}
  \caption{Schematic representation of the Wilson--Cowan model for a single population of excitatory (E, red) and inhibitory (I, blue) neurons. Arrows with pointed heads denote excitatory interactions, arrows with flat heads inhibitory ones. The synaptic weights $\omega_{EE}$ and $\omega_{II}$ account for the recurrent self-interactions within each population, while $\omega_{IE}$ and $\omega_{EI}$ measure the strength of the excitatory drive exerted by E on I and of the inhibition exerted by I on E, respectively. The constants $h_E$ and $h_I$ represent external inputs. The corresponding synaptic currents are given in Eqs.~\eqref{eq:sE} and \eqref{eq:sI}.}
  \label{fig:microcircuit}
\end{figure}

The stochastic dynamics under examination is governed by the following minimal set of \emph{birth-and-death reactions} \cite{Zankoc2017,Benayoun2010}:
\begin{equation}
  \begin{aligned}
    \Xq &\xrightarrow{\;\fE(\sE)\;} \Xa, \\[4pt]
    \Xa  &\xrightarrow{\;\alpE\;}      \Xq, \\[4pt]
    \Yq &\xrightarrow{\;\fI(\sI)\;} \Ya, \\[4pt]
    \Ya  &\xrightarrow{\;\alpI\;}      \Yq.
  \end{aligned}
  \label{eq:reactions}
\end{equation}
The first pair describes the dynamics of the excitatory population: a quiescent neuron is activated at a rate $\fE(\sE)$ that depends non-linearly on the synaptic
drive, while an active neuron decays back to quiescence at the constant rate $\alpE$. The second pair has the analogous structure for the inhibitory population.

The \emph{firing-rate functions} $\fE$ and $\fI$ are \emph{sigmoid} (S-shaped) functions that map the input currents to activation rates in $[0,1]$. A common choice, used throughout this review, is
\begin{equation}
  f_k(s_k) = f_k^{(1)} + f_k^{(2)}\tanh\!\bigl(\beta_k\,s_k\bigr),
  \qquad k\in\{E,I\},
  \label{eq:sigmoid}
\end{equation}
with $f_k^{(1)}$ setting the residual activity at zero input, $f_k^{(2)}$ the amplitude, and $\beta_k$ the gain. The precise functional form is not essential for the derivations reported below, what matters is that $f_k$ is smooth, bounded, and positive.

Each reaction in Eq.~\eqref{eq:reactions} yields a \emph{transition rate} in the microscopic Markov process. Working in terms of the density variables $(x,y)$, the four rates stand \cite{Zankoc2017}:
\begin{equation}
\begin{aligned}
  T_1\!\left(x+\tfrac{1}{N},y\,\big|\,x,y\right) &= (1-x)\,\fE(x,y), \\[3pt]
  T_2\!\left(x-\tfrac{1}{N},y\,\big|\,x,y\right) &= \alpE\,x,          \\[3pt]
  T_3\!\left(x,y+\tfrac{1}{M}\,\big|\,x,y\right) &= (1-y)\,\fI(x,y),   \\[3pt]
  T_4\!\left(x,y-\tfrac{1}{M}\,\big|\,x,y\right) &= \alpI\,y.
\end{aligned}
\label{eq:rates}
\end{equation}
Here $T_1$ is the rate at which one quiescent excitatory neuron becomes active (raising
$x$ by $1/N$); the factor $(1-x)$ is the fraction of quiescent excitatory neurons and encodes the finite carrying capacity, as introduced above. The remaining three rates have the analogous
interpretation. Note that the state space is the lattice
\begin{equation}
  \bigl\{(x,y) : x = k/N,\; k=0,\ldots,N;\; y = l/M,\; l=0,\ldots,M\bigr\}.
\end{equation}

\section{The master equation}
\label{sec:master}
Let $P(x,y,t)$ denote the probability that the system is in the state $(x,y)$ at time $t$. Because the reactions \eqref{eq:reactions} define a continuous-time Markov process
on the discrete lattice, the evolution of $P$ is governed by a \emph{master equation}, which balances probability currents in and out of each state. In formulae:
\begin{equation}
\begin{aligned}
  \frac{\pd P(x,y,t)}{\pd t} =\;&
     T_1\!\left(x,y\,\big|\,x-\tfrac{1}{N},y\right)P\!\left(x-\tfrac{1}{N},y,t\right)
   + T_2\!\left(x,y\,\big|\,x+\tfrac{1}{N},y\right)P\!\left(x+\tfrac{1}{N},y,t\right) \\
   &+ T_3\!\left(x,y\,\big|\,x,y-\tfrac{1}{M}\right)P\!\left(x,y-\tfrac{1}{M},t\right)
   + T_4\!\left(x,y\,\big|\,x,y+\tfrac{1}{M}\right)P\!\left(x,y+\tfrac{1}{M},t\right) \\
   &- \Bigl[T_1\!\left(x+\tfrac{1}{N},y\,\big|\,x,y\right)
           +T_2\!\left(x-\tfrac{1}{N},y\,\big|\,x,y\right) \\
   &\quad\quad +T_3\!\left(x,y+\tfrac{1}{M}\,\big|\,x,y\right)
           +T_4\!\left(x,y-\tfrac{1}{M}\,\big|\,x,y\right)
           \Bigr]P(x,y,t).
\end{aligned}
\label{eq:master_explicit}
\end{equation}

To progress in the analysis it is convenient to introduce the \emph{step operators}
\begin{equation}
  \mathcal{E}^{\pm}_x\, g(x,y) = g\!\left(x\pm\frac{1}{N},\,y\right), \qquad
  \mathcal{E}^{\pm}_y\, g(x,y) = g\!\left(x,\,y\pm\frac{1}{M}\right),
  \label{eq:step_ops}
\end{equation}
acting on any function $g$ of the state variables. The master equation
\eqref{eq:master_explicit} can be written hence compactly as
\begin{equation}
  \frac{\pd P}{\pd t} =
    \bigl[(\mathcal{E}^{-}_x - 1)\,T_1
         +(\mathcal{E}^{+}_x - 1)\,T_2
         +(\mathcal{E}^{-}_y - 1)\,T_3
         +(\mathcal{E}^{+}_y - 1)\,T_4\bigr]\,P,
  \label{eq:master_compact}
\end{equation}
where $T_i$ denotes the rate evaluated at the current state $(x,y)$ and $1$ stands for
the identity operator. This compact form is the starting point for systematic approximation schemes, as outlined below.

  The master equation~\eqref{eq:master_compact} is an
\emph{exact} description of the Markov process defined by the reactions \eqref{eq:reactions}: it encodes both the deterministic mean-field limit (recovered for
$N,M\to\infty$) and all finite-size corrections to any order. The goal of the subsequent analysis is to extract these two contributions in a controlled way.

\section{Kramers--Moyal expansion: Fokker--Planck equation\\
         and non-linear Langevin equations}
\label{sec:KM}
The Kramers--Moyal (KM) procedure \cite{Risken1989,vanKampen2007,Gardiner2004} consists
in expanding the step operators as a formal power series in the small increments
$1/N$ and $1/M$. For any smooth function $g$:
\begin{equation}
  \mathcal{E}^{\pm}_x\,g(x) = \sum_{n=0}^{\infty}
    \frac{(\pm 1)^n}{n!\,N^n}\frac{\pd^n g}{\pd x^n}
  \approx \left(1 \pm \frac{1}{N}\frac{\pd}{\pd x}
              + \frac{1}{2N^2}\frac{\pd^2}{\pd x^2}
              + \cdots\right)g(x),
  \label{eq:step_expand_x}
\end{equation}
and analogously for $\mathcal{E}^{\pm}_y$ with $M$ in place of $N$. Truncating at
second order (the \emph{diffusion approximation} \cite{Gardiner2004}) and substituting
into Eq.~\eqref{eq:master_compact}, one finds
\begin{align}
  \frac{\pd P}{\pd t} &=
    \left[\left(-\frac{1}{N}\frac{\pd}{\pd x}
                +\frac{1}{2N^2}\frac{\pd^2}{\pd x^2}\right)T_1
         +\left(+\frac{1}{N}\frac{\pd}{\pd x}
                +\frac{1}{2N^2}\frac{\pd^2}{\pd x^2}\right)T_2\right.\nonumber\\[4pt]
  &\quad\;\left.
         +\left(-\frac{1}{M}\frac{\pd}{\pd y}
                +\frac{1}{2M^2}\frac{\pd^2}{\pd y^2}\right)T_3
         +\left(+\frac{1}{M}\frac{\pd}{\pd y}
                +\frac{1}{2M^2}\frac{\pd^2}{\pd y^2}\right)T_4\right]P.
  \label{eq:KM_raw}
\end{align}

Performing the rescaling $\tau = Nt$ and introducing the ratio
$\gamma \equiv M/N$ (relative inhibitory-to-excitatory population size), one can cast Eq.~\eqref{eq:KM_raw} as a two-dimensional Fokker--Planck equation (FPE):
\begin{equation}
  \frac{\pd P(\mathbf{x},\tau)}{\pd\tau} =
  -\sum_{i}\frac{\pd}{\pd x_i}\bigl[A_i(\mathbf{x})\,P\bigr]
  +\frac{1}{2N}\sum_{i,j}\frac{\pd^2}{\pd x_i\pd x_j}
  \bigl[B_{ij}(\mathbf{x})\,P\bigr],
  \label{eq:FPE}
\end{equation}
where $\mathbf{x}=(x,y)^{\mathsf{T}}$ and the \emph{drift vector} and \emph{diffusion
matrix} respectively read:
\begin{equation}
  \mathbf{A}(\mathbf{x}) =
  \begin{pmatrix}
    T_1 - T_2 \\[3pt]
    \dfrac{1}{\gamma}(T_3 - T_4)
  \end{pmatrix},
  \qquad
  \mathsf{B}(\mathbf{x}) =
  \begin{pmatrix}
    T_1 + T_2 & 0 \\[3pt]
    0 & \dfrac{1}{\gamma^2}(T_3 + T_4)
  \end{pmatrix}.
  \label{eq:AB}
\end{equation}
Making explicit the rates from Eq.~\eqref{eq:rates}:
\begin{align}
  A_1 &= (1-x)\fE(x,y) - \alpE\,x, \label{eq:A1}\\
  A_2 &= \frac{1}{\gamma}\bigl[(1-y)\fI(x,y) - \alpI\,y\bigr], \label{eq:A2}\\
  B_{11} &= (1-x)\fE(x,y) + \alpE\,x, \label{eq:B11}\\
  B_{22} &= \frac{1}{\gamma^2}\bigl[(1-y)\fI(x,y) + \alpI\,y\bigr]. \label{eq:B22}
\end{align}

The FPE~\eqref{eq:FPE} is equivalent (in the It\^{o} sense) to the following system of
stochastic differential equations for the density processes $(x(\tau),y(\tau))$
\cite{Risken1989,Gardiner2004}:
\begin{align}
  \dot{x} &= A_1(x,y) + \frac{1}{\sqrt{N}}\,\zeta_1(\tau), \label{eq:Lang_x}\\[4pt]
  \dot{y} &= A_2(x,y) + \frac{1}{\sqrt{N}}\,\zeta_2(\tau), \label{eq:Lang_y}
\end{align}
where the noise terms $\zeta_i$ are zero-mean Gaussian white noises satisfying
$\langle\zeta_i(\tau)\zeta_j(\tau')\rangle = B_{ij}(x,y)\,\delta(\tau-\tau')$.

Because $B_{ij}$ depends on the state $(x,y)$ itself, the noise is \emph{multiplicative}: its amplitude is self-consistently modulated by the instantaneous density of both populations. To make this structure explicit, one decomposes
$\mathsf{B} = \mathsf{G}\mathsf{G}^{\mathsf{T}}$ with
\begin{equation}
  \mathsf{G} =
  \begin{pmatrix}
    \sqrt{T_1+T_2} & 0 \\[3pt]
    0 & \dfrac{1}{\gamma}\sqrt{T_3+T_4}
  \end{pmatrix},
\end{equation}
and writes $\bm{\xi} = \mathsf{G}\,\bm{\eta}$ with
$\langle\eta_i(\tau)\eta_j(\tau')\rangle = \delta_{ij}\,\delta(\tau-\tau')$. The
non-linear Langevin equations then read \cite{Zankoc2017}:
\begin{equation}
\begin{aligned}
  \dot{x} &= -\alpE\,x + (1-x)\fE(x,y)
             + \frac{1}{\sqrt{N}}\sqrt{\alpE\,x + (1-x)\fE}\;\eta_1(\tau),\\[6pt]
  \dot{y} &= \frac{1}{\gamma}\bigl[-\alpI\,y + (1-y)\fI(x,y)\bigr]
             + \frac{1}{\gamma\sqrt{N}}\sqrt{\alpI\,y + (1-y)\fI}\;\eta_2(\tau).
\end{aligned}
\label{eq:CLangevin}
\end{equation}
These are the \emph{Chemical Langevin Equations} (CLEs) of the stochastic WC model \cite{Benayoun2010,Zankoc2017}, as obtained 
from a microscopic description grounded on first principles. 
For large, but finite $N$ (at constant $\gamma$), they capture the leading-order stochastic corrections to the mean-field limit. 

\section{Mean-field limit and the deterministic Wilson--Cowan equations}
\label{sec:mf}

The noise terms in Eqs.~\eqref{eq:CLangevin} are $O(N^{-1/2})$ and therefore vanish in
the \emph{thermodynamic limit} $N\to\infty$ at fixed $\gamma$. The resulting \emph{deterministic} equations are:
\begin{align}
  \dot{x} &= -\alpE\,x + (1-x)\fE(x,y), \label{eq:WC_x}\\[4pt]
  \dot{y} &= \frac{1}{\gamma}\bigl[-\alpI\,y + (1-y)\fI(x,y)\bigr].
  \label{eq:WC_y}
\end{align}
These are the \emph{mean-field} (MF) Wilson--Cowan equations of the stochastic model (with the additional inclusion of  relative inhibitory vs. excitatory abundances). Wilson and Cowan originally derived their model ($\gamma=1$) by an entirely different route, starting from a kinetic equation for the fraction of cells active in an interval of time \cite{Wilson1972,Wilson1973}. Equation~\eqref{eq:WC_x}--\eqref{eq:WC_y} differ from their classical counterpart also by the factors $(1-x)$ and $(1-y)$, which are a consequence of the finite carrying-capacity constraint introduced at the microscopic level. The classical WC model is recovered in the dilute limit $x,y\ll 1$, in which $(1-x)\approx 1$ and $(1-y)\approx 1$.

A remark on the above mentioned factor $1/\gamma$ appearing in Eq.~(\ref{eq:WC_y}) is in order. In the master
equation~(\ref{eq:master_explicit}) the transition rates $T_1,\dots,T_4$ are weighted on the same footing;
hence, upon rescaling time as $\tau = Nt$, each excitatory neuron is activated
(resp.\ deactivated) at rate $f_E$ (resp.\ $\alpha_E$), whereas each inhibitory neuron
switches with rates $f_I/\gamma$ and $\alpha_I/\gamma$. Introducing the effective
inhibitory rates $\tilde{f}_I \equiv f_I/\gamma$ and $\tilde{\alpha}_I \equiv \alpha_I/\gamma$,
the second of Eqs.~(\ref{eq:CLangevin})
 can be equivalently written as
\begin{equation}
  \dot{y} = -\tilde{\alpha}_I\, y + (1-y)\,\tilde{f}_I(x,y)
  + \frac{1}{\sqrt{M}}\sqrt{\tilde{\alpha}_I\, y + (1-y)\,\tilde{f}_I}\;\eta_2(\tau),
  \label{eq:y_effective}
\end{equation}
which is the form adopted, e.g., in \cite{Benayoun2010, deCandia2021,Nandi2023}: no factor $1/\gamma$ appears
in the deterministic drift, while the amplitude of the fluctuations of the inhibitory
population scales, as expected, with the inverse square root of its size $M=\gamma N$.
The two formulations are therefore equivalent, up to a redefinition of the inhibitory
rates. In particular, the factor $1/\gamma$ in Eq.~(\ref{eq:WC_y}) should not be read as implying
that a smaller inhibitory population is intrinsically faster: it rather sets the
characteristic timescale of inhibitory neurons relative to excitatory ones, within the
chosen parametrisation. On the contrary, the population ratio $\gamma$ has a genuine
and parametrisation-independent effect on the magnitude of the finite-size
fluctuations, as follows from Eq.~(\ref{eq:y_effective}).

\begin{figure}[htbp]
  \centering
  \includegraphics[width=\linewidth]{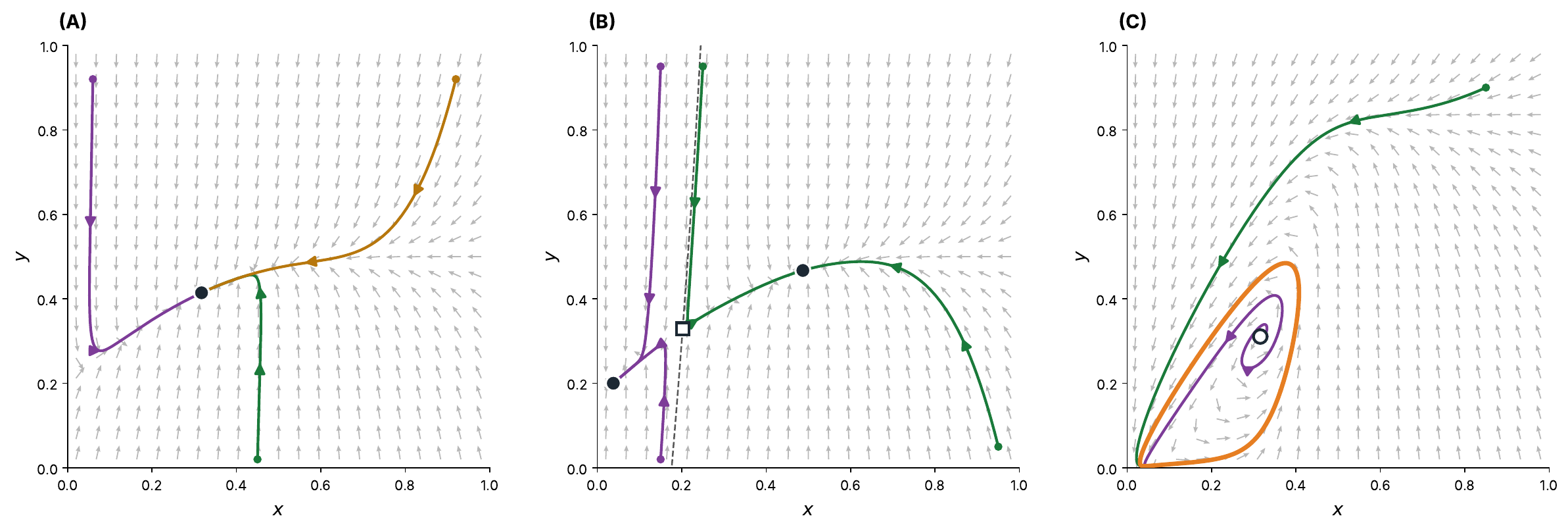}
  \caption{Phase portraits of the Wilson--Cowan model in the mean-field limit with
    carrying capacity, Eqs.~\eqref{eq:WC_x}--\eqref{eq:WC_y}, for
    $\gamma=0.25$ and $f_k(s)=\tfrac{1}{2}[1+\tanh(s)]$.
    \textbf{(A)} Unique stable fixed point (filled circle): all trajectories converge
    to a single equilibrium regardless of initial conditions.
    \textbf{(B)} Bistability: two stable fixed points (filled circles) and one saddle
    (open square). The dashed line is the stable manifold of the saddle, which
    separates the two basins of attraction; purple and green trajectories converge to
    the low- and high-activity state, respectively.
    \textbf{(C)} Limit cycle: the unique fixed point (open circle) is an unstable
    spiral; trajectories starting inside (purple) and outside (green) the stable
    periodic orbit (orange) converge onto it.
    In all panels, grey arrows indicate the direction of the velocity vector field,
    small dots mark the initial conditions and arrowheads the direction of motion.
    Parameters are listed in Table~\ref{tab:phase_portrait_params}.}
  \label{fig:phase_portrait}
\end{figure}

The mean-field equations~\eqref{eq:WC_x}--\eqref{eq:WC_y} support a rich variety of long-time behaviours, depending on the choice of synaptic weights, decay rates, and
sigmoid parameters. Three representative regimes are illustrated in Fig.~\ref{fig:phase_portrait}, where the state space is visualised in the $(x,y)$-plane, $x$ and $y$ being the densities of active excitatory and inhibitory
neurons, respectively. The grey arrows show the direction of the (normalised) velocity vector field, while the coloured curves are representative trajectories, the small dots
marking the initial conditions and the arrowheads the direction of motion in time. Symbols stand for the fixed points, namely the phase-space locations where
$\dot{x}=0$ and $\dot{y}=0$ are simultaneously matched. In all panels we set $\gamma=M/N=0.25$, in line with the typical proportion of inhibitory to excitatory
neurons in the cortex~\cite{Petersen2013}, and use the sigmoid~\eqref{eq:sigmoid} with
$f_k^{(1)}=f_k^{(2)}=1/2$ and $\beta_E=\beta_I=1$, i.e.\
$f_k(s)=\tfrac{1}{2}\left[1+\tanh(s)\right]\in(0,1)$. The complete set of parameters is
reported in Table~\ref{tab:phase_portrait_params}. Note that, because of the carrying
capacity factors $(1-x)$ and $(1-y)$, the unit square $[0,1] \times [0,1]$ is invariant under the
flow: trajectories starting in the physical domain never leave it.

When the net excitatory drive is moderate (panel~A), a single fixed point is found, which is a stable node. All trajectories in phase space are attracted toward this point regardless of initial conditions, and the system relaxes to a unique stationary activity level. This regime describes a network operating in a quiescent or mildly active resting state. The shape of the trajectories reflects a marked separation of timescales. With $\gamma = 0.25$ and $\alpha_I = 1$, the effective inhibitory decay rate introduced above
reads $\tilde{\alpha}_I = \alpha_I/\gamma = 4$, four times the excitatory one, $\alpha_E = 1$; similarly, the effective activation rate is $\tilde{f}_I = 4 f_I$.
A convenient measure of the intrinsic speed of each population is provided by the relaxation rate it would display at fixed input, namely $\alpha_E + f_E$ for the excitatory neurons and $\tilde{\alpha}_I + \tilde{f}_I$ for the inhibitory ones.
At the fixed point these amount to $\alpha_E + f_E \simeq 1.5$ and $\tilde{\alpha}_I + \tilde{f}_I \simeq 6.8$, respectively: the inhibitory dynamics is therefore markedly faster than the excitatory one. The couplings between the two
populations further enhance this separation, and the two eigenvalues of the Jacobian differ by more than an order of magnitude ($\lambda_1 \simeq -0.40$,
$\lambda_2 \simeq -8.14$). Trajectories therefore first collapse almost vertically onto a slow manifold, along which the inhibitory population adiabatically follows the excitatory one, and then slowly drift along it towards the fixed point.

Increasing the excitatory recurrent coupling $\omega_{EE}$ while keeping a negative external bias $h_E<0$ (panel~B) deforms the excitatory nullcline into an S-shaped curve
(not shown), which intersects the inhibitory nullcline three times. Three fixed points are found: two linearly stable fixed points (filled circles), separated by an unstable
\emph{saddle} (open square). The two stable fixed points correspond, respectively, to a low-activity state and a high-activity state of the excitatory population. The boundary
between their basins of attraction is the stable manifold of the saddle (the separatrix, dashed line). Purple and green trajectories pairwise start from nearby initial conditions located on opposite sides of the separatrix, and converge to
different attractors. Deterministically, the system is trapped in whichever basin its initial condition belongs to. Under the stochastic dynamics developed in the previous sections, however, finite-size noise enables \emph{spontaneous transitions} between the two attractors, with a mean residence time that grows exponentially with $N$ (Kramers escape), producing the irregular switching that could be observed in direct simulations~\cite{Zankoc2017}.

For a third parameter regime, characterised by strong mutual E$\to$I and I$\to$E coupling (panel~C), the unique fixed point becomes an \emph{unstable spiral}: the eigenvalues of the Jacobian evaluated at the fixed point are complex conjugate with
positive real part. Since trajectories are confined to the invariant square $[0,1] \times [0,1]$, which contains no other fixed point, the Poincaré--Bendixson theorem implies that they
must converge to a \emph{limit cycle}, the closed orange orbit shown in the figure. Trajectories starting close to the fixed point spiral outwards (purple), while those
starting outside the cycle are attracted onto it from without (green). This regime reproduces, at the population level, the self-sustained rhythmic activity observed in cortical circuits. It is worth stressing that a fast inhibitory response, as the one of panel A, tends to
damp oscillations, the inhibitory population adiabatically following, and thus
promptly counteracting, the excitatory one. A limit cycle is recovered by combining a
strong cross-coupling $\omega_{EI}\,\omega_{IE}$ with a slowed-down inhibitory response.
This is obtained through a small decay rate, $\alpha_I = 0.2$, corresponding to an
effective rate $\tilde{\alpha}_I = \alpha_I/\gamma = 0.8 < \alpha_E = 1$, together with
a negative bias $h_I$ that keeps $f_I$, and hence $\tilde{f}_I$, in the lower tail of the
sigmoid (at the fixed point, $\tilde{f}_I \simeq 0.36$). The period and amplitude of the
cycle are thus controlled by the effective inhibitory rates, the excitatory decay rate
and the coupling strengths. Under finite-size noise, stochastic fluctuations can
both sustain oscillations in parameter regimes where the deterministic system is damped (\emph{noise-induced quasi-cycles})~\cite{Wallace2011,Benayoun2010} and perturb the
phase of a true limit cycle, broadening the peak in the power spectrum.

\begin{table}[htbp]
  \centering
  \caption{Parameters, fixed points and initial conditions used in
    Fig.~\ref{fig:phase_portrait}. Common to all panels: $\gamma=M/N=0.25$,
    $\alpha_E=1$, $f_k^{(1)}=f_k^{(2)}=1/2$, $\beta_E=\beta_I=1$.
    Eigenvalues refer to the Jacobian of
    Eqs.~\eqref{eq:WC_x}--\eqref{eq:WC_y} at each fixed point.}
  \label{tab:phase_portrait_params}
  \small
  \begin{tabular}{lccc}
    \toprule
     & \textbf{(A)} single fixed point & \textbf{(B)} bistability & \textbf{(C)} limit cycle \\
    \midrule
    $\omega_{EE}$ & 5   & 8    & 12  \\
    $\omega_{EI}$ & 4   & 2    & 6   \\
    $\omega_{IE}$ & 4   & 4    & 10  \\
    $\omega_{II}$ & 2   & 1    & 1   \\
    $h_E$         & 0   & $-1.5$ & $-2$ \\
    $h_I$         & 0   & $-0.5$ & $-4$ \\
    $\alpha_I$    & 1   & 1    & 0.2 \\
    \midrule
    Fixed points  & $(0.317,\,0.414)$ & $(0.038,\,0.200)$ stable & $(0.315,\,0.311)$ \\
                  &                   & $(0.202,\,0.329)$ saddle &                   \\
                  &                   & $(0.487,\,0.467)$ stable &                   \\
    \midrule
    Eigenvalues   & $-0.40,\ -8.14$   & $-0.58,\ -6.08$          & $0.50\pm 2.18\,i$ \\
                  &                   & $+0.76,\ -6.90$          &                   \\
                  &                   & $-1.58,\ -7.94$          &                   \\
    \midrule
    Initial       & $(0.45,\,0.02)$   & $(0.15,\,0.95)$, $(0.15,\,0.02)$ [purple] & $(0.325,\,0.311)$ [purple] \\
    conditions    & $(0.06,\,0.92)$   & $(0.25,\,0.95)$, $(0.95,\,0.05)$ [green]  & $(0.85,\,0.90)$ [green]    \\
                  & $(0.92,\,0.92)$   &                                            &                            \\
    \bottomrule
  \end{tabular}
\end{table}

A final comment is mandatory. The Wilson--Cowan framework discussed in this review assumes constant synaptic
weights $\omega_{kl}$, and hence does not account for synaptic plasticity, i.e.\ the ability of synapses to modulate their efficacy over time in response to the activity of
the pre- and postsynaptic neurons. Plasticity is central to learning and memory, and operates over a wide range of timescales, from short-term changes, lasting from
milliseconds to minutes, to long-term modifications. A first step towards the inclusion of these effects within the population description was taken in
Ref.~\cite{Trabocchi2026}, where the Wilson--Cowan model was generalised to account for the dynamics of the available synaptic resources, according to the short-term
depression and recovery mechanism introduced by Tsodyks and
Markram~\cite{Tsodyks1997}. In this formulation, the synaptic couplings are modulated by the fraction of available excitatory and inhibitory resources, which are depleted by
the activity of the presynaptic population and recover on a characteristic timescale. The adiabatic elimination of the fast synaptic variables yields an effective two-dimensional
model, which smoothly reduces to the standard Wilson--Cowan equations in the appropriate limit, while displaying additional dynamical regimes, including oscillations of the
available synaptic resources~\cite{Trabocchi2026}. The analysis of Ref.~\cite{Trabocchi2026} is carried out at the deterministic level. Extending the stochastic framework developed in this review to include synaptic plasticity, and
assessing the interplay between endogenous noise and activity-dependent synaptic dynamics, represents a natural direction for future investigations, which goes beyond the scope of the present work.

\section{Beyond the mean field: the role of multiplicative noise}
\label{sec:multiplicative}

The chemical Langevin equations~\eqref{eq:CLangevin} constitute an intermediate level of description between the exact master equation and the deterministic mean-field
limit. They retain the full non-linearity of the drift and, crucially, a noise term whose amplitude depends on the instantaneous state of the system. In this section we
illustrate, with reference to the bistable regime, that this level of description already captures a class of finite-size effects which are inaccessible to the deterministic picture, and which also lie beyond the reach of the linear noise approximation, as we shall discuss in Section~\ref{sec:linear}.

Exact realisations of the stochastic process defined by the reactions~\eqref{eq:reactions} are generated by means of the Gillespie algorithm~\cite{Gillespie1977}. Given the current state
$(n_{X_a}, n_{Y_a})$, the four reaction rates are computed, the time to the next event is drawn from an exponential distribution with rate equal to their sum, and the
reaction to be fired is selected with probability proportional to its rate. The procedure produces trajectories which are statistically exact with respect to the governing master equation. The chemical Langevin equations are integrated with an Euler--Maruyama scheme~\cite{Kloeden1992}, consistently with the It\^o interpretation adopted in their derivation~\cite{Gillespie2000}, with time step $d\tau = 2\times10^{-3}$ and reflecting boundary conditions at the edges of the physical domain $[0,1] \times [0,1]$.

Comparing the statistics returned by the two schemes provides a direct test of the adequacy of the approximations involved in the derivation of the non linear Langevin equations.

\subsection{Noise-induced switching in the bistable regime}

\begin{figure}[htbp]
  \centering
  \includegraphics[width=\linewidth]{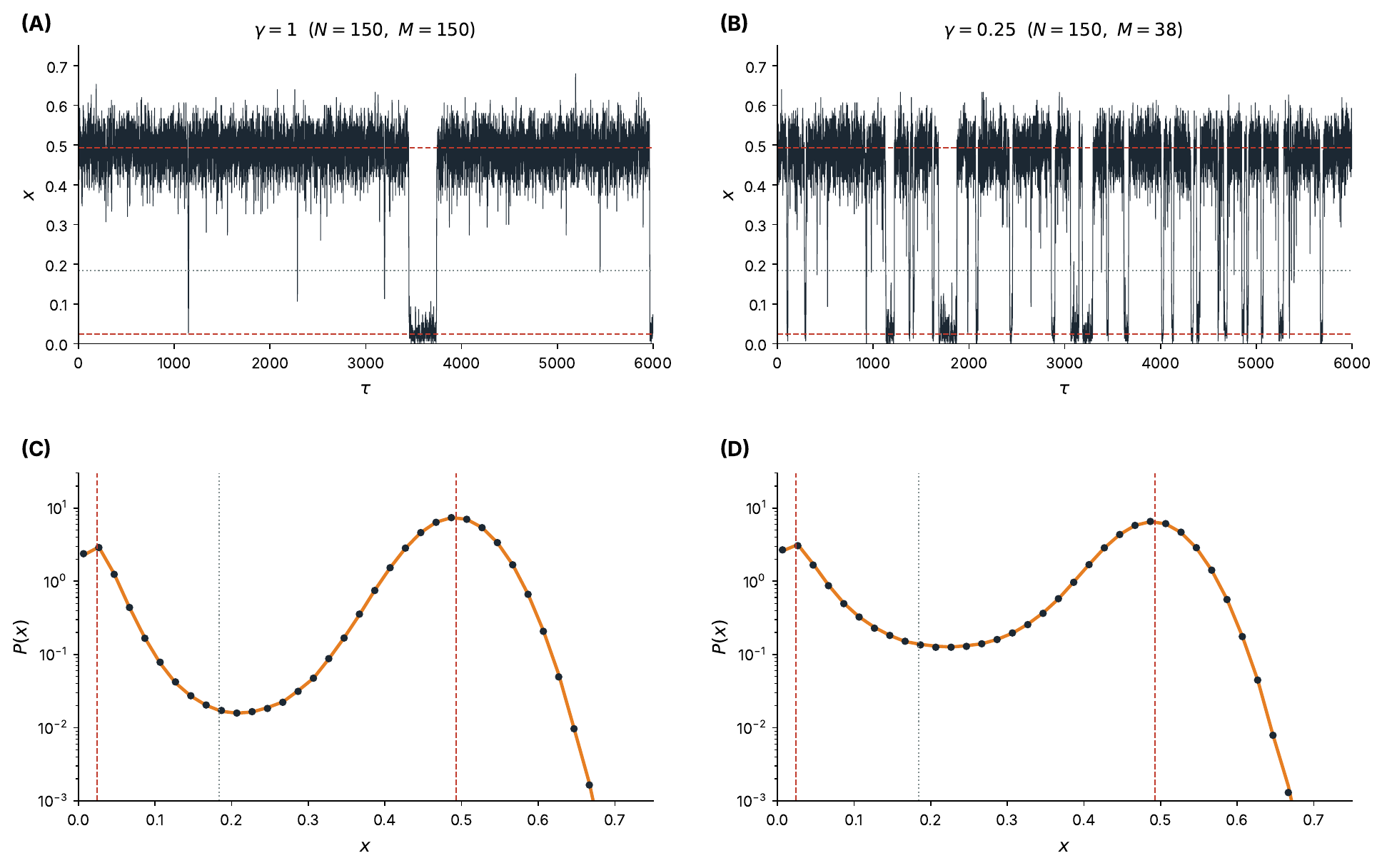}
  \caption{Noise-induced switching in the bistable regime of the stochastic
    Wilson--Cowan model. Top: time series of the density of active excitatory neurons,
    $x(\tau)$, obtained with the Gillespie algorithm for $N=150$ and
    \textbf{(A)} $\gamma=1$ ($M=150$), \textbf{(B)} $\gamma=0.25$ ($M=38$).
    Bottom: stationary probability distribution $P(x)$, in semi-logarithmic scale, for
    \textbf{(C)} $\gamma=1$ and \textbf{(D)} $\gamma=0.25$. Symbols refer to Gillespie
    simulations, solid lines to the numerical integration of the chemical Langevin
    equations with multiplicative noise (Euler--Maruyama scheme, $d\tau=2\times10^{-3}$).
    Distributions are computed over trajectories of length $\tau=2\times10^{6}$
    ($\gamma=1$) and $\tau=10^{6}$ ($\gamma=0.25$), with bins of width $3/N$. In all
    panels, red dashed lines mark the stable fixed points of the deterministic dynamics,
    $\bar{x}_-=0.024$ and $\bar{x}_+=0.493$, and the grey dotted line the abscissa of the
    saddle, $x_s=0.184$. Parameters, in the effective-rate formulation of
    Eq.~\eqref{eq:y_effective}: $\omega_{EE}=10$, $\omega_{EI}=6$, $\omega_{IE}=2$,
    $\omega_{II}=1$, $h_E=-1$, $h_I=-0.5$, $\alpha_E=\tilde{\alpha}_I=1$,
    $f_E(s)=\tilde{f}_I(s)=\frac{1}{2}[1+\tanh(s)]$. The corresponding deterministic
    dynamics displays two stable fixed points, $(0.024,\,0.180)$ and $(0.493,\,0.360)$,
    separated by a saddle in $(0.184,\,0.243)$.}
  \label{fig:switching}
\end{figure}

We consider a bistable regime analogous to that of Fig. ~\ref{fig:phase_portrait}(B), with the parameters listed in the caption of Fig. ~\ref{fig:switching}. The deterministic dynamics converges to either one of the two stable fixed points, depending on the initial condition. Finite-size fluctuations instead drive the system across the separatrix, producing spontaneous transitions between the low- and the high-activity state. The frequency of such transitions is controlled by the strength of the noise, which, as discussed in Section~\ref{sec:mf}, depends on the size of both populations. To isolate the role of the inhibitory population we adopt the effective-rate formulation of Eq.~\eqref{eq:y_effective}: the per-neuron rates $\alpha_E$, $f_E$, $\tilde{\alpha}_I$,
$\tilde{f}_I$ are kept fixed, so that the deterministic dynamics is unaffected, and the population ratio $\gamma$ is varied through the number $M=\gamma N$ of inhibitory
neurons only. A change in $\gamma$ hence translates into a change of the amplitude of the inhibitory demographic noise, and of nothing else.

The results are displayed in Fig.~\ref{fig:switching} for $N=150$ and two values of the population ratio, $\gamma=1$ and $\gamma=0.25$, the latter being representative of
the cortical proportion of inhibitory neurons~\cite{Petersen2013}. The time series
generated with the Gillespie algorithm [panels (A) and (B)] show that the system dwells for long time intervals in the vicinity of either deterministic attractor, performing abrupt jumps from one to the other. Reducing the number of inhibitory
neurons markedly enhances the frequency of the jumps: counting a transition each time the trajectory, having visited a neighbourhood of one attractor ($x<0.08$ or $x>0.35$),
enters the neighbourhood of the other, we find a rate of about
$1.2\times10^{-3}$ jumps per unit time for $\gamma=1$ and of about $1.2\times10^{-2}$ for $\gamma=0.25$, i.e.\ an increase by an order of magnitude. Correspondingly, the
stationary probability distribution of the excitatory activity, $P(x)$ [panels (C) and (D)], is bimodal, with peaks located at the deterministic stable fixed points; when
$\gamma$ is decreased, the probability of finding the system in the region separating the two peaks increases by almost one order of magnitude, as a consequence of the more
frequent excursions across the barrier. Notably, the distributions obtained by integrating the chemical Langevin equations are in excellent agreement with those
returned by the exact Gillespie simulations, over more than three decades and including the region of the barrier; the same agreement is found for the frequency of
the jumps. The diffusion approximation with multiplicative noise thus provides an accurate description of the stochastic dynamics at these population sizes, both for the fluctuations around each attractor and for the rare events that connect them.

The multiplicative nature of the noise is essential to this agreement. The diffusion coefficients in Eqs.~\eqref{eq:CLangevin} and~\eqref{eq:y_effective} vary considerably across phase space: close to the low-activity state, where few neurons are active and few transitions take place, the noise is much weaker than in the high-activity state. A Langevin description with state-independent (additive) noise would therefore misrepresent the relative stability of the two attractors. This can be appreciated by
considering a one-dimensional diffusion process with drift $A(x)$ and diffusion coefficient $B(x)/N$. Its stationary distribution reads~\cite{Gardiner2004}
\begin{equation}
  P_{\rm st}(x) \propto \frac{1}{B(x)}\,
  \exp\!\left[\,2N\!\int^{x}\frac{A(z)}{B(z)}\,dz\right],
  \label{eq:Pst_1D}
\end{equation}
so that the weights of the attractors, as well as the height of the effective barrier which controls the escape rate, depend on the ratio $A/B$ along the whole path joining them, and not on the drift alone. The exponential dependence on $N$ in Eq.~\eqref{eq:Pst_1D} also implies that the mean residence time in each attractor grows exponentially with the population size~\cite{Kramers1940,Hanggi1984}: in large
populations the switching events become exceedingly rare, and the deterministic picture is eventually recovered. We remark that, for very large $N$, the exponential rate of rare transitions predicted by the diffusion approximation may deviate from the one dictated by the master equation, since the Kramers--Moyal truncation is not guaranteed to preserve the large-deviation properties of the underlying jump
process~\cite{Hanggi1984}. For the population sizes considered here, the agreement between the two schemes in Fig.~\ref{fig:switching} shows that such deviations are
negligible.

\subsection{Further manifestations of non-linear finite-size effects}

The bistable switching discussed above is a paradigmatic example of a finite-size effect that requires a non-linear stochastic description. Several other phenomena
reported in the literature on the stochastic Wilson--Cowan model share this feature.

When fluctuations are large, the deterministic fixed point does not describe even the average state of the stochastic system. Corrections to the mean appear at order $1/N$
in the system-size expansion and stem from the non-linearity of the drift, i.e.\ from the coupling between fluctuations and the curvature of the sigmoid. In Ref.~\cite{Benayoun2010} it was shown that, in a balanced network, the mean firing rate
decreases significantly as the strength of the recurrent connections is increased, even though the deterministic fixed point is left unchanged.

Further, the interplay between the multiplicative character of the noise and the shape of the activation function becomes dramatic when the latter vanishes below threshold, as for
the rectified sigmoid $f(s)=\beta\tanh(s)$ for $s>0$ and $f(s)=0$ otherwise, adopted in Refs.~\cite{Benayoun2010,deCandia2021}. In the absence of external input, the quiescent state is then an absorbing state of the microscopic dynamics: once all neurons are
inactive, no transition can take place, and the amplitude of the noise vanishes accordingly. In the symmetric case in which the synaptic weights depend only on the presynaptic population,
i.e. $\omega_{EE}=\omega_{IE}\equiv w_E$ and $\omega_{EI}=\omega_{II}\equiv w_I$, with $\alpha_E=\alpha_I\equiv\alpha$, the mean-field equations display a transcritical bifurcation at $w_0 = w_E - w_I = \alpha/\beta$, separating a phase where activity dies out from a phase of self-sustained activity~\cite{deCandia2021}. Close to this point, the
stochastic dynamics is organised in bursts of activity separated by quiescent periods, i.e.\ neuronal avalanches, whose sizes and durations are power-law distributed with the
exponents $3/2$ and $2$ of the mean-field branching process~\cite{deCandia2021}, in agreement with the experimental observations of Ref.~\cite{Beggs2003}. When the model is embedded in two spatial dimensions with short-range connections, the exponents change to values close to $1.3$ and $1.4$, respectively, hinting at a different universality class~\cite{Apicella2022}. Such a phenomenology cannot be captured by a linear theory: near the critical point the relative fluctuations of the firing rate diverge, so that the condition of small fluctuations around the mean, on which the
linear noise approximation rests, is violated for any population size. Accordingly, an exceedingly large number of neurons is needed for the linear theory to apply in
regimes of low activity~\cite{Nandi2023}. We note that, with the sigmoid~\eqref{eq:sigmoid} used throughout this review, 
$f_k(s)>0$ for any finite input $s$, so that no absorbing state exists: the form of the non-linearity determines whether or not demographic noise can extinguish the collective activity.

\section{Linear noise approximation and quasi-cycles}
\label{sec:linear}

The possibility that intrinsic fluctuations might give rise to regular collective oscillations, absent in the corresponding deterministic description, has a long history,
recently surveyed in Ref.~\cite{DiPatti2026}. In his pioneering studies of measles epidemics and of predator--prey dynamics, Bartlett observed that stochastic versions of
models whose deterministic limit relaxes to a stable fixed point displayed sustained, irregular oscillations, which he termed quasi-stationary series~\cite{Bartlett1957,Bartlett1960}. Although Bartlett effectively wrote the Langevin equations which, as we shall see, account for the phenomenon, he did not identify the
underlying mechanism. The term \emph{quasi-cycles} was later introduced by Nisbet and Gurney~\cite{Nisbet1982}, while a systematic theory, rooted in the van Kampen system-size
expansion of the governing master equation, was put forward by McKane and Newman~\cite{McKane2005}. Quasi-cycles originate from the \emph{resonant amplification} of demographic noise: when the deterministic fixed point is a stable focus, intrinsic
fluctuations continuously excite the weakly damped oscillatory mode of the linearised dynamics. At variance with a forced harmonic oscillator, no tuning of an external frequency is required, since demographic noise is white and thus contains all frequencies; the system selects the frequency at which the response is maximal. As a consequence, quasi-cycles are found in regions of parameter space where the deterministic dynamics predicts no oscillations, a feature that enhances the robustness of oscillatory behaviour against variations of the parameters. Since the work of McKane and Newman, resonant amplification of demographic noise has been invoked to explain
oscillatory patterns in epidemics~\cite{Alonso2007}, biochemical networks~\cite{McKane2007}, and a variety of other systems~\cite{Dauxois2009,DiPatti2026}.

In neuroscience, quasi-cycles have been proposed as a mechanism for the generation of neural rhythms. Brooks and Bressloff showed that ion-channel fluctuations can sustain
subthreshold oscillations of the membrane potential below a Hopf bifurcation~\cite{Brooks2015}. At the population level, the stochastic Wilson--Cowan model has been shown to display noise-induced oscillations in regimes where the mean-field dynamics converges to a stable focus~\cite{Bressloff2010,Wallace2011}. A
minimal and analytically tractable version of the model, consisting of a single excitatory--inhibitory pair with linear deactivation and sigmoidal activation, was considered in Ref.~\cite{Fanelli2017}: there the Jacobian at the fixed point takes the simple form of a damped rotation, and the power spectrum of the quasi-cycles can be computed in closed form. Networks of such units display a rich phenomenology of
interacting quasi-cycles, including their synchronisation~\cite{Zankoc2017b}.

\begin{figure}[htbp]
  \centering
  \includegraphics[width=\linewidth]{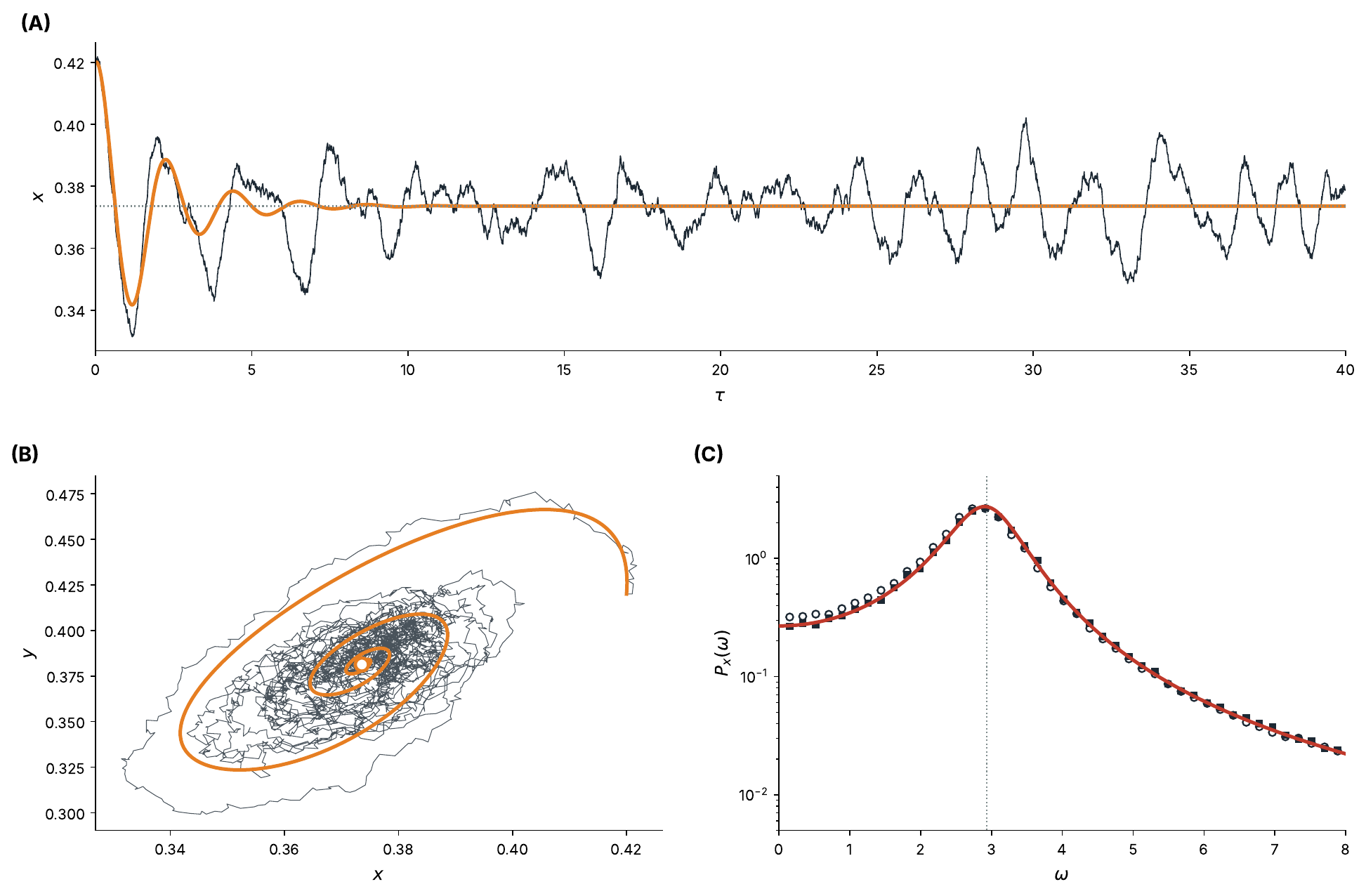}
  \caption{Quasi-cycles in the stochastic Wilson--Cowan model.
    \textbf{(A)} Density of active excitatory neurons $x$ as a function of time: a
    stochastic trajectory obtained with the Gillespie algorithm for $N=10^4$, $M=2500$
    (dark line) is compared with the deterministic solution of
    Eqs.~\eqref{eq:WC_x}--\eqref{eq:WC_y} (orange), from the same initial condition
    $(x,y)=(0.42,\,0.42)$; the dotted line marks the fixed point $\bar{x}$.
    \textbf{(B)} The same trajectories in the $(x,y)$ plane; the open circle denotes the
    stable focus.
    \textbf{(C)} Power spectrum of the fluctuations $\xi_x=\sqrt{N}(x-\langle x\rangle)$:
    Gillespie simulations for $N=10^4$ (open circles) and $N=10^5$ (filled squares),
    compared with the prediction of the linear noise approximation,
    Eq.~\eqref{eq:Px} (solid line). The dotted line marks $\mathrm{Im}\,\lambda$.
    Numerical spectra are obtained by averaging periodograms over segments of length
    $\Delta\tau \simeq 205$, and smoothed over five adjacent frequencies.
    Parameters, in the effective-rate formulation of Eq.~\eqref{eq:y_effective}:
    $\omega_{EE}=12$, $\omega_{EI}=6$, $\omega_{IE}=10$, $\omega_{II}=1$, $h_E=-2$,
    $h_I=-4$, $\alpha_E=1$, $\tilde{\alpha}_I=1.4$, $f_E(s)=\frac{1}{2}[1+\tanh(s)]$,
    $\tilde{f}_I(s)=2[1+\tanh(s)]$, $\gamma=0.25$. These correspond to panel (C) of
    Fig.~\ref{fig:phase_portrait} with $\alpha_I=0.35$.}
  \label{fig:quasicycles}
\end{figure}

The emergence of quasi-cycles in the stochastic Wilson--Cowan model is illustrated in Fig.~\ref{fig:quasicycles}. We consider the parameters of panel (C) of Fig.~\ref{fig:phase_portrait}, but with a larger effective inhibitory decay rate, $\tilde{\alpha}_I = 1.4$. This shifts the system just below the Hopf bifurcation, which
occurs at $\tilde{\alpha}_I \simeq 1.1$: the fixed point
$(\bar{x},\bar{y}) = (0.374,\,0.381)$ is now a stable focus, with eigenvalues $\lambda = -0.539 \pm 2.931\,i$. The deterministic trajectory - orange curve in panels
(A) and (B) - relaxes towards the fixed point through damped oscillations, which decay over a few periods. A stochastic trajectory generated with the Gillespie algorithm from
the same initial condition, for $N=10^4$ and $\gamma=0.25$, follows the deterministic one during the initial transient, but then keeps oscillating indefinitely around the fixed
point, with a characteristic period close to $2\pi/\mathrm{Im}\,\lambda$ and an
irregularly modulated amplitude. Endogenous noise thus sustains oscillations which the
deterministic dynamics would damp out. To explain this behaviour quantitatively, we turn
to the linear noise approximation.

\subsection{The van Kampen expansion}

When the deterministic dynamics converges to a stable fixed point $(\bar{x},\bar{y})$,
finite-size fluctuations remain small for large population sizes, and can be treated
perturbatively by means of the van Kampen system-size expansion~\cite{vanKampen2007}.
Following the usual ansatz, the densities are split into a deterministic part and a
stochastic correction of order $N^{-1/2}$,
\begin{equation}
  x(\tau) = \bar{x} + \frac{1}{\sqrt{N}}\,\xi_x(\tau), \qquad
  y(\tau) = \bar{y} + \frac{1}{\sqrt{N}}\,\xi_y(\tau),
  \label{eq:vK_ansatz}
\end{equation}
where a single expansion parameter $N$ is used for both populations, the size of the inhibitory one being $M=\gamma N$. Inserting Eq.~\eqref{eq:vK_ansatz} into the chemical
Langevin equations, written in the effective-rate form of Eq.~\eqref{eq:y_effective}, and expanding in powers of $N^{-1/2}$, the leading-order terms reproduce the mean-field
equations, which are identically satisfied at the fixed point. The next order yields a set of linear Langevin equations for the fluctuations,
\begin{equation}
  \frac{d\bm{\xi}}{d\tau} = \mathsf{J}\,\bm{\xi} + \bm{\eta}(\tau),
  \qquad
  \langle \eta_i(\tau)\,\eta_j(\tau') \rangle = D_{ij}\,\delta(\tau-\tau'),
  \label{eq:LNA}
\end{equation}
where $\bm{\xi}=(\xi_x,\xi_y)^{\mathsf T}$. The noise is now additive, its amplitude being evaluated at the fixed point. The Jacobian $\mathsf{J}$ of the mean-field dynamics
has entries
\begin{equation}
\begin{aligned}
  J_{11} &= -\alpha_E - f_E + (1-\bar{x})\,\omega_{EE}\,f_E', &\qquad
  J_{12} &= -(1-\bar{x})\,\omega_{EI}\,f_E', \\
  J_{21} &= (1-\bar{y})\,\omega_{IE}\,\tilde{f}_I', &\qquad
  J_{22} &= -\tilde{\alpha}_I - \tilde{f}_I - (1-\bar{y})\,\omega_{II}\,\tilde{f}_I',
\end{aligned}
\label{eq:Jacobian}
\end{equation}
where the sigmoids and their derivatives are evaluated at the fixed-point inputs $\bar{s}_E$ and $\bar{s}_I$. The diffusion matrix is diagonal,
\begin{equation}
  \mathsf{D} = \mathrm{diag}\!\left(2\alpha_E\bar{x},\ \frac{2\tilde{\alpha}_I\bar{y}}{\gamma}\right),
  \label{eq:D_LNA}
\end{equation}
where we have used the fixed-point conditions $(1-\bar{x})f_E=\alpha_E\bar{x}$ and
$(1-\bar{y})\tilde{f}_I=\tilde{\alpha}_I\bar{y}$. The factor $1/\gamma$ in Eq.~\eqref{eq:D_LNA} reflects the smaller size of the inhibitory population. The process
defined by Eq.~\eqref{eq:LNA} is a two-dimensional Ornstein--Uhlenbeck process: in the stationary state, the fluctuations are Gaussian distributed with zero mean, and their
statistical properties are fully specified by the matrices $\mathsf{J}$ and $\mathsf{D}$~\cite{Gardiner2004}.

The signature of quasi-cycles is most clearly revealed in the frequency domain. Fourier transforming Eq.~\eqref{eq:LNA} one obtains
$\tilde{\bm{\xi}}(\omega) = (\mathsf{J}-i\omega \mathds{1})^{-1}\,\tilde{\bm{\eta}}(\omega)$,
and the power spectrum matrix
$\mathsf{P}(\omega)=\langle\tilde{\bm{\xi}}(\omega)\,\tilde{\bm{\xi}}^{\dagger}(\omega)\rangle$
reads
\begin{equation}
  \mathsf{P}(\omega) = (\mathsf{J}-i\omega \mathds{1})^{-1}\,\mathsf{D}\,
  (\mathsf{J}^{\mathsf T}+i\omega \mathds{1})^{-1}.
  \label{eq:Pmatrix}
\end{equation}
For the excitatory fluctuations, a straightforward calculation gives
\begin{equation}
  P_x(\omega) = \frac{D_{11}\left(J_{22}^2+\omega^2\right) + D_{22}\,J_{12}^2}
  {\left(\Omega_0^2-\omega^2\right)^2 + \Gamma^2\omega^2},
  \qquad
  \Omega_0^2 = \det\mathsf{J},\quad \Gamma = -\mathrm{tr}\,\mathsf{J}.
  \label{eq:Px}
\end{equation}
The denominator is that of a damped harmonic oscillator of natural frequency $\Omega_0$
and damping coefficient $\Gamma$, driven by a white noise whose effective intensity is
encoded in the numerator. When the eigenvalues of $\mathsf{J}$,
$\lambda = -\Gamma/2 \pm i\sqrt{\Omega_0^2-\Gamma^2/4}$, are complex with a small real
part, $P_x(\omega)$ displays a pronounced peak close to $\mathrm{Im}\,\lambda$. The
height of the peak grows as $\Gamma^{-2}$, and hence diverges as the Hopf bifurcation,
where $\Gamma\to0$, is approached. This is the quantitative expression of the resonant
amplification of demographic noise~\cite{McKane2005}. Notice that, while the amplitude of the oscillations in the densities scales as $N^{-1/2}$, the shape of the spectrum,
and in particular the position and width of the peak, is independent of the system size: quasi-cycles are a genuinely collective phenomenon, whose period is set by the
deterministic dynamics and whose existence is due to the finiteness of the population.

The prediction of Eq.~\eqref{eq:Px} is compared with Gillespie simulations in Fig.~\ref{fig:quasicycles}(C). For the parameters considered, the theoretical spectrum
peaks at $\omega\simeq2.91$, in agreement with the numerical data. For $N=10^5$ the agreement is within a few percent over the whole range of frequencies. For $N=10^4$ small deviations, of the order of $20\%$, are visible at low frequencies. They are reproduced by the integration of the chemical Langevin equations at the same population size, and vanish as $N$ is increased: they represent non-linear finite-size corrections
to the linear theory, enhanced by the proximity of the Hopf bifurcation, where the weak damping amplifies fluctuations. A similar trend is found for the variance of the
fluctuations, which approaches the value predicted by Eq.~\eqref{eq:sigma_2D} as the population size grows.

Besides quasi-cycles, the linear noise approximation provides analytical insight into
several aspects of the stochastic Wilson--Cowan dynamics, which we briefly recall.

In the symmetric case in which the synaptic weights depend only on the presynaptic population, $\omega_{EE}=\omega_{IE}\equiv w_E$ and $\omega_{EI}=\omega_{II}\equiv w_I$,
with $\gamma=1$ and $\alpha_E=\alpha_I\equiv\alpha$, the fixed point satisfies
$\bar{x}=\bar{y}$. Introducing the total activity $\Sigma=(x+y)/2$ and the imbalance
$\Delta=(x-y)/2$, the Jacobian becomes upper triangular~\cite{Benayoun2010}:
\begin{equation}
  \mathsf{J}_{\Sigma\Delta} =
  \begin{pmatrix} -1/\tau_1 & w_{\rm ff} \\ 0 & -1/\tau_2 \end{pmatrix},
  \qquad
  w_{\rm ff} = (1-\bar{\Sigma})\,(w_E+w_I)\,f'(\bar{s}),
  \label{eq:J_SigmaDelta}
\end{equation}
with $1/\tau_1 = \alpha + f(\bar{s}) - (1-\bar{\Sigma})(w_E-w_I)f'(\bar{s})$ and
$1/\tau_2 = \alpha + f(\bar{s})$. Here $\bar{\Sigma}$ stands for $\Sigma$ evaluated at the fixed point. The off-diagonal term $w_{\rm ff}$ is a hidden
feedforward coupling: fluctuations of the imbalance drive fluctuations of the total
activity, but not vice versa. In balanced networks, where $w_E-w_I \ll w_E+w_I$, the
eigenvalues are small while $w_{\rm ff}$ is large. The variance of the total activity,
which grows as $w_{\rm ff}^2$, is then strongly amplified even though the fixed point is
stable, a mechanism known as balanced amplification. When fluctuations become comparable
with the mean activity, the dynamics leaves the domain of validity of the linear theory
and develops avalanche-like bursts~\cite{Benayoun2010}.

In the same symmetric setting, and with the rectified sigmoid discussed in Section~\ref{sec:multiplicative}, the relaxation time $\tau_1$ diverges as
$\tau_1 \sim [\beta\,|w_0-w_{0c}|]^{-1}$ at the critical point
$w_0 = w_E-w_I = w_{0c}=\alpha/\beta$ in the absence of external input. The linear theory thus captures the critical slowing down of the dynamics~\cite{deCandia2021}, although,
as remarked in Section~\ref{sec:multiplicative}, it ceases to be quantitatively accurate in the immediate vicinity of the critical point.

Since the linear response of the fluctuations to an instantaneous perturbation is given by $\mathsf{R}(t)=e^{\mathsf{J}t}$, the response and correlation matrices are related by $\mathsf{R}(t) = \mathsf{C}(t)\,\bm{\sigma}^{-1}$. The response of the network to an
external stimulus can therefore be predicted from the correlations of its spontaneous activity~\cite{Sarracino2020}. This relation has been compared with
magnetoencephalography recordings of human brain activity~\cite{Sarracino2020}, and
extended to imbalanced networks, where the emergence of complex eigenvalues yields oscillating correlation and response functions~\cite{Nandi2023}.

Finally, when the model is defined on a lattice of locally coupled populations, the linearised
dynamics decouples into independent Fourier modes, each obeying equations of the form
of Eq.~\eqref{eq:LNA} with a wave-number-dependent Jacobian. Close to criticality the
relaxation times of the long-wavelength modes diverge as $|\bm{k}|^{-2}$, and the
superposition of all modes yields a $1/f$ power spectrum of the local activity in two
dimensions~\cite{Apicella2022}. The same framework allows one to study the stochastic counterpart of spatial pattern formation, as discussed in the next section.

\section{Spatially extended networks: deterministic and stochastic patterns}
\label{sec:spatial}

In his seminal work on morphogenesis, Turing showed that a homogeneous stationary state of a system of reacting and diffusing species, stable in the absence of diffusion, can
be destabilised by diffusion itself, giving rise to stationary spatial patterns with a characteristic wavelength~\cite{Turing1952}. The mechanism requires, in its simplest version, the interplay between a short-range activator and a long-range inhibitor, as later formalised by Gierer and Meinhardt~\cite{Gierer1972}. Turing patterns have since been invoked to explain a wide variety of biological structures. Deterministic models, however, typically predict patterns only in a narrow region of parameter space, and
often require marked differences between the diffusivities of the interacting species, a fine tuning which is hardly compatible with the robustness of the observed
patterns~\cite{DiPatti2026}.

The same mechanism that underlies the emergence of quasi-cycles, namely the resonant amplification of demographic noise discussed in Section~\ref{sec:linear}, can operate in
space. Intrinsic fluctuations can excite weakly damped spatial modes of a homogeneous state, generating noisy but persistent patterns with a well-defined characteristic wavelength, termed stochastic Turing patterns or quasi-patterns. These were first
analysed by Butler and Goldenfeld in an ecological context~\cite{Butler2009}, and by Biancalani, Fanelli and Di Patti in the Brusselator model~\cite{Biancalani2010}. In both cases, the region of parameters where spatial order is observed was found to be substantially larger than that predicted by the deterministic theory, thus relaxing the constraint of fine tuning. Stochastic Turing patterns have since been identified in a synthetic bacterial population~\cite{Karig2018},
in the development of one-dimensional cyanobacterial filaments~\cite{DiPatti2018}, and in the arrangement of trichomes on plant leaves~\cite{DiPatti2023}; see
Ref.~\cite{DiPatti2026} for a comprehensive review.

In neuroscience, the Turing mechanism was put forward by Ermentrout and Cowan to explain geometric visual hallucinations, i.e.\ regular patterns perceived in the absence of visual stimuli, as experienced, e.g., under the effect of hallucinogenic drugs~\cite{ErmentroutCowan1979,Bressloff2001}. In this picture, the hallucinatory state corresponds to a spontaneous spatial pattern of activity in the primary visual
cortex (V1). The analysis was revisited by Butler et al.~\cite{Butler2012}, who investigated the role of demographic noise in a spatially extended version of the
stochastic Wilson--Cowan model discussed in this review. In the following we summarise the main steps of their analysis.

\subsection{The spatially extended Wilson--Cowan model}

\begin{figure}[htbp]
  \centering
  \includegraphics[width=\linewidth]{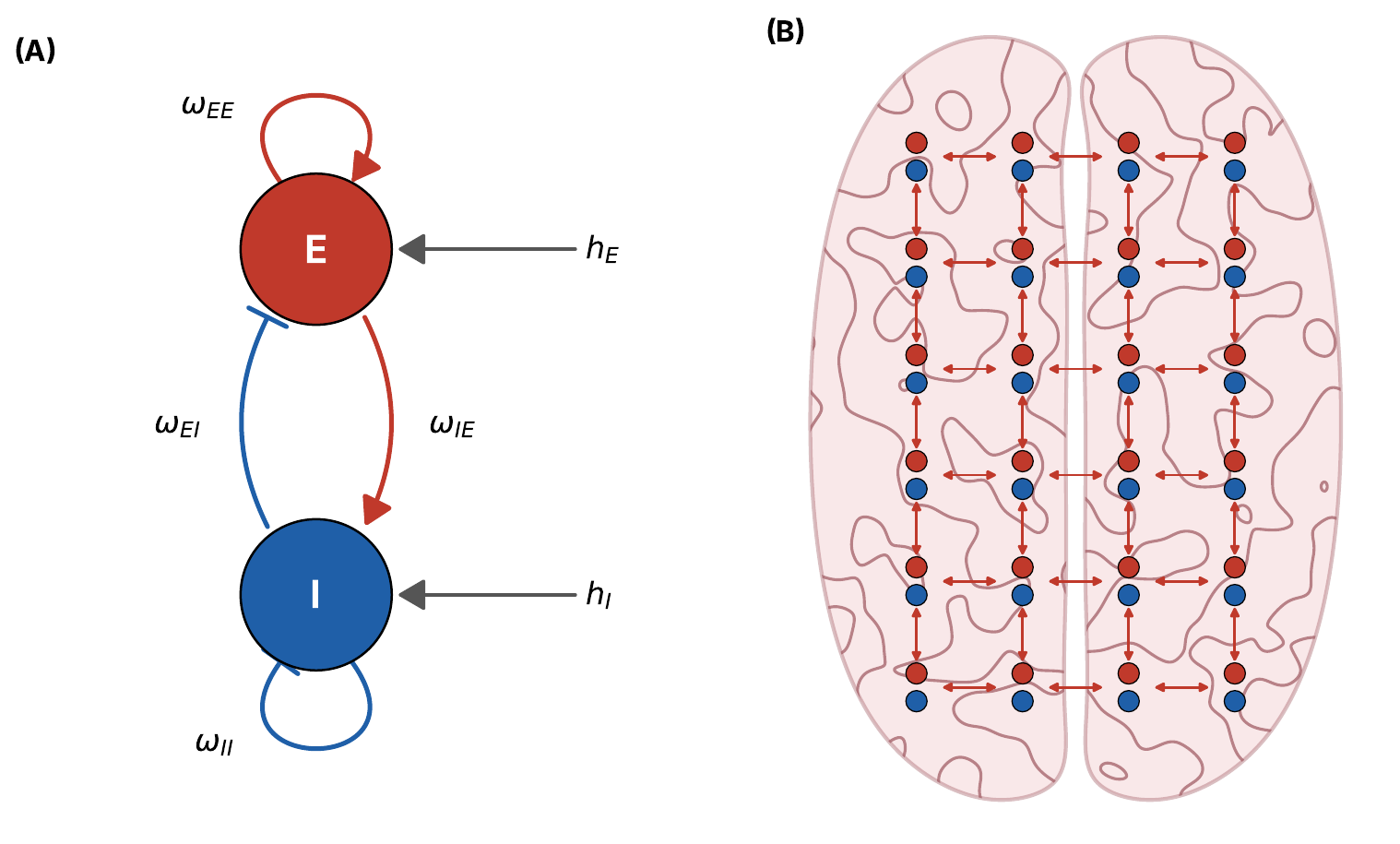}
  \caption{Spatially extended Wilson--Cowan model.
    \textbf{(A)} Local microcircuit of excitatory (E, red) and inhibitory (I, blue)
    neurons, as in Fig.~\ref{fig:microcircuit}: pointed (flat) arrowheads denote
    excitatory (inhibitory) interactions, $\omega_{kl}$ the corresponding synaptic
    weights and $h_{E,I}$ the external inputs.
    \textbf{(B)} Cortical tissue is represented as a regular two-dimensional lattice of
    such microcircuits, each lattice site standing for a localised population of
    neurons. Red double-headed arrows indicate the long-range excitatory couplings
    between neighbouring sites, which target both excitatory and inhibitory neurons. In
    agreement with anatomical observations in the primary visual cortex, long-range
    inhibitory couplings are sparse and are not shown. The dorsal view of the brain in
    the background emphasises that the lattice provides an idealised representation of
    the spatial couplings among distinct cortical regions; more generally, the lattice
    can be replaced by a complex network of interacting populations. Inspired by
    Fig.~1 of Ref.~\cite{Butler2012}.}
  \label{fig:lattice}
\end{figure}

Following Ref.~\cite{Butler2012}, cortical tissue is modelled as a collection of interacting microcircuits, each of which is a local population of $N$ excitatory and $M=\gamma N$ inhibitory neurons, as depicted in Fig.~\ref{fig:lattice}.

Each neuron obeys the same stochastic dynamics as in Section~\ref{sec:chem}. The spatial structure
enters solely through the synaptic currents: the input received by neurons at site $i$ depends on the activity of the neurons located at the neighbouring sites. Writing the
currents in terms of a discrete Laplacian operator $\Delta$, one has
\begin{equation}
\begin{aligned}
  s_{E,i} &= \omega_{EE}\,(1+g_{EE}\,\Delta)\,x_i - \omega_{EI}\,(1+g_{I}\,\Delta)\,y_i + h_E,\\
  s_{I,i} &= \omega_{IE}\,(1+g_{IE}\,\Delta)\,x_i - \omega_{II}\,(1+g_{I}\,\Delta)\,y_i + h_I,
\end{aligned}
\label{eq:currents_spatial}
\end{equation}
where $x_i$ and $y_i$ are the densities of active neurons at site $i$, and the positive constants $g_{EE}$, $g_{IE}$ and $g_I$ measure the effective range of the corresponding
connections, in units of the lattice spacing~\cite{Butler2012}. The discrete Laplacian
acts as $(\Delta x)_i = \sum_j A_{ij}(x_j - x_i) = \sum_j L_{ij}\,x_j$, where $A_{ij}$
is the adjacency matrix of the network of microcircuits and $L_{ij} = A_{ij} - k_i \delta_{ij}$, with $k_i=\sum_j A_{ij}$, is the associated Laplacian matrix. On a regular
two-dimensional lattice, $\Delta$ reduces to the standard finite-difference operator, whose continuum limit is the Laplacian $\nabla^2$. The formulation, however, applies
verbatim to an arbitrary network of interacting populations, as, e.g., a representation of the structural connectivity among distinct brain regions: in this case, the Fourier
modes of the lattice are replaced by the eigenvectors of the network Laplacian, and the quantity $-k^2$ by the corresponding (non-positive) eigenvalues
$\Lambda^{(\alpha)}$~\cite{NakaoMikhailov2010,Asllani2014,Muolo2024}. Networks of coupled excitatory--inhibitory units of the type considered here were studied in Refs.~\cite{Fanelli2017,Zankoc2017b}.

It is worth stressing an important difference with respect to reaction--diffusion systems. Neurons do not move: the Laplacian does not describe the transport of particles, but enters the argument of the activation functions, i.e.\ the transition rates. Moreover, the sign with which the Laplacian appears in the currents depends on the nature of the pre-synaptic population. Long-range excitatory connections, which
enter with a positive sign, tend to smooth out spatial inhomogeneities, as normal diffusion does. Long-range inhibitory connections, which enter with a negative sign,
have the opposite effect, akin to a backward diffusion: inhibitory activity at a given site suppresses inhibition at distant sites, thus favouring excitation
there~\cite{Butler2012}.

The van Kampen expansion proceeds as in the non-spatial case. To leading order, one obtains the spatially extended mean-field equations \begin{equation}
  \dot{x}_i = -\alpha_E\,x_i + (1-x_i)\,f_E(s_{E,i}), \qquad
  \dot{y}_i = -\tilde{\alpha}_I\,y_i + (1-y_i)\,\tilde{f}_I(s_{I,i}),
  \label{eq:WC_spatial}
\end{equation}
written here in the effective-rate formulation of Eq.~\eqref{eq:y_effective}, which coincides with that adopted in Ref.~\cite{Butler2012}. Since the Laplacian annihilates
constant profiles, the homogeneous fixed points of Eqs.~\eqref{eq:WC_spatial} coincide with those of the single microcircuit discussed in Section~\ref{sec:mf}.

\subsection{Turing instability and geometric visual hallucinations}

The stability of a homogeneous fixed point $(\bar{x},\bar{y})$ against inhomogeneous perturbations is assessed by expanding the perturbations on the eigenmodes of the Laplacian. In the continuum limit, a perturbation of wave number $k$ evolves according to the Jacobian
\begin{equation}
  \mathsf{J}(k) = \mathsf{J}_0 - k^2\,\mathsf{G},
  \qquad
  \mathsf{G} =
  \begin{pmatrix}
    (1-\bar{x})\,f_E'\,\omega_{EE}\,g_{EE} & -(1-\bar{x})\,f_E'\,\omega_{EI}\,g_{I} \\
    (1-\bar{y})\,\tilde{f}_I'\,\omega_{IE}\,g_{IE} & -(1-\bar{y})\,\tilde{f}_I'\,\omega_{II}\,g_{I}
  \end{pmatrix},
  \label{eq:Jk}
\end{equation}
where $\mathsf{J}_0$ is the Jacobian of the single microcircuit, Eq.~\eqref{eq:Jacobian}, and all quantities are evaluated at the fixed point. A Turing instability occurs when the homogeneous state is stable ($\mathrm{tr}\,\mathsf{J}_0<0$,
$\det\mathsf{J}_0>0$), but $\det\mathsf{J}(k)$ becomes negative for a finite band of wave numbers $k\neq0$. Since
\begin{equation}
  \det\mathsf{J}(k) = \det\mathsf{J}_0 - \Delta_G\,k^2 + \det\mathsf{G}\;k^4,
  \qquad
  \Delta_G = J_{0,11}G_{22} + J_{0,22}G_{11} - J_{0,12}G_{21} - J_{0,21}G_{12},
\end{equation}
the conditions for the instability read~\cite{Butler2012}
\begin{equation}
  \Delta_G > 0, \qquad \det\mathsf{G} > 0, \qquad \Delta_G^2 > 4\det\mathsf{J}_0\,\det\mathsf{G}.
  \label{eq:Turing_conditions}
\end{equation}
In the primary visual cortex, long-range inhibitory connections are known to be sparse compared to the excitatory ones~\cite{Stepanyants2009}, i.e.\ $g_I \ll g_{EE}, g_{IE}$.
In this limit, $\det\mathsf{G} = O(g_I)$, and conditions~\eqref{eq:Turing_conditions}
reduce, to leading order, to $\Delta_G>0$, namely~\cite{Butler2012}
\begin{equation}
  \frac{g_{IE}}{g_{EE}} >
  \frac{\omega_{EE}\left[\tilde{\alpha}_I + \tilde{f}_I + (1-\bar{y})\,\tilde{f}_I'\,\omega_{II}\right]}
       {\omega_{EI}\,(1-\bar{y})\,\tilde{f}_I'\,\omega_{IE}}
  + O\!\left(\frac{g_I}{g_{EE}}\right).
  \label{eq:Turing_V1}
\end{equation}
Spatial patterns thus form when the excitatory drive onto inhibitory neurons extends sufficiently further than the excitatory drive onto excitatory neurons. Upon
eliminating the inhibitory population, this yields an effective interaction with the
shape of a ``Mexican hat'', i.e.\ short-range excitation and long-range inhibition, which is the neural counterpart of the activator--inhibitor scheme. Conditions of this
type may be achieved under the effect of hallucinogenic drugs, which are thought to act in part by weakening cortical inhibition~\cite{Butler2012}.

\begin{figure}[htbp]
  \centering
  \includegraphics[width=0.85\linewidth]{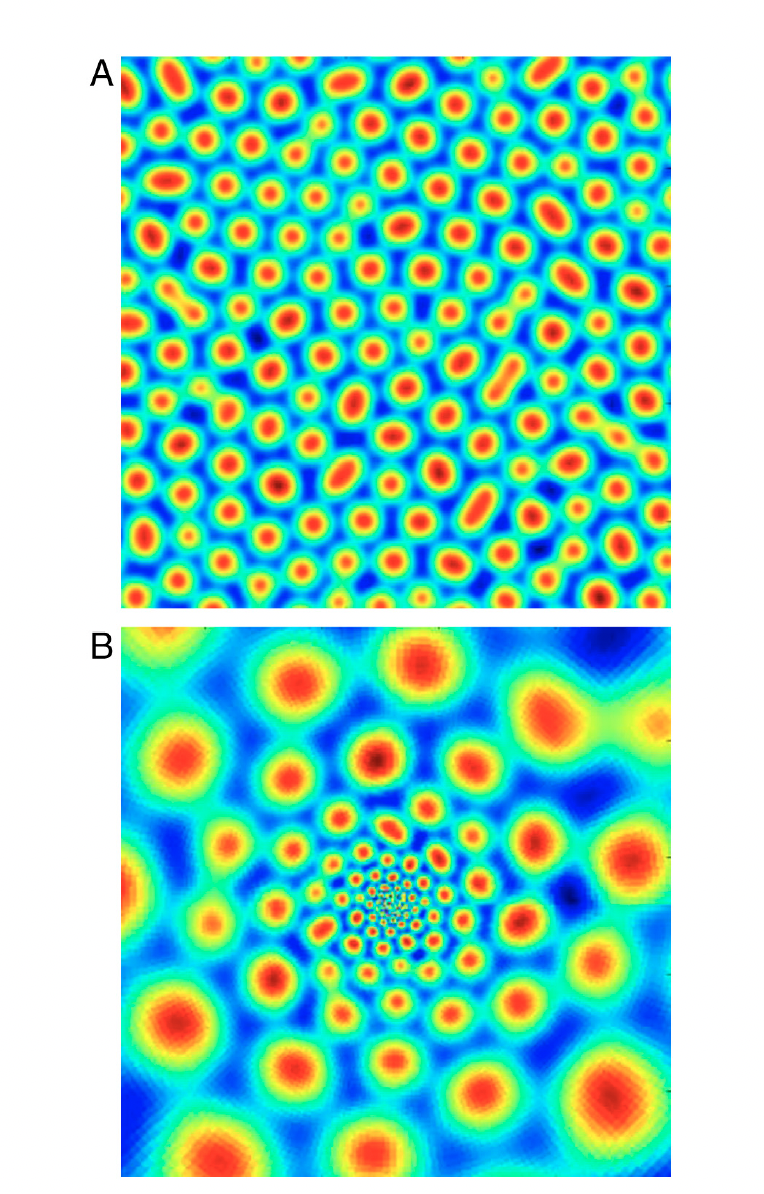}
  \caption{Turing pattern in the spatially extended Wilson--Cowan model.
    \textbf{(A)} Stationary pattern of excitatory activity on the cortical surface, obtained by integrating Eqs.~\eqref{eq:WC_spatial} in the regime where
    condition~\eqref{eq:Turing_V1} is satisfied, with the parameters of Ref.~\cite{Butler2012}: $\omega_{EE}=1.3$, all other $\omega_{kl}=1$, $\alpha_E=\alpha_I=0.1$, $g_{IE}=6.5$, $g_I=0.1$, $g_{EE}=1$.
    \textbf{(B)} The same pattern mapped onto the visual field through the logarithmic retinotopic map: regular cortical patterns are perceived as logarithmic spirals. 
    Images taken from \cite{Butler2012}.}
  \label{fig:hallucination}
\end{figure}

The patterns of activity that develop in V1 are perceived through the retinotopic map, which relates the coordinates on the cortical surface to those in the visual field. This map is well approximated by a logarithmic conformal transformation: a point at polar coordinates $(r,\theta)$ in the visual field is mapped onto the cortical point $(\ln r,\,\theta)$, up to scale factors~\cite{Schwartz1977,Tootell1982}. Regular cortical
patterns, such as stripes or hexagonal arrays, are therefore perceived as logarithmic spirals, tunnels and funnels, reproducing the basic classes of geometric hallucinations
reported by subjects~\cite{Kluver1966,ErmentroutCowan1979,Bressloff2001}. An example is shown in Fig.~\ref{fig:hallucination} which is reproduced from \cite{Butler2012}.

The analysis of Ref.~\cite{Butler2012} also clarifies what would happen if long-range inhibitory connections were extensive. In this case the trace of $\mathsf{J}(k)$ can
become positive and grow as $k^2$, provided that
$g_I\,(1-\bar{y})\,\tilde{f}_I'\,\omega_{II} > g_{EE}\,(1-\bar{x})\,f_E'\,\omega_{EE}$.
The resulting instability affects all wave numbers above a threshold, up to the lattice scale, where the continuum approximation breaks down. Instead of regular
patterns with a well-defined wavelength, the dynamics then develops incoherent activity structured on ever shorter length scales, the signature of the backward diffusion mentioned above. Since in the absence of fine tuning extensive long-range
inhibition would destabilise the homogeneous state, the sparsity of such connections in V1 can be interpreted as a functional requirement for the stability of normal vision.

\subsection{The role of demographic noise: quasi-patterns}

Finite-size fluctuations are described, to leading order, by the linear noise approximation of Section~\ref{sec:linear}, extended to the spatial setting. Since demographic noise is generated independently at each site, the fluctuations of
different Fourier modes are uncorrelated, and each mode obeys a linear Langevin equation of the form of Eq.~\eqref{eq:LNA}, with $\mathsf{J}$ replaced by $\mathsf{J}(k)$ and the same diffusion matrix $\mathsf{D}$ given in Eq.~\eqref{eq:D_LNA}. A cumbersome calculation (see \cite{Butler2012}) eventually yields the following expression for the power spectrum of the excitatory fluctuations, resolved in
both time and space:
\begin{equation}
  P_x(k,\omega) = \frac{D_{11}\left[J_{22}(k)^2 + \omega^2\right] + D_{22}\,J_{12}(k)^2}
  {\left[\det\mathsf{J}(k) - \omega^2\right]^2 + \left[\mathrm{tr}\,\mathsf{J}(k)\right]^2\omega^2}.
  \label{eq:Pkw}
\end{equation}
This expression represents the spatial generalisation of Eq.~\eqref{eq:Px}~\cite{Butler2012,Butler2011}. For $k=0$
one recovers the spectrum of quasi-cycles. For $\omega=0$,
\begin{equation}
  P_x(k,0) = \frac{D_{11}\,J_{22}(k)^2 + D_{22}\,J_{12}(k)^2}{\left[\det\mathsf{J}(k)\right]^2},
  \label{eq:Pk0}
\end{equation}
which describes the stationary spatial structure of the fluctuations. If $P_x(k,0)$ displays a maximum at a finite wave number $k^*$, the fluctuations are organised in
noisy spatial patterns with characteristic wavelength $2\pi/k^*$, even though the homogeneous state is linearly stable against perturbations of any wave number,
$\det\mathsf{J}(k)>0$ for all $k$. These quasi-patterns are the spatial analogue of quasi-cycles. A sufficient condition for their emergence is that $P_x(k,0)$ grows with
$k^2$ at $k=0$, since the spectrum necessarily decays at large wave numbers~\cite{Butler2012}.

In generic reaction--diffusion systems, the region of parameters where quasi-patterns are found extends well beyond the region of deterministic Turing
instability~\cite{Butler2009,Biancalani2010,Butler2011}, so that demographic noise enlarges the domain of spatial order. The case of the visual cortex turns out to be
different~\cite{Butler2012}. When long-range inhibition is sparse, $g_I\ll g_{EE}, g_{IE}$, the condition for the emergence of quasi-patterns coincides, to leading order
in $g_I$, with the deterministic condition~\eqref{eq:Turing_V1}: endogenous noise does
not enlarge the region of spatial order. The patterns that do form are deterministic and regular, in agreement with the highly regular structure of the reported geometric
hallucinations, and can be further stabilised by pinning to the lattice of patchy excitatory connections~\cite{BakerCowan2009}. By contrast, if extensive long-range inhibitory connections were introduced, fluctuation-driven quasi-patterns would appear in regions of parameter space where the homogeneous state is deterministically stable,
thus compromising the representation of external stimuli. The sparsity of long-range inhibition may then be interpreted as an architectural feature that protects normal vision against patterns spontaneously generated by endogenous noise~\cite{Butler2012}.

\section{Conclusions and perspectives}
\label{sec:conclusions}

Complex systems offer a natural bridge between the microscopic and the macroscopic
levels of description. Their study has shown that simple interaction rules among many
units can give rise, spontaneously, to collective behaviours that cannot be traced back to
the properties of the individual constituents: synchronisation, multistability, collective
oscillations, spatial patterns, scale-free fluctuations. Minimal models, which retain only
the essential ingredients of the interactions, together with the tools of statistical
physics and nonlinear dynamics, make it possible to identify the mechanisms behind these
emergent phenomena and to characterise them quantitatively, often analytically.

The brain is a paradigmatic example of such a system. Its functions emerge from the
coordinated activity of a huge number of neurons, organised across many spatial and
temporal scales, and many of the most salient features of brain activity, from rhythms to
avalanches, from the balance between excitation and inhibition to the transitions between
different dynamical states, are genuinely collective phenomena. In this review we have
followed this perspective through three classes of models, which describe neural systems at
increasing levels of coarse-graining. The Kuramoto model and its extensions provided the
simplest setting in which collective order emerges from the interaction among heterogeneous
oscillators, and allowed us to discuss the role of network structure, of excitability, of
the interplay between excitatory and inhibitory populations, and the relation between
synchronisation transitions and neuronal avalanches. Networks of leaky integrate-and-fire
neurons with dynamical synapses showed how the balance between excitation and inhibition
and short-term synaptic plasticity shape a rich repertoire of collective regimes, from
asynchronous activity to population bursts and chaotic, avalanche-like dynamics; mean-field
approaches to these networks also provided a tool to infer structural and functional
information from experimental recordings. Finally, the stochastic Wilson--Cowan model allowed
us to derive, from a microscopic description of the transitions of individual neurons, both
the deterministic population dynamics and a systematic theory of finite-size fluctuations,
and to show that endogenous noise plays a constructive role, inducing transitions between
coexisting states, sustaining collective oscillations and shaping spatial patterns. Across
these different levels of description, a few common themes recur: the emergence of collective
order and synchronisation, the balance between excitation and inhibition, the influence of
network structure, and the role of fluctuations.

Beyond their relevance for neuroscience, dynamical models inspired by the brain may also
contribute to the development of new approaches to artificial intelligence. Current deep
learning architectures, although remarkably successful, rely on training algorithms, such as
back-propagation, that are hardly compatible with biological mechanisms, and require
massive computational resources and energy consumption. The human brain, by contrast,
performs complex computations with a power budget of about
$20$~W~\cite{Attwell2001}. This striking efficiency has motivated the field of neuromorphic
computing, which seeks to design hardware and algorithms inspired by the organisation of
biological neural systems~\cite{Mead1990,Roy2019}. The models discussed in this review
naturally fit within this perspective, as they embody computation through collective dynamics
rather than through static input--output maps. As an example, networks displaying neuronal
avalanches, in which synaptic weights are modified by negative feedback signals mimicking the
action of neuromodulators such as dopamine, have been shown to learn pattern recognition
tasks, including the classification of handwritten digits, within a biologically consistent
framework that does not resort to back-propagation~\cite{MichielsVanKessenich2019}. In a
complementary direction, systems of nonlinear coupled differential equations of the type
discussed in this review can be trained to classify and generate data by shaping their
network of interactions, so that inputs belonging to different classes are driven towards
distinct attractors of the dynamics~\cite{Gagliani2026}. In the presence of noise, the
attractors become probability distributions that can be characterised analytically by means
of the linear noise approximation, and the stochastic drive turns out to enhance the robustness
of the trained system against corrupted inputs~\cite{Gagliani2026}, echoing the constructive
role of fluctuations discussed in this review. Learning schemes that exploit the intrinsic
dynamics of physical or biological systems, rather than emulating it on conventional hardware,
may pave the way towards artificial intelligence that is biomimetic, interpretable, and
energetically sustainable.

\section*{Acknowledgements}
During the preparation of this work the author(s) used Claude Opus 5.5 in order to carry out basic demonstrative simulations and to improve readability. After using this tool/service, the author(s) reviewed and edited the content as needed and take(s) full responsibility for the content of the publication.
\bibliographystyle{unsrt}   
\bibliography{review_references}

\end{document}